\documentclass[useAMS,referee,usenatbib]{biom}
\usepackage{amsmath}
\usepackage{amssymb}
\def\bSig\mathbf{\Sigma}

\usepackage[dvipsnames]{xcolor} 
\usepackage[colorlinks=true,allcolors=Blue]{hyperref} 

\providecommand{\argmin}{\mathop{\rm argmin}}

\usepackage{algorithm}
\usepackage{algpseudocode}
\usepackage{placeins} 
\usepackage{graphicx} 
\usepackage{subfig} 
\usepackage{bbding} 

\usepackage{xr} 

\title[Multilayer FDR Control]{Multilayer False Discovery Rate Control for the Cox Model via Data-splitting-based e-values}
\author{Jianrui Zhang$^{1}$, 
Chenxi Li$^{2,*}\email{cli@msu.edu}$, and Haolei Weng$^{1}$ \\
$^{1}$Department of Statistics and Probability, Michigan State University, East Lansing, Michigan, U.S.A. \\
$^{2}$Department of Epidemiology and Biostatistics, Michigan State University, East Lansing, Michigan, U.S.A.}

\begin{document}







\doi{10.1111/j.1541-0420.2005.00454.x}


\label{manuscript.firstpage}


\begin{abstract} 
In high-dimensional survival analysis for genome-wide association studies, genetic variants naturally exhibit multi-resolution hierarchical structures, such as single-nucleotide polymorphisms being nested within genes. Simultaneously identifying causal genetic factors across biological resolutions while ensuring structural consistency requires multilayer false discovery rate control. However, existing multilayer selection procedures face critical limitations: $p$-value-based methods suffer from severe error inflation due to linkage disequilibrium and finite-sample null distribution distortion of debiased estimators, whereas knockoff-based approaches require restrictive and often untenable conditional independence assumptions between censoring mechanisms and null predictors. To address these challenges, we propose eDS, an error-controlled multilayer variable selection framework for the high-dimensional Cox proportional hazards model via data-splitting-based $e$-values. Our method computes debiased lasso estimators on split samples to construct mirror statistics, converts those statistics from repeated sample splits into derandomized compound $e$-values, and applies an $e$-filter to those values to select individual predictors and defined predictor groups with simultaneous error control across layers. Under standard regularity conditions, we prove that eDS asymptotically controls the false discovery rate across all layers. Numerical experiments demonstrate that eDS maintains multilayer error control with superior statistical power compared to existing procedures. An application to time to mild cognitive impairment onset data from the Religious Orders Study and Memory and Aging Project identifies both established genetic determinants and promising risk genes. 
\end{abstract} 

%



\maketitle


%

\section{Introduction}
\label{section.introduction}

Modern high-throughput genotyping in longitudinal cohorts, such as the Religious Orders Study and the Memory and Aging Project (ROSMAP; \citealp{bennett2018religious, perez2024rosmap}), provides unprecedented opportunities to investigate the genetic basis of complex neurodegenerative disorders, including Alzheimer's disease (AD) and mild cognitive impairment (MCI). In such studies, analyzing the time to disease onset offers substantially greater statistical efficiency and biological insight than analyzing binary disease status. This setting poses a high-dimensional survival problem where the number of candidate single-nucleotide polymorphisms (SNPs), $p$, vastly exceeds the sample size, $n$, and event times are subject to right censoring.

Genomic variants naturally exhibit an intrinsic multi-resolution hierarchical structure: individual SNPs reside within or around genes, which in turn participate in biological pathways. Consequently, genetic discovery inherently targets multiple resolutions. Individual SNP-level discoveries are indispensable for fine-mapping causal variants, whereas gene-level discoveries aggregate distributed variant signals across a gene to elucidate disease etiology. Crucially, discoveries across resolutions must maintain structural consistency: a gene is discovered if and only if at least one of its constituent or flanking SNPs is selected. Standard ``flat'' multiple testing procedures focused solely on single-layer false discovery rate, ignoring the coherence of testing results across layers. This limitation motivates \emph{multilayer false discovery rate (FDR) control} \citep{barber2017p, katsevich2019multilayer}, which guarantees that the FDR is simultaneously controlled at nominal levels $\alpha_1, \dots, \alpha_M$ across $M$ layers and that the discoveries across layers maintain the structural consistency.

Based on the above discussion, we can see a biologically meaningful but statistically challenging problem, which is formally described as follows. Let $T$ denote the time to an event, e.g., disease onset, $C$ a censoring time, and $\mathbf{X} = (X_1, \dots, X_p)^\top$ a set of covariates, e.g., SNPs, whose associations with $T$ are of interest. The covariates are partitioned into groups in at least one way, e.g., SNPs are grouped into genes, leading to $M$ $(M\ge 2)$ layers of features (covariates and groups of covariates). We observe $Y = \min(T, C)$ and the event indicator $\delta = \mathbf{1}(T \le C)$ alongside $\mathbf{X}$. We assume the Cox proportional hazards model \citep{cox1972regression} with cumulative hazard $\Lambda(t \mid \mathbf{X}) = \Lambda^*(t) \exp(\beta^{*\top}\mathbf{X})$ and conditional uninformative censoring, $T \perp C \mid \mathbf{X}$. Because of the correlation between $X_k$'s, e.g., linkage disequilibrium (LD) induces strong collinearity among genetic variants, marginal tests often yield spurious associations of $X_k$ or a group of $X_k$'s with $Y$, where $k=1,\ldots,p$. The primary objective is therefore \emph{conditional independence testing}: finding null covariates and null groups with multilayer FDR control, where a covariate $X_k$ is null if and only if it is conditionally independent of $T$ given all remaining covariates $X_{-k} = \mathbf{X} \setminus \{X_k\}$,
\begin{equation} \label{eq.conindep.T}
X_k \perp T \mid X_{-k},
\end{equation}
which is equivalent to $\beta_k^* = 0$ under the Cox model, and a group of covariates is null if and only if the group is independent of $T$ conditional on all other covariates outside the group.

Achieving multilayer FDR control for the conditional hypotheses \eqref{eq.conindep.T} in high-dimensional survival models exposes critical deficiencies in existing methodology:
\begin{itemize}
    \item \emph{Breakdown of $p$-value-based filtering under covariate correlations and small signals:} The $p$-filter \citep{barber2017p}, a multilayer generalization of the Benjamini--Hochberg procedure, requires $p$-values to be independent or satisfy positive regression dependency on a subset (PRDS; \citealp{benjamini2001control}). In high-dimensional regression, complex covariate correlations violate the independence and possibly also the PRDS assumption. While debiased lasso estimators \citep{zhang2014confidence, van2014asymptotically, fang2017testing} provide asymptotic normality, their finite-sample null distributions deviate from Gaussianity \citep{candes2018panning, dai2023scale}. Consequently, applying the $p$-filter or modified Benjamini--Hochberg procedures \citep{benjamini2001control, ma2021global} to debiased lasso $p$-values might result in severe FDR inflation or power collapse under weak-to-moderate signals.
    \item \emph{Incompatibility of knockoffs with survival censoring:} Model-X knockoffs \citep{candes2018panning} and the multilayer knockoff filter \citep{katsevich2019multilayer} bypass $p$-values by constructing synthetic features. However, knockoffs evaluate conditional independence with the coarsened outcome $(Y, \delta)$, testing whether
    \begin{equation} \label{eq.conindep.Y}
    X_k \perp (Y, \delta) \mid X_{-k}.
    \end{equation}
    Because the censoring time $C$ may depend on both null and non-null covariates, \eqref{eq.conindep.T} and \eqref{eq.conindep.Y} are generally not equivalent. Ensuring equivalence requires restrictive assumptions, such as independence between censoring and all null features \citep{li2023coxknockoff}, which are untenable in observational cohorts where dropout or competing mortality relates to clinical risk profiles.
    \item \emph{Limitations of existing $e$-values and data-splitting mirrors:} While $e$-values---nonnegative statistics $E$ satisfying $\mathbb{E}[E] \le 1$ under the null hypothesis \citep{vovk2021values}---and compound $e$-values satisfying $\sum_{j \in \mathcal{H}_0} \mathbb{E}[E_j] \le p$ \citep{wang2022false, ramdas2024hypothesis}, where $\mathcal{H}_0$ is the index set of null features, enable valid multiple testing under arbitrary dependence, the $e$-MKF of \citet{gablenz2025catch} uses knockoff-based compound $e$-values, similar to \citet{ren2024derandomised}, inheriting knockoffs' failure under censoring. Conversely, data-splitting mirror statistics \citep{dai2023false, dai2023scale} avoid knockoffs and PRDS assumptions, but are restricted to single-layer selection; ad-hoc multilayer extensions applying the multilayer knockoff filter \citep{katsevich2019multilayer} to averaged mirror statistics lack theoretical grounding and lead to severe FDR inflation or power loss, as shown by our simulations in Section \ref{section.simulations}.
\end{itemize}

To resolve these challenges, we propose eDS, an integrated framework of controlled multilayer variable selection in high-dimensional Cox regression via data-splitting-based $e$-values. Our method proceeds in three modular steps:
\begin{enumerate}
    \item[(i)] \emph{Data-splitting mirror statistics:} We split the sample into two halves and fit the Cox debiased lasso \citep{fang2017testing} on each half to construct mirror statistics \citep{dai2023false, dai2023scale}, evaluating covariate importance.
    \item[(ii)] \emph{e-Value construction and group aggregation:} Across $B$ repeated splits, we transform split-specific mirror statistics into individual $e$-values via an adaption of the knockoff-based $e$-value construction approach \citep{ren2024derandomised}. We then average these $e$-values across splits and across defined feature groups to generate individual- and group-level $e$-values.
    \item[(iii)] \emph{Multilayer filtering:} We supply the individual and group $e$-values to the $e$-filter \citep{gablenz2025catch} to select individual covariates and groups across all $M$ layers.
\end{enumerate}

The proposed eDS framework offers significant theoretical and empirical advantages. Theoretically, under standard regularity conditions for high-dimensional Cox models, we prove that the constructed group-level statistics are valid \emph{asymptotic compound $e$-values}. Consequently, eDS asymptotically guarantees multilayer FDR control across all layers \\
($\limsup_{n,p \to \infty} \mathrm{FDR}_m \le \alpha_m$, where $m=1,\dots,M$ and $n$ is the sample size). Crucially, our theory relies only on standard conditional uninformative censoring ($T \perp C \mid \mathbf{X}$), entirely dispensing with the restrictive censoring assumptions demanded by knockoffs. As a special case ($M=1$), eDS yields a derandomized procedure for single-layer survival FDR control. Empirically, our simulations demonstrate that eDS strictly maintains multilayer FDR control across all signal strengths---where $p$-filter \citep{barber2017p} and an ad-hoc extension of the multiple data-splitting mirror \citet{dai2023scale} fail---while achieving substantial power gains over the single data-splitting mirror \citet{dai2023scale} and its ad-hoc multilayer extension. 

The remainder of this article is organized as follows. Section~\ref{section.methodology} details the eDS methodology. Section~\ref{sec.asymptotic.properties} establishes the asymptotic theory and FDR control guarantees. Section~\ref{section.simulations} assesses finite-sample FDR control and power in simulations. Section~\ref{section.application.rosmap} applies the method to the ROSMAP dataset to discover SNPs and genes associated with time to dementia onset. Section~\ref{section.discussion} provides concluding remarks.

For convenience, we collect the notations used throughout the paper. 
We denote $[p]=\{1,2,\dots,p\}$. 
For a subset $M\subset [p]$, a vector $v\in\mathbb{R}^{p}$, and a matrix $X\in\mathbb{R}^{n\times p}$, 
$|M|$ denotes the cardinality of $M$, 
$v_{M}\in\mathbb{R}^{|M|}$ the subvector of $v$ with indices in $M$, 
and $v_{-M}$ the subvector of $v$ with indices in the complement of $M$. 
Similarly, $X_{M}\in\mathbb{R}^{n\times|M|}$ denotes the submatrix of $X$ with columns indexed by $M$, 
and $X_{-M}$ the submatrix with columns indexed by the complement of $M$. 
For $A\subset [n]$ and $B\subset[p]$, $X_{A,B}$ represents the submatrix of $X$ with rows and columns indexed by $A$ and $B$, respectively. We let $\mathbf{1}(\cdot)$ denote the indicator function. 
For a vector $v=(v_{1},\ldots,v_{p})^{\top}\in\mathbb{R}^{p}$, 
we define its norms as 
$\|v\|_{0}=\sum_{i=1}^{p}\mathbf{1}(v_{i}\neq0)$, 
$\|v\|_{\infty}=\max_{i}|v_{i}|$, 
and $\|v\|_{q}=(\sum_{i=1}^{p}|v_{i}|^{q})^{1/q}$ for $q\in(0,\infty)$. 
Finally, we use $O_{p}(\cdot)$ and $o_{p}(\cdot)$ to denote probabilistic order relations, 
and $O(\cdot)$ and $o(\cdot)$ for their deterministic counterparts.

\section{Methodology} \label{section.methodology}
\subsection{Set-up} \label{subsection.set-up}

We consider a study involving $n$ subjects randomly sampled from a target population of interest. Let $T$ denote the true survival time of interest (e.g., the time from study entry or birth to disease or stage onset), $C$ denote the censoring time, and $\mathbf{X}=(X_{1},\dots,X_{p})$ be a $p$-dimensional vector of covariates. Following the standard Cox model literature, we assume that the censoring time $C$ is independent of the true survival time $T$ conditional on the covariates $\mathbf{X}$, i.e., $T \perp C \mid \mathbf{X}$. The observed survival time is denoted by $Y$, where $Y=\min(T,C)$. The censoring indicator is denoted by $\delta: = \mathbf{1}(T\le C)$. The vectors of variables, $\{(T_i,C_i,\mathbf{X}_i^\top)\}_{i=1}^n$, from the $n$ individuals are assumed to be independent and identically distributed.

Throughout this article, we assume the Cox proportional hazards model  \citep{cox1972regression} for the above survival data. Specifically, the cumulative hazard function of the survival time $T$ given covariates $\mathbf{X}$ is assumed to follow
\begin{equation} \label{eq.cox}
\Lambda(t \mid \mathbf{X}) = \Lambda(t)\exp(\beta^{\top}\mathbf{X}),
\end{equation}
where $\Lambda(t)$ denotes an unspecified baseline cumulative hazard function and $\beta$ is a $p$-dimensional vector of unknown regression coefficients. The true parameter values are denoted by $(\beta^{\ast}, \Lambda^{\ast})$. Model~(\ref{eq.cox}) will be fitted to (subsamples of) the data via the debiased lasso introduced in subsection \ref{sec.debiased.lasso.estimator}.

We next introduce the notation related to groups of covariates used for multilayer FDR control. For a positive integer $N$, let $[N]$ denote the set $\{1,2,\dots,N\}$. Suppose that FDR control is desired at $M$ layers. Each layer corresponds to a partition of the index set $[N]$, dividing it into several non-empty subsets such that each index belongs to exactly one subset. We refer to these disjoint subsets as \emph{groups}. The groups of the $m$th layer ($m=1,\dots,M$) are denoted by $\mathcal{A}_{g}^{m}$, where $g \in [G_{m}]$ and $G_{m}$ is the total number of groups at the $m$th layer. We assume that for $m=1$, each group contains only one variable, i.e., $\mathcal{A}_{j}^{1} = \{j\}$ for all $j \in [p]$, so that the first layer corresponds to the individual-level FDR control problem. This assumption, however, is not required in theory.

We write $\beta^{\ast} = (\beta_{1}^{\ast}, \dots, \beta_{p}^{\ast})$, where $\beta_{j}^{\ast}$ is the true regression coefficient associated with covariate $X_{j}$. A covariate $X_{j}$ is said to be null if and only if it satisfies (\ref{eq.conindep.T}) defined in Section~\ref{section.introduction}. Under the Cox model~(\ref{eq.cox}), by arguments similar to those in \citet{candes2018panning}, (\ref{eq.conindep.T}) is equivalent to $\beta_{j}^{\ast}=0$. Thus, we define the set of indices of null variables as
\[
\mathcal{H}_{0} = \{ j \in [p] : \beta_{j}^{\ast} = 0 \}.
\]
Following \citet{katsevich2019multilayer}, a group of variables is said to be \emph{null} if and only if this group is independent of the true survival time $T$ conditional on all other covariates outside the group, that is,
\begin{equation} \label{eq.conindep.T.group}
X_{\mathcal{A}_{g}^{m}} \perp T \mid X_{-\mathcal{A}_{g}^{m}},
\end{equation}
where $X_{\mathcal{A}_{g}^{m}} = \{ X_{j} : j \in \mathcal{A}_{g}^{m} \}$ and $X_{-\mathcal{A}_{g}^{m}} = \{ X_{j} : j \in [p] \setminus \mathcal{A}_{g}^{m} \}$. Again, by similar arguments as in \citet{candes2018panning}, (\ref{eq.conindep.T.group}) is equivalent to $\beta_{j}^{\ast} = 0$ for all $j \in \mathcal{A}_{g}^{m}$, i.e., $\mathcal{A}_{g}^{m} \subset \mathcal{H}_{0}$. Accordingly, we define the set of indices of null groups at the $m$th layer as
\[
\mathcal{H}_{0}^{m} = \{ g \in [G_{m}] : \mathcal{A}_{g}^{m} \subset \mathcal{H}_{0} \}.
\]

Let $\mathcal{S}$ denote the set of selected covariates, which induces the selected groups
\[
\mathcal{S}_{m} = \{ g \in [G_{m}] : \mathcal{A}_{g}^{m} \cap \mathcal{S} \neq \emptyset \}.
\]
That is, a group is selected if and only if at least one variable within the group is selected. Following \citet{barber2017p}, the FDR at the $m$th layer is defined as the expectation of the false discovery proportion (FDP) at that layer:
\[
\mathrm{FDR}_{m} = \mathbb{E}(\mathrm{FDP}_{m}), \quad \text{where} \quad \mathrm{FDP}_{m} = \frac{|\mathcal{S}_{m} \cap \mathcal{H}_{0}^{m}|}{|\mathcal{S}_{m}|}
\]
and $|\mathcal{S}_{m}|$ denotes the cardinality of $\mathcal{S}_{m}$. Given target levels $\alpha_{1}, \dots, \alpha_{M}$, our goal is to develop a selection procedure that asymptotically controls the FDR at all layers as both the sample size $n$ and the number of covariates $p$ diverge at certain rates specified in Section~\ref{sec.asymptotic.properties}, that is,
\begin{equation} \label{eq.target.multilayerfdr}
\limsup_{n,p \to \infty} \mathrm{FDR}_{m} \le \alpha_{m}, \quad \text{for all } m = 1, \dots, M.
\end{equation}
Since we assume that each group contains only one covariate at the first layer previously, (\ref{eq.target.multilayerfdr}) reduces to an individual-level FDR control problem when $M=1$.

\subsection{Debiased lasso estimator}
\label{sec.debiased.lasso.estimator}
We adopt the counting process framework of \citet{andersen1982cox} to describe the Cox debiased lasso \citep{fang2017testing} as mentioned in Section  \ref{section.introduction}. For the $i$th subject, let $N_i(t) = \mathbf{1}(T_i \le t, \delta_i = 1)$ denote the counting process and $Y_i(t) = \mathbf{1}(Y_i \ge t)$ the at-risk process. Assuming a finite study duration $\tau < \infty$, the negative log-partial-likelihood function is
\[
\mathcal{L}(\beta) = -\frac{1}{n} \sum_{i=1}^n \int_0^\tau 
\left[ \mathbf{X}_i^{\top}\beta - 
\log\left\{ \sum_{l=1}^n Y_l(u)\exp(\mathbf{X}_l^{\top}\beta) \right\} 
\right] \mathrm{d}N_i(u).
\]
The initial lasso estimator is $\hat{\beta} = \argmin_{\beta} \{ \mathcal{L}(\beta) + \lambda_0 \|\beta\|_1 \}$, where $\lambda_0$ is selected via 10-fold cross-validation following \citet{friedman2021package}. Let $\nabla \mathcal{L}(\beta)$ and $\nabla^2 \mathcal{L}(\beta)$ denote the gradient and Hessian of $\mathcal{L}(\beta)$, respectively, and let $H^\ast$ denote the Fisher information matrix for $\beta$ as defined in Equation (2.7) of \citet{fang2017testing}. For each $j \in [p]$, let $\nabla_j \mathcal{L}(\beta)$ denote the $j$th element of the gradient, $\nabla_{-j} \mathcal{L}(\beta)$ the remaining subvector, and $\nabla^2_{j,j} \mathcal{L}(\beta)$, $\nabla^2_{-j,-j} \mathcal{L}(\beta)$, $\nabla^2_{-j,j} \mathcal{L}(\beta)$ the corresponding submatrices of the Hessian.

Following \citet{fang2017testing}, we estimate the decorrelation vector $w^{j\ast}=H_{-j,-j}^{\ast-1}H_{-j,j}^{\ast}$ by
\begin{equation} \label{eq.tuning.second.debiased}
\hat{w}^j = \argmin_{w \in \mathbb{R}^{p-1}} 
\left\{ 
\frac{1}{2} w^{\top} \nabla^2_{-j,-j} \mathcal{L}(\hat{\beta}) w 
- w^{\top} \nabla^2_{-j,j} \mathcal{L}(\hat{\beta}) 
+ \lambda_j \|w\|_1 
\right\},
\end{equation}
where $\lambda_j$ is a tuning parameter selected via cross-validation to enhance the finite-sample coverage of the Wald-type confidence interval for $\beta_j$ based on the debiased lasso estimator (see \ref{sec.supp.tuning.debiased}). 
Using $\hat{w}^j$, the debiased lasso estimator for $\beta_j^{\ast}$ is constructed as
\begin{equation} \label{eq.compute.second.debiased}
\tilde{\beta}_j = 
\hat{\beta}_j - 
\frac{\nabla_j \mathcal{L}(\hat{\beta}) - \hat{w}^{j\top} \nabla_{-j} \mathcal{L}(\hat{\beta})}
{\nabla^2_{j,j} \mathcal{L}(\hat{\beta}) - \hat{w}^{j\top} \nabla^2_{-j,j} \mathcal{L}(\hat{\beta})}.
\end{equation}
Under mild regularity conditions \citep{fang2017testing}, $\sqrt{n}(\tilde{\beta}_j - \beta_j^{\ast}) \overset{d}{\longrightarrow} N(0, H_{j \mid -j}^{\ast-1})$, where $H_{j \mid -j}^\ast = H_{j,j}^\ast - H_{j,-j}^\ast H_{-j,-j}^{\ast-1} H_{-j,j}^\ast$. Replacing $H_{j \mid -j}^\ast$ by its consistent sample plug-in, the asymptotic variance of $\tilde{\beta}_j$ is estimated by
\begin{equation} \label{eq.variance.second.debiased}
\tilde{\sigma}_j^2 = 
\frac{1}{n \left\{ \nabla^2_{j,j} \mathcal{L}(\hat{\beta}) - \hat{w}^{j\top} \nabla^2_{-j,j} \mathcal{L}(\hat{\beta}) \right\}}.
\end{equation}

\subsection{Construction of the multiple-data-splitting mirror statistic via debiased lasso} \label{section.multiple.data.splitting.statistic}

To evaluate variable importance, we follow \citet{dai2023false} and randomly split the dataset into two halves. To improve stability, we divide the sample such that each half contained approximately half of the events in the original sample, though this is not required by theory. For each covariate $X_{j}$, we compute the debiased lasso estimators $\tilde{\beta}_{j}^{(1)}$ and $\tilde{\beta}_{j}^{(2)}$ on the two halves, respectively, following (\ref{eq.compute.second.debiased}), as well as their estimated asymptotic variances $\tilde{\sigma}_{j}^{2(1)}$ and $\tilde{\sigma}_{j}^{2(2)}$ as defined in (\ref{eq.variance.second.debiased}). The normalized debiased lasso estimators are then given by
\[
\check{\beta}_{j}^{(1)}=\tilde{\beta}_{j}^{(1)}/\tilde{\sigma}_{j}^{(1)},\quad 
\check{\beta}_{j}^{(2)}=\tilde{\beta}_{j}^{(2)}/\tilde{\sigma}_{j}^{(2)},\quad 
j=1,\dots,p.
\]

Following \citet{dai2023false}, we calculate the data-splitting statistic
\[
M_{j}=\mathrm{sign}(\check{\beta}_{j}^{(1)}\check{\beta}_{j}^{(2)})\,f(\check{\beta}_{j}^{(1)},\check{\beta}_{j}^{(2)}),
\]
where $f(u,v)$ is a user-specified, symmetric bivariate function defined on $\mathbb{R}^{+}\times\mathbb{R}^{+}$ that is nonnegative and monotonically increasing in both $u$ and $v$. \citet{dai2023false} propose three potential choices of $f(u,v)$:
\[
f(u,v)=2\min(u,v),\quad 
f(u,v)=uv,\quad 
f(u,v)=u+v.
\]
Though theoretical results for general $f(u,v)$ are established in Section \ref{sec.asymptotic.properties}, we adopt $f(u,v)=u+v$ throughout our main simulations since \citet{dai2023false} demonstrate that in a simple setting where all $\check{\beta}_{j}^{(1)}$ and $\check{\beta}_{j}^{(2)}$ are Gaussian with unit variance, the choice of $f(u,v)=u+v$ yields the highest power under certain regularity conditions.
We observe that the performance of $f(u,v)=uv$ is comparable to that of $f(u,v)=u+v$, whereas $f(u,v)=2\min(u,v)$ leads to both inferior FDR control and lower power. As a result, we omit detailed simulation results of those two choices.

The above procedure may exhibit instability due to the additional randomness introduced by randomly splitting the dataset. Inspired by \citet{dai2023false} and \citet{ren2024derandomised}, we mitigate this variability by conducting multiple random splits and aggregating the resulting statistics, thereby enhancing robustness and power. Specifically, we perform $B>1$ random splits. For the $b$th split, $b=1,\dots,B$, we compute the normalized debiased lasso estimators $\check{\beta}_{j,b}^{(1)}$ and $\check{\beta}_{j,b}^{(2)}$ on the two halves, and obtain the corresponding data-splitting statistic
\[
M_{j,b}=\mathrm{sign}(\check{\beta}_{j,b}^{(1)}\check{\beta}_{j,b}^{(2)})\,f(\check{\beta}_{j,b}^{(1)},\check{\beta}_{j,b}^{(2)}).
\]

For each split, we compute the threshold
\begin{equation} \label{eq.knockoff.threshold}
T_{b}=\inf\left\{ t>0:\frac{\epsilon_{1}+\sum_{j\in [p]}\mathbf{1}(M_{j,b}\le -t)}{\sum_{j\in [p]}\mathbf{1}(M_{j,b}\ge t)\vee 1}\le\alpha_{\mathrm{thres}}\right\},\quad b=1,\dots,B,
\end{equation}
where $\epsilon_{1}\ge 0$ and $\alpha_{\mathrm{thres}}\in (0,1)$ are tuning parameters. We then transform the original data-splitting mirror statistic $M_{j,b}$ into a new variable importance statistic,
\begin{equation} \label{eq.ac.e.value}
e_{j,b}=p\,\frac{\mathbf{1}(M_{j,b}\ge T_{b})}{\max\left\{ \epsilon_{2},\sum_{k\in [p]}\mathbf{1}(M_{k,b}\le -T_{b})\right\}},\quad j=1,\dots,p,\quad b=1,\dots,B,
\end{equation}
where $\epsilon_{2}>0$ is an additional tuning parameter. The aggregated multiple-data-splitting importance statistic is obtained by averaging across all splits:
\[
\overline{e}_{j}=\frac{1}{B}\sum_{b=1}^{B}e_{j,b},\quad j=1,\dots,p.
\]
The selection of tuning parameters $\alpha_{\mathrm{thres}}$, $\epsilon_{1}$, and $\epsilon_{2}$ will be discussed in Section~\ref{section.choice.of.tunings}.

Finally, we plug $\overline{e}_{j}$, $j=1,\dots,p$, into the $e$-filter proposed in Section~D.1 of \citet{gablenz2025catch}. The selected covariates are those identified by the $e$-filter, and the selected groups are defined as those containing at least one selected covariate. For completeness, the $e$-filter algorithm is reproduced in Algorithm~\ref{alg:efilter} in \ref{sec.web.appendix.b}. We note that since the $e$-filter reduces to the $e$-BH procedure proposed by \citet{wang2022false} when $M=1$, our method can also be directly applied to achieve individual-level FDR control. We will demonstrate in Section~\ref{sec.asymptotic.properties} that the proposed procedure asymptotically attains (multilayer) FDR control as defined in (\ref{eq.target.multilayerfdr}) for given levels $\alpha_{1},\dots,\alpha_{M}$ with $M\ge1$.

\subsection{Tuning parameter selection in $e$-value calculation and complete algorithm} \label{section.choice.of.tunings}

The proposed eDS procedure involves three tuning parameters: the mirror thresholding level $\alpha_{\mathrm{thres}} \in (0, 1)$, and two non-negative offset parameters $\epsilon_{1} \ge 0$ and $\epsilon_{2} > 0$ in \eqref{eq.knockoff.threshold} and \eqref{eq.ac.e.value}. While our asymptotic theoretical guarantees in Section~\ref{sec.asymptotic.properties} hold for any fixed choices of $\alpha_{\mathrm{thres}} \in (0, 1)$, $\epsilon_1 \ge 0$, and $\epsilon_2 > 0$, carefully calibrating these parameters optimizes finite-sample power while maintaining robust FDR control.

As detailed in \ref{sec.supp.tuning.eds}, setting $\alpha_{\mathrm{thres}} = \alpha_1 / 2$ consistently achieves satisfactory power across diverse simulation configurations. The parameter $\epsilon_1$ acts as a pseudo-count for false discoveries to mitigate finite-sample anti-conservativeness. To avoid the threshold phenomenon \citep{luo2022improving} and concentrate $e$-values on strong signals, heuristic arguments in \ref{sec.supp.tuning.eds} suggest setting $\epsilon_1 = \alpha_{\mathrm{thres}}$, and it indeed delivers stable performance in our empirical studies. The offset $\epsilon_2$ stabilizes the denominator in \eqref{eq.ac.e.value}, preventing erratic compound $e$-values when few negative mirror statistics occur. 

Based on theoretical insights and extensive simulations, we recommend the following default parameters:
\begin{itemize}
    \item \emph{Multilayer FDR control} (target levels $\alpha_1, \dots, \alpha_M$): set $B = 20$, $\alpha_{\mathrm{thres}} = \epsilon_1 = \alpha_1 / 2$, and $\epsilon_2 = \alpha_1$ (e.g., $\alpha_{\mathrm{thres}} = \epsilon_1 = 0.1$, $\epsilon_2 = 0.2$ for $\alpha_1 = 0.2$).
    \item \emph{Single-layer FDR control} (target level $\alpha$): set $B = 20$, $\alpha_{\mathrm{thres}} = \epsilon_1 = \alpha / 2$, and $\epsilon_2 = \alpha + 0.05$ (e.g., $\alpha_{\mathrm{thres}} = \epsilon_1 = 0.1$, $\epsilon_2 = 0.25$ for $\alpha = 0.2$).
\end{itemize}

The complete eDS procedure is summarized in Algorithm~\ref{alg:eDS}.

\begin{algorithm}
\caption{The eDS procedure}
\label{alg:eDS}
\vspace{.3em}
1. Set the number of splits $B = 20$. 
For individual-level FDR control with target level $\alpha$, 
set $\alpha_{\mathrm{thres}} = \epsilon_{1} = \alpha / 2$ and $\epsilon_{2} = \alpha+0.05$. 
For multilayer FDR control with target levels $\alpha_{1}, \dots, \alpha_{M}$, 
set $\alpha_{\mathrm{thres}} = \epsilon_{1} =\alpha_{1} / 2$ and $ \epsilon_2 =\alpha_1$.

2. For each split $b = 1, \dots, B$, compute the debiased lasso estimators 
$\tilde{\beta}_{j,b}^{(1)}$, $\tilde{\beta}_{j,b}^{(2)}$ 
and the corresponding variance estimators 
$\tilde{\sigma}_{j,b}^{2(1)}$, $\tilde{\sigma}_{j,b}^{2(2)}$ 
for both halves and all covariates $j = 1, \dots, p$.

3. For each split $b = 1, \dots, B$ and covariate $j = 1, \dots, p$, 
compute the normalized debiased lasso estimators
\[
\check{\beta}_{j,b}^{(1)} = \frac{\tilde{\beta}_{j,b}^{(1)}}{\tilde{\sigma}_{j,b}^{(1)}}, 
\quad\quad
\check{\beta}_{j,b}^{(2)} = \frac{\tilde{\beta}_{j,b}^{(2)}}{\tilde{\sigma}_{j,b}^{(2)}},
\]
and define the data-splitting statistic
\[
M_{j,b} = 
\mathrm{sign}(\check{\beta}_{j,b}^{(1)} \check{\beta}_{j,b}^{(2)}) 
\, f(\check{\beta}_{j,b}^{(1)}, \check{\beta}_{j,b}^{(2)}).
\]

4. For each split $b = 1, \dots, B$, compute the threshold
\[
T_{b} = \inf\left\{ 
t > 0 : 
\frac{\epsilon_{1} + \sum_{j\in [p]} \mathbf{1}(M_{j,b} \le -t)}
{\sum_{j\in [p]} \mathbf{1}(M_{j,b} \ge t)}
\le \alpha_{\mathrm{thres}}
\right\}.
\]

5. For $j = 1, \dots, p$, compute
\[
e_{j,b} = 
p \frac{\mathbf{1}(M_{j,b} \ge T_{b})}
{\max\left\{ \epsilon_{2}, \sum_{k\in [p]} \mathbf{1}(M_{k,b} \le -T_{b}) \right\}}, 
\quad\quad b = 1, \dots, B,
\]
and
\[
\overline{e}_{j} = \frac{1}{B} \sum_{b=1}^{B} e_{j,b}.
\]

6. Input $\overline{e}_{j}$, $j = 1, \dots, p$, 
into the $e$-filter to obtain the rejected covariates and groups.
\end{algorithm}

\section{Asymptotic properties}
\label{sec.asymptotic.properties}
We now establish the theoretical properties of the eDS procedure. We consider the high-dimensional asymptotic regime where the sample size $n$ and the number of predictors $p$ diverge to infinity simultaneously while the number of hierarchical layers $M$ remains fixed. Since subjects are assumed to be independent and identically distributed, let $\mathbf{X} = (X_{1}, \dots, X_{p})^{\top}$ denote the covariate vector of a generic individual. Define $\mathcal{H}_1$ to be the index set of non-null covariates, and let $p_{0} = |\mathcal{H}_{0}|$ and $p_{1} =|\mathcal{H}_1|= p - p_{0}$ denote the numbers of null and non-null covariates, respectively. We further define $\mathcal{H}_{1,\mathrm{strong}}$ as the largest subset of non-null covariates whose signal magnitudes satisfy 
\begin{equation} \label{eq.strong.signal}
\sqrt{n / \log p}\min_{j \in \mathcal{H}_{1,\mathrm{strong}}} |\beta_{j}^{\ast}| \longrightarrow \infty,
\end{equation}
and let $p_{1,\mathrm{strong}} = |\mathcal{H}_{1,\mathrm{strong}}|$. In addition, we let $\Theta = H^{\ast-1}$ denote the asymptotic covariance matrix of the debiased lasso estimator $\tilde{\beta}$.

To establish the asymptotic validity of eDS, we impose mild regularity conditions standard in high-dimensional survival regression and multiple testing. Specifically, these conditions encompass: (i) uniformly bounded covariates and cumulative hazards \citep{bradic2011regularization, fang2017testing}; (ii) sparsity conditions for the decorrelation vector $w^{j\ast}$ and the matrix $\Theta$ \citep{van2014asymptotically, dai2023scale}; (iii) bounded eigenvalues for the Cox information matrix $H^{\ast}$ \citep{fang2017testing}; and (iv) biological constraints on the growth and distribution of group sizes across layers \citep{karczewski2020mutational, li2024kernel}. The formal mathematical formulations of these conditions (Assumptions \ref{assump.eds.1}--\ref{assump.eds.7}) along with their theoretical and biological justifications are detailed in \ref{sec.supp.assumptions}.

The following theorem guarantees that eDS asymptotically achieves multilayer FDR control.

\begin{theorem} \label{thm.eds}
For any multilayer FDR control levels $\alpha_{1}, \dots, \alpha_{M} \in (0, 1)$, under Assumptions \ref{assump.eds.1}--\ref{assump.eds.7} in \ref{sec.supp.assumptions}, we have 
\[
\limsup_{n,p \to \infty} \mathrm{FDR}_{m} \le \alpha_{m}, \quad \text{for all } m = 1, \dots, M,
\]
for the eDS procedure outlined in Algorithm~\ref{alg:eDS}, with any fixed tuning parameters $\alpha_{\mathrm{thres}} \in (0, 1)$, $\epsilon_{1} \ge 0$, $\epsilon_{2} > 0$, and fixed number of splits $B \ge 1$.
\end{theorem}

Theorem~\ref{thm.eds} guarantees that our method asymptotically controls the multilayer FDR at the desired levels. In particular, when $M = 1$ and all groups are singletons, Theorem~\ref{thm.eds} also guarantees individual-level FDR control. Notably, the multiple data-splitting (MDS) method of \citet{dai2023scale} requires signal magnitudes to be ``well-separated'' ($\max_{j \notin \mathcal{H}_{1,\mathrm{strong}}} \sqrt{n}|\beta_j^*| \le C$ for some constant $C>0$). Under this condition, the proof of Proposition 4.3 in the
supplementary material of \citet{dai2023scale} (Eqs.~(40) and (41) as well as ``$\Pr(\max_{i\in S_1 \backslash S_{1,\mathrm{strong}}}I_i=0)\to 1$" when $n,p\to \infty$) shows that
MDS rejects at most one null covariate with probability tending to one. Under this condition, MDS rejects at most one null with probability tending
to one, so with $K$ strong signals its realized FDP is at most $1/(K+1)$,
often well below the nominal $\alpha$; this conservativeness means that MDS could set an unnecessarily high mirror statistic
cutoff and miss weaker signals. eDS does not have this
at-most-one-null restriction, and thus may make better use of the FDR budget,
which helps explain its higher power in our simulations.

The proof of Theorem~\ref{thm.eds} (presented in \ref{sec.web.appendix.c.5}) builds upon the theory of asymptotic compound $e$-values \citep{ignatiadis2024asymptotic, ren2024derandomised}. For each split $b = 1, \dots, B$, the constructed statistics $\{e_{j,b}\}_{j=1}^p$ are shown to be valid asymptotic compound $e$-values, satisfying
\begin{equation} \label{eq.asymp.com.e.value}
\limsup_{n,p \to \infty} \frac{1}{p} \sum_{j \in \mathcal{H}_{0}} \mathbb{E}[e_{j,b}] \le 1.
\end{equation}
Because the arithmetic mean of compound $e$-values remains a compound $e$-value, \eqref{eq.asymp.com.e.value} implies that $\limsup_{n,p \to \infty} \frac{1}{p} \sum_{j \in \mathcal{H}_0} \mathbb{E}[\overline{e}_j] \le 1$, ensuring individual-level FDR control \citep{ren2024derandomised}.

Crucially, extending FDR control to multilayer structures under the Cox model requires valid group-level statistics, i.e., satisfying the counterpart of \eqref{eq.asymp.com.e.value} at each group level. The $e$-filter \citep{gablenz2025catch} computes group statistics as within-group averages:
\begin{equation} \label{eq.group.e.value}
e_{\mathcal{A}_{g}^{m}} = \frac{1}{|\mathcal{A}_{g}^{m}|} \sum_{j \in \mathcal{A}_{g}^{m}} e_{j},
\end{equation}
since $\mathbb{E}[e_j] \le 1$ for all $j \in \mathcal{H}_0$ implies $\mathbb{E}[e_{\mathcal{A}_g^m}] \le 1$ for every null $\mathcal{A}_{g}^{m}$, satisfying \eqref{eq.asymp.com.e.value} and its group-level counterparts. However, constructing non-conservative individual $e$-values in high-dimensional regression is challenging. Individual compound $e$-values do not generally preserve the compound property under group averaging when group sizes vary. Therefore, existing compound $e$-value-based multilayer FDR control approaches \citep{gablenz2025catch, yu2024generalized} compute group compound $e$-values directly from group knockoff statistics, which fail under survival censoring without restrictive assumptions. In contrast, under Assumptions \ref{assump.eds.1}--\ref{assump.eds.7}, we rigorously establish that the data-splitting mirror statistics and group averaging in \eqref{eq.group.e.value} jointly yield individual- and group-level asymptotic compound $e$-values:
\[
\limsup_{n,p \to \infty} \frac{1}{G_{m}} \sum_{g \in \mathcal{H}_{0}^{m}} \mathbb{E}[e_{\mathcal{A}_{g}^{m}}] \le 1 \quad \text{for all } m = 1, \dots, M,
\]
thereby guaranteeing simultaneous multilayer FDR control under the $e$-filter. Detailed proofs are provided in \ref{sec.web.appendix.c.5}.

\section{Simulations} \label{section.simulations}
We conduct numerical experiments to evaluate the finite-sample performance of the proposed eDS procedure. To mimic applications to genome-wide association studies, we perform two layers of FDR control: (1) individual-level (SNP-level) and (2) group-level (gene-level). We consider two dimensional regimes: $(n, p) = (400, 600)$ with 60 groups (20 groups each of size 5, 10, and 15), and $(800, 1200)$ with 80 groups (16 groups each of size 5, 10, 15, 20, and 25).

\begin{figure}[htb] 
\centering
\includegraphics[scale = 0.4]{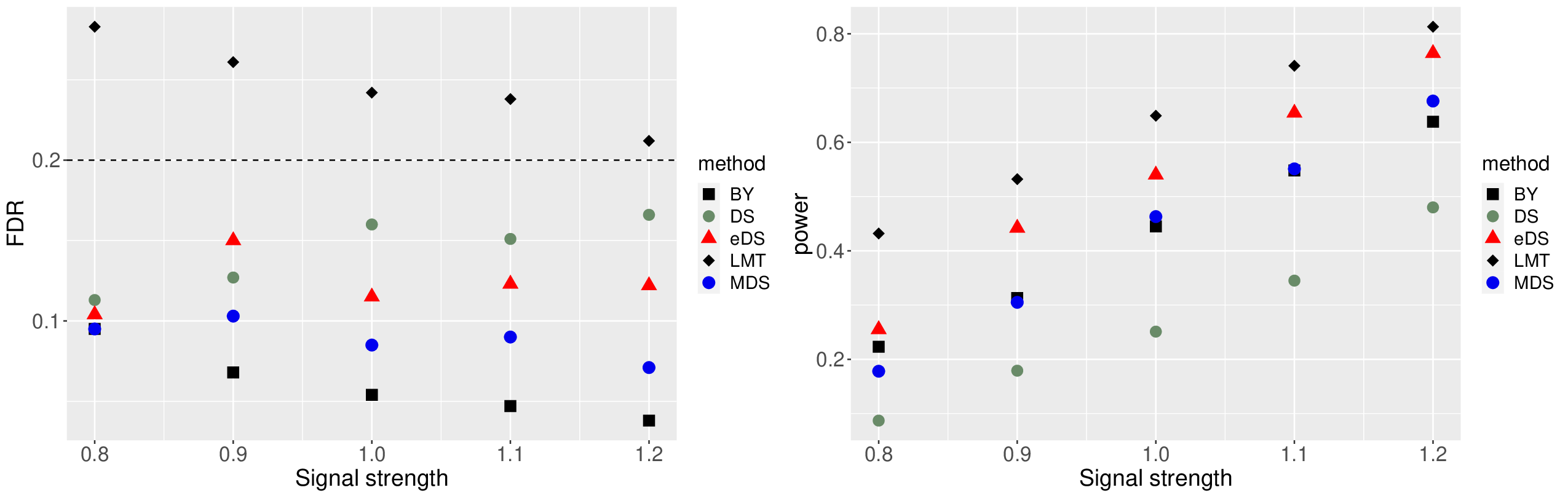} 
  \caption{Empirical individual-level FDRs and powers for $(n, p, \rho, p_1) = (400, 600, 0.9, 10)$. Nominal FDR level $\alpha=0.2$ was used.} \label{figure.1.eds}
\end{figure}

\begin{figure}[htb] 
\centering
\includegraphics[scale = 0.4]{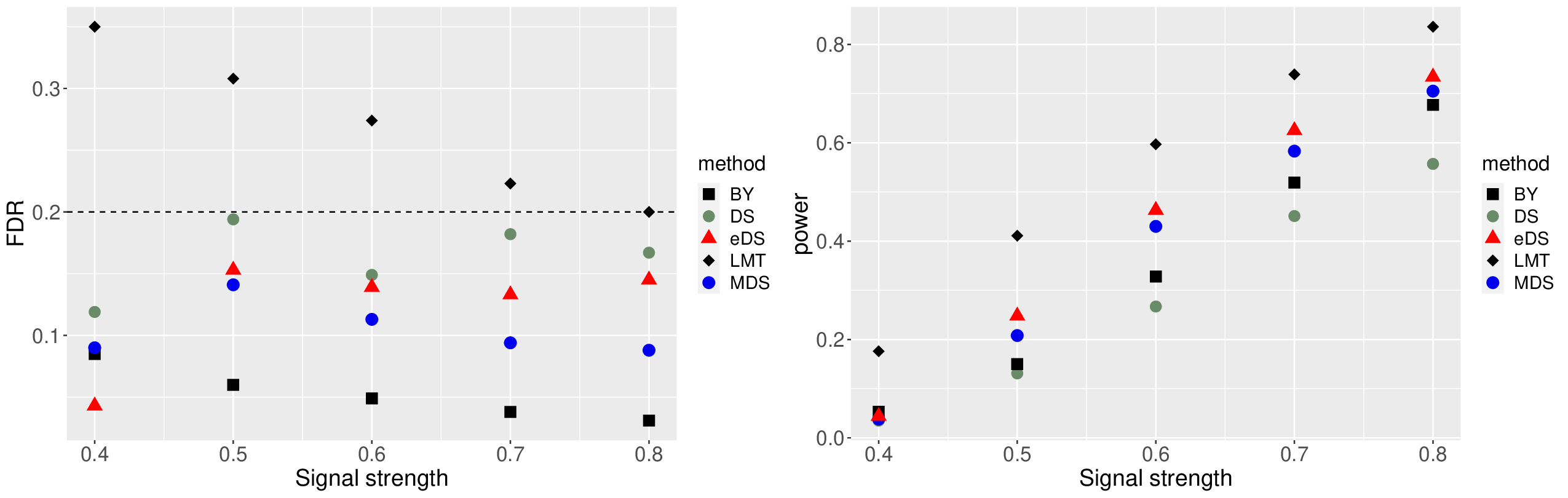} 
  \caption{Empirical individual-level FDRs and powers for $(n, p, \rho, p_1) = (800, 1200, 0.9, 20)$. Nominal FDR level $\alpha=0.2$ was used.} \label{figure.2.eds}
\end{figure}

Predictor features are generated by trichotomizing elements of a Gaussian vector with a block-diagonal AR(1) covariance matrix $\Sigma$ into minor allele counts $\{0, 1, 2\}$ under Hardy--Weinberg equilibrium, with minor allele frequencies sampled from $\mathrm{Unif}(0.05, 0.20)$. Here $\Sigma$ has elements being $\Sigma_{ij} = \rho^{|i-j|}$ ($\rho = 0.9$)  within each gene group $\mathcal{A}_g^2$ and zero across different groups. Event times are generated from a Cox model with a Weibull baseline hazard $\Lambda(t \mid \mathbf{X}) = (\eta t)^{\kappa} \exp(\beta^{*\top}\mathbf{X})$ ($\eta = 1, \kappa = 1.5$), with $p_1$ non-null covariates. 
For each simulation setting, all nonzero regression coefficients share the
same magnitude: half equal $A$ and half equal $-A$, where $A>0$ is the
signal strength. $A$ ranges from $0.4$ to $0.8$ with increment of $0.1$ in Figures~\ref{figure.1.eds} and~\ref{figure.3.eds}, and $0.8$ to
$1.2$ with increment of $0.1$ in Figures~\ref{figure.2.eds} and~\ref{figure.4.eds}. Censoring times  are generated conditionally on covariates to yield approximately 28\% censoring. Complete mathematical specifications of the hazard function, covariate-dependent censoring mechanism, and additional configurations (weak signal regimes and $\rho = 0.8$ with dense/sparse signals) are detailed in \ref{sec.supp.simulations}.

All competing methods, which are specified below, utilize the same debiased lasso estimator (Section~\ref{sec.debiased.lasso.estimator}) as eDS uses. For multiple-data-splitting-based methods, $B = 20$ splits are used. Empirical FDR and power (average true positive rate) are evaluated over 100 Monte Carlo replications.

\subsection{Individual-level FDR control}
We set the nominal FDR level to $\alpha = 0.2$ and compare eDS ($\alpha_{\mathrm{thres}} = \epsilon_1 = 0.1, \epsilon_2 = 0.25$) against: (i) the Benjamini--Yekutieli procedure \citep{benjamini2001control} applied to $p$-values of debiased lasso-based Wald tests (BY); (ii) the localized mirror testing procedure of \citet{ma2021global} (LMT); (iii) single data-splitting (DS) mirror \citep{dai2023scale}; and (iv) multiple data-splitting (MDS) mirror \citep{dai2023scale}. 

As shown in Figures~\ref{figure.1.eds} and~\ref{figure.2.eds}, LMT fails to control the FDR across most settings, and BY loses control when signal magnitudes are small (Web Figure~\ref{Figure.S1.eds}). This inflation occurs because debiased lasso $p$-values deviate from uniformity under the null in high-dimensional finite samples \citep{candes2018panning, dai2023scale}. Conversely, eDS, DS, and MDS rigorously maintain FDR control across all configurations. Among these valid procedures, eDS achieves substantially superior power, demonstrating the efficiency of derandomized compound $e$-value aggregation.

\subsection{Multilayer FDR control}
We set nominal levels to $\alpha_1 = \alpha_2 = 0.2$ and compare eDS ($\alpha_{\mathrm{thres}} = \epsilon_1 = 0.1, \epsilon_2 = 0.2$) with: (i) the $p$-filter \citep{barber2017p} applied to debiased lasso $p$-values; (ii) an ad-hoc multilayer extension of the single data-splitting mirror (DS) \citep{dai2023scale}; and (iii) an ad-hoc multilayer extension of multiple data-splitting mirror (MDS) \citep{dai2023scale}. Specifically, our multilayer DS extension utilizes the multilayer knockoff filter \citep{katsevich2019multilayer} but replaces its input, individual and group knockoff statistics, with individual mirror statistics $M_j$ $(j=1,\ldots,p)$ and group-averaged mirror statistics $M_{\mathcal{A}^m_g}:=\sum_{j\in \mathcal{A}^m_g}M_{j}/|\mathcal{A}^m_g|$ respectively. The multiplayer MDS extension also utilizes the multilayer knockoff filter \citep{katsevich2019multilayer} but with across-split averaged individual mirror statistics $\overline{M}_j := (\sum_{b=1}^{B}M_{j,b})/B$ $(j=1,\ldots,p)$ and their group means $\overline{M}_{\mathcal{A}^m_g}:=\sum_{j\in \mathcal{A}^m_g}\overline{M}_{j}/|\mathcal{A}^m_g|$ as input.

\begin{figure}[htb] 
\centering
\includegraphics[scale = 0.4]{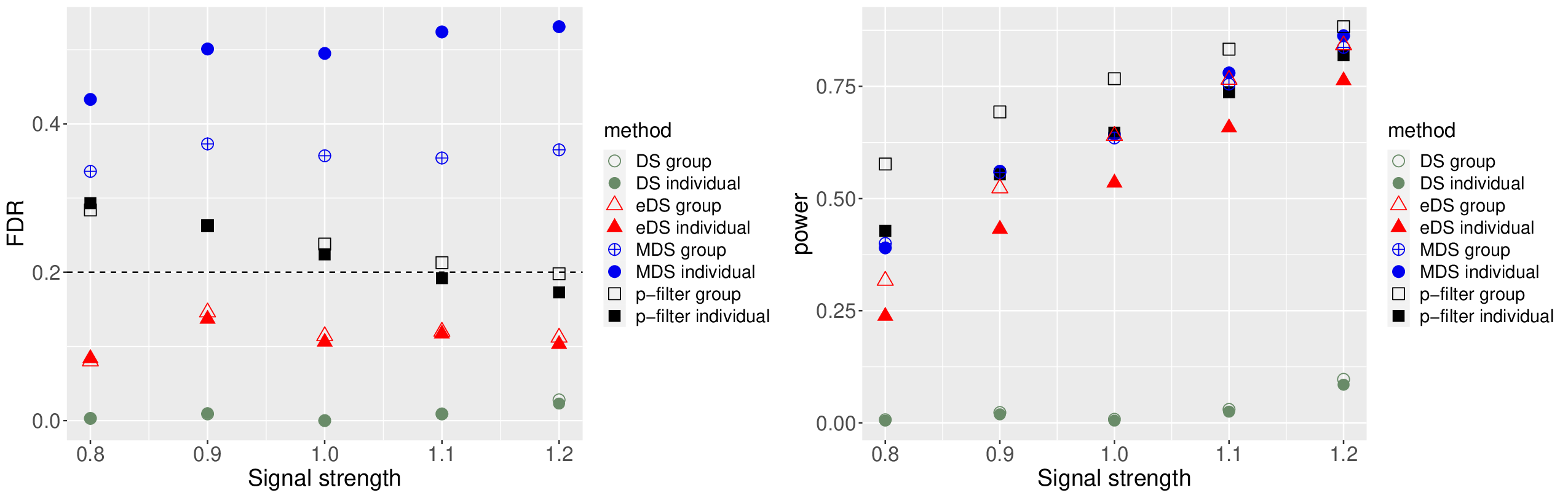} 
  \caption{Empirical FDRs and powers for $(n, p, \rho, p_1) = (400, 600, 0.9, 10)$ under the multilayer FDR control. Nominal FDR levels $\alpha_1=\alpha_2=0.2$ were used.} \label{figure.3.eds}
\end{figure}

\begin{figure}[htb] 
\centering
\includegraphics[scale = 0.4]{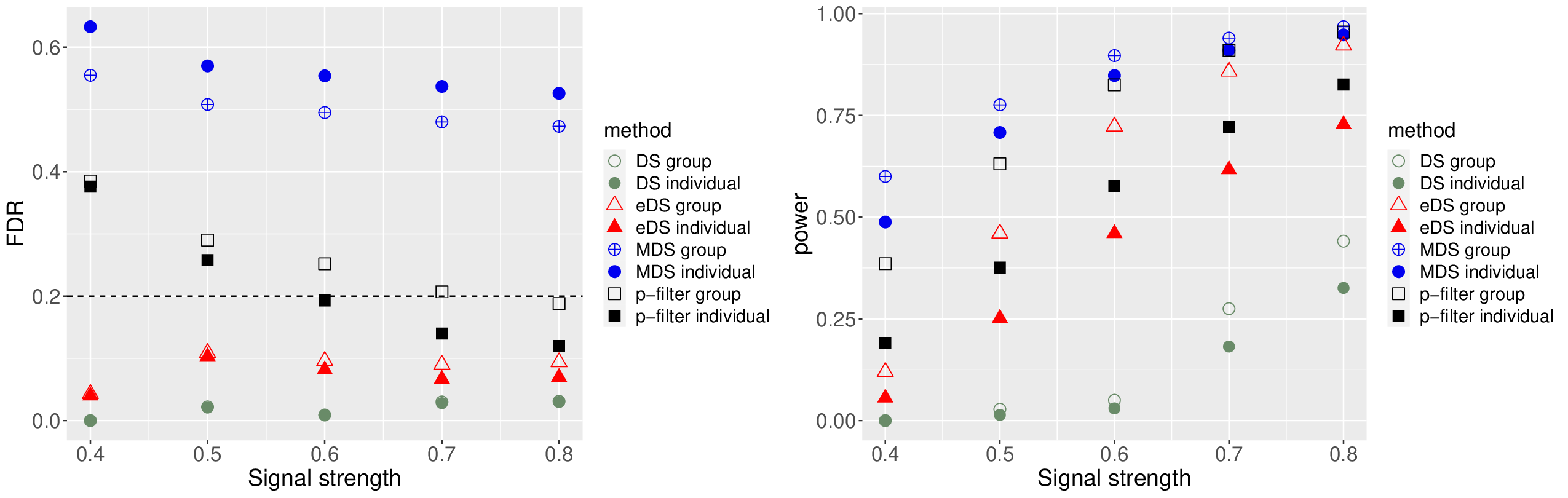} 
  \caption{Empirical FDRs and powers for $(n, p, \rho, p_1) = (800, 1200, 0.9, 20)$ under the multilayer FDR control. Nominal FDR levels $\alpha_1=\alpha_2=0.2$ were used.} \label{figure.4.eds}
\end{figure}

Figures~\ref{figure.3.eds} and~\ref{figure.4.eds} display the empirical FDR and power. Again, because debiased lasso null $p$-values deviate from uniformity in high-dimensional finite samples \citep{candes2018panning,dai2023scale}, the $p$-filter loses both individual- and group-level FDR control under small-to-moderate signals. The ad hoc MDS procedure fails to control individual- and group-level FDR as well, while DS is excessively conservative. In contrast, eDS is the only method that strictly controls FDR at both layers across all settings while delivering robust, competitive power.

\section{Application to the ROSMAP Data}
\label{section.application.rosmap}
We apply the proposed eDS procedure to the Religious Orders Study and Memory and Aging Project (ROSMAP) dataset to discover genetic variants and genes independently associated with time from baseline to MCI.

The clinical cohort comprises $n = 1,540$ eligible individuals after excluding subjects with baseline cognitive impairment and adjusting for sex, cohort (ROS/MAP), baseline age, and education (coded as: 0 if years $\le$ 12; 1 if 12 $<$ years $\le$ 16; 2 if years $>$ 16); 1,033 subjects (67.1\%) were right-censored (full cohort details and quality control procedures are provided in \ref{sec.supp.rosmap}). For genomic predictors, standard quality control (minor allele frequency $\ge 0.01$, Hardy--Weinberg equilibrium $p \ge 10^{-6}$, genotype call rate $\ge 0.99$) and imputation yielded 619,997 SNPs mapped to genes (genomic range$\pm 5$~kb) under hg19. To ensure computational tractability in ultra-high dimensions, we chose only the genetic variants in the late-onset Alzheimer's disease GWAS Catalog \citep{sollis2023nhgri} with a $p < 5\times 10^{-8}$ to enter the Cox model as genetic predictors, resulting in 1,278 SNPs (57 genes) and the \emph{APOE}-$\varepsilon$4 allele count. These genetic predictors and the four non-genetic covariates lead to $p = 1,283$ predictors grouped into 62 sets.

Under individual-level FDR control ($\alpha = 0.2$, $B = 20$), Table~\ref{table.1.rosmap} summarizes the selections. The data-splitting methods (DS, MDS) yield zero discoveries. The BY procedure identifies only Baseline Age, missing the primary genetic risk determinant \emph{APOE}-$\varepsilon$4 \citep{bird2018alzheimer, raulin2022apoe}. Both LMT and eDS select Baseline Age and \emph{APOE}-$\epsilon$4. Furthermore, eDS uniquely identifies two additional SNPs: rs11674347 (in \emph{INPP5D}) and rs11085841 (in \emph{CACNA1A}), both in linkage disequilibrium with known neurodegenerative risk variants \citep{kang2021potential, olufunmilayo2023inpp5d}.

Under multilayer FDR control ($\alpha_1 = \alpha_2 = 0.2$), Table~\ref{table.2.rosmap} reports findings. The ad hoc multilayer extensions of DS and MDS make no discoveries, while $p$-filter and eDS both confirm Baseline Age and \emph{APOE}-$\varepsilon$4. When adopting $\epsilon_2 = 0.175$ (which preserves FDR control across all simulation settings; see \ref{sec.web.appendix.d.5}), eDS simultaneously discovers rs11674347 at the SNP level and \emph{INPP5D} at the gene level. The \emph{INPP5D} gene plays an established functional role in microglial neuroinflammation in Alzheimer's pathology \citep{tsai2021inpp5d, dabin2024loss, soni2024inpp5d}, illustrating the capacity of eDS to uncover coordinated multi-scale genetic architectures under heavy survival censoring.

\begin{table}
\caption{Selected covariates/SNPs and corresponding groups/genes in the ROSMAP analysis with individual-level FDR control, with nominal FDR level $\alpha=0.2$.}
\label{table.1.rosmap}
\begin{center}
\begin{tabular}{ccccccc}
Covariate/SNP & Corresponding Group/Gene &  BY & LMT & DS & MDS & eDS \\ \hline
Baseline Age & Baseline Age & \Checkmark &  \Checkmark  &  &  &\Checkmark\\
\emph{APOE}-$\varepsilon$4 & \emph{APOE}-$\varepsilon$4 & \Checkmark &   &  &  & \Checkmark \\
rs11674347 & \emph{INPP5D} &  &    & & &\Checkmark\\
rs11085841 & \emph{CACNA1A} &  &  & & &\Checkmark\\
\hline
\end{tabular}
\end{center}
\end{table}

\begin{table}
\caption{Selected covariates/SNPs and groups/genes in the ROSMAP analysis with multilayer FDR control, with nominal FDR levels $\alpha_1=\alpha_2=0.2$.}
\label{table.2.rosmap}
\begin{center}
\begin{tabular}{ccccccc}
Covariate/SNP & Group/Gene &  $p$-filter & DS & MDS & eDS & eDS ($\epsilon_2=0.175$) \\ \hline
Baseline Age & Baseline Age & \Checkmark &   &  & \Checkmark &\Checkmark\\
\emph{APOE}-$\varepsilon$4 & \emph{APOE}-$\varepsilon$4 & \Checkmark &   &  & \Checkmark & \Checkmark \\
rs11674347 & \emph{INPP5D} &  &    & & &\Checkmark\\
\hline
\end{tabular}
\end{center}
\end{table}

\section{Discussion}
\label{section.discussion}
We have developed eDS, an error-controlled multiple testing framework that simultaneously controls group- and individual-level false discovery rates under high-dimensional Cox proportional hazards models with right-censored outcomes. By integrating debiased lasso-based data-splitting mirror statistics with derandomized compound $e$-values, eDS avoids the restrictive independence assumption between censoring time and null predictors required by knockoff methodologies, and mitigates the sensitivity to the null distribution deviation suffered by $p$-value-based procedures.

Our methodology extends naturally to other high-dimensional survival frameworks admitting asymptotically normal debiased estimators, including the additive hazards model \citep{zhong2015tests}, the accelerated failure time model \citep{chai2019inference}, and the stratified Cox model \citep{xia2023debiased}. Extending eDS to more complex censoring regimes, such as interval-censored data \citep{huang1996efficient} or panel count data \citep{zeng2021maximum}, remains an open challenge due to the lack of closed-form profile likelihoods and non-trivial lasso oracle inequalities in those settings \citep{pak2024variable}.

Several methodological avenues warrant future investigation. First, developing data-driven calibration procedures for the offset parameter $\epsilon_2$ is of practical importance. While our default choices ($\epsilon_2 = \alpha + 0.05$ for single-layer FDR and $\epsilon_2 = \alpha_1$ for multilayer FDR) provide robust finite-sample performance across diverse settings, the optimal $\epsilon_2$ naturally depends on the unknown sparsity level $p_1$, signal magnitude, the number of sample splits $B$, and the number of feature-group layers $M$. A pragmatic strategy might be to generate discovery paths across candidate values of $\epsilon_2$ and apply model selection criteria such as AIC or BIC. 
The dependence on $M$ arises because adding layers imposes additional
simultaneous constraints on the rejection set of the $e$-filter: a
covariate must meet the group-level threshold at every layer. Holding
the data and the $e$-value construction fixed, a value of $\epsilon_2$
that is appropriate for single-layer FDR control may therefore be
conservative for two layers and overly conservative for more layers.
Consequently, a single default for $\epsilon_2$ may not be optimal
across different numbers of layers, and a layer-dependent
rule is desirable. Designing such a rule is non-trivial because the
selection criterion must account for the full multilayer rejection set
and the joint constraints across layers, rather than the fit of a
single-layer model. Investigating the behavior of eDS  coupled with alternative debiased lasso estimators for survival models \citep{kong2021high, yu2021confidence, zhang2022projection, xia2023statistical} is another interesting direction.

While model-X knockoffs lack theoretical guarantees for censored data when censoring depends on null predictors, developing valid knockoff methodologies for survival outcomes remains an important research topic. Promising strategies include constructing variable importance statistics tailored directly to censored outcomes \citep{wolock2025assessing}, or leveraging conformal prediction frameworks \citep{vovk2005algorithmic, lei2018distribution, barber2021predictive}. In particular, under Type I censoring where the potential censoring time $C$ is observed, \citet{candes2023conformalized} showed that for any fixed threshold $c_0$, $\min(T, c_0) = \min(Y, c_0)$ on the subpopulation with $C \ge c_0$. Applying knockoff procedures to the subsample
\[
\{(\mathbf{X}_i, \min(Y_i, c_0)) : C_i \ge c_0,\, i = 1, \dots, n\}
\]
could therefore yield finite-sample FDR control. For general random censoring, integrating inverse probability of censoring weighting (IPCW) techniques \citep{cwiling2025comprehensive} into knockoff feature generation offers an appealing route forward.

\section*{Declaration of the use of generative AI and AI-assisted technologies}

During the preparation of this work the author used ChatGPT 5, Gemini 3.8 Flash, Gemini 4 Hydrogen and DeepSeek V4.1 Flash 1214 in order to polish the manuscript for linguistic expression. After using this service the author reviewed and edited the content as necessary and take full responsibility for the content.

\section*{Acknowledgements}

This work was supported in part by National Institutes of Health (R56AG075803) and by the National Science Foundation (DMS-1915099). The results published here are based on genetic data obtained from The AD Knowledge Portal (https://doi.org/10.7303/9618239) and phenotypic data obtained from Rush Alzheimer’s Disease Center Research Resource Sharing Hub (www.radc.rush.edu). These study data were provided by the Rush Alzheimer’s Disease Center, Rush University Medical Center, Chicago. Data collection was supported through funding by NIA grants P30AG10161 (ROS), R01AG15819 (ROSMAP; genomics and RNAseq), R01AG17917 (MAP), R01AG30146, P30AG072975, the Illinois Department of Public Health (ROSMAP), and the Translational Genomics Research Institute (genomic). 

\FloatBarrier
\bibliography{biomsample}




\label{manuscript.lastpage}

\end{document}






\pagerange{\pageref{supplement.firstpage}--\pageref{supplement.lastpage}} 
\volume{64}
\pubyear{2008}
\artmonth{December}


\doi{10.1111/j.1541-0420.2005.00454.x}


\label{supplement.firstpage}



%



\maketitle


%

\section{Tuning parameter selection}
\label{sec.supp.tuning}

\subsection{Choosing the tuning parameter for constructing the debiased lasso estimator}
\label{sec.supp.tuning.debiased}
We now describe the criterion used to select the tuning parameter $\lambda_j$ in equation~\eqref{eq.tuning.second.debiased}. 
Let $\lambda_{\max}$ denote the maximum absolute value among the off-diagonal elements 
of the Hessian matrix $\nabla^{2}\mathcal{L}(\hat{\beta})$ evaluated at the lasso estimator, i.e.,
\[
\lambda_{\max} = \max_{i \neq j} \left| \nabla^{2}_{i,j} \mathcal{L}(\hat{\beta}) \right|.
\]
We then set $\lambda_{\min} = 0.005 \lambda_{\max}$ and generate a logarithmically spaced grid 
of 100 candidate values between $\lambda_{\min}$ and $\lambda_{\max}$:
\[
\lambda_{(l)} = \lambda_{\min} \left( \frac{\lambda_{\max}}{\lambda_{\min}} \right)^{(l-1)/99}, 
\quad l = 1, \dots, 100,
\]
so that $\lambda_{(1)} = \lambda_{\min}$ and $\lambda_{(100)} = \lambda_{\max}$.

We implement 5-fold cross-validation, partitioning the dataset into five disjoint subsets, which take turns to serve as testing data. 
For each $j = 1, \dots, p$, we compute $\hat{w}^j$ on the $k$th training subset 
using tuning parameter $\lambda_{(l)}$ as follows:
\[
\hat{w}_{(k,l)}^{j} 
= 
\argmin_{w \in \mathbb{R}^{p-1}}
\left\{
\frac{1}{2} w^{\top} \nabla^{2}_{-j,-j,(-k)} \mathcal{L}(\hat{\beta}) w 
- w^{\top} \nabla^{2}_{-j,j,(-k)} \mathcal{L}(\hat{\beta}) 
+ \lambda_{(l)} \|w\|_1
\right\},
\]
where $\nabla^{2}_{-j,-j,(-k)} \mathcal{L}(\hat{\beta})$ and 
$\nabla^{2}_{-j,j,(-k)} \mathcal{L}(\hat{\beta})$ 
are the corresponding submatrices of the Hessian matrix 
evaluated on the data excluding the $k$th testing subset.

For each fold, the cross-validation criterion for $\lambda_{(l)}$ is computed as
\[
L_{j,k,l} 
= 
\frac{1}{2} 
\hat{w}_{(k,l)}^{j\top} 
\nabla^{2}_{-j,-j,(k)} \mathcal{L}(\hat{\beta}) 
\hat{w}_{(k,l)}^{j}
- 
\hat{w}_{(k,l)}^{j\top} 
\nabla^{2}_{-j,j,(k)} \mathcal{L}(\hat{\beta}),
\]
where $\nabla^{2}_{-j,-j,(k)} \mathcal{L}(\hat{\beta})$ and 
$\nabla^{2}_{-j,j,(k)} \mathcal{L}(\hat{\beta})$ 
are computed only on the $k$th testing subset . 
The mean cross-validation criterion over all folds is then
\[
\overline{L}_{j,l} = \frac{1}{5} \sum_{k=1}^{5} L_{j,k,l},
\]
and the optimal index minimizing this criterion is defined as
\begin{equation} \label{eq.optimal.fake}
l_{\argmin}^{j} = \argmin_{l=1,\dots,100} \overline{L}_{j,l}.
\end{equation}

Rather than directly adopting \(l_{\arg\min}^{j}\), we found that using a slightly smaller \(l^{j}\) can improve finite-sample coverage. This observation aligns with the findings of \citet{shinkyu2025small}, although they studied linear regression. Inspired by the ``one-standard-error'' rule \citep[see p.\ 244 of][]{Hastie2009}, we adopt a ``two-standard-error'' correction as described below. We use two standard errors instead of one because for a Gaussian random variable approximately 95\% of observations lie within two standard errors of the mean.
Let
\[
\sigma_{j,(L)} 
= 
\sqrt{
\frac{1}{4} 
\sum_{k=1}^{5} 
\left( L_{j,k,l_{\argmin}^{j}} - \overline{L}_{j,l_{\argmin}^{j}} \right)^2
}
\]
be the sample standard deviation of the fold-wise criteria 
for the selected $\lambda_{l_{\argmin}^{j}}$. 
We then define
\[
l^j 
= 
\min \left\{
l \in [100] : 
\overline{L}_{j,l} 
\le 
\overline{L}_{j,l_{\argmin}^{j}} 
+ 
\frac{2}{\sqrt{5}} \sigma_{j,(L)}
\right\}.
\]
Below we show in a simple simulation study that, 
using $\lambda_{l^j}$ achieves significantly better empirical coverage 
for non-null covariates and comparable performance for null covariates, 
relative to $\lambda_{l_{\argmin}^{j}}$, the lasso tuning parameter $\lambda_0$, 
and the fixed choice $\sqrt{\log(p)/n}$. The complete procedure is summarized in Algorithm~\ref{alg:tuning} below.

\begin{algorithm}  
\caption{Choosing the tuning parameter $\lambda_{j}$ in (\ref{eq.tuning.second.debiased})} 
\label{alg:tuning}
\vspace{.3em}
1. Set 
$\lambda_{\max} = \max_{i \neq j} |\nabla^{2}_{i,j} \mathcal{L}(\hat{\beta})|$, 
$\lambda_{\min} = 0.005 \lambda_{\max}$, and 
$\lambda_{(l)} = \lambda_{\max} 
(\lambda_{\min}/\lambda_{\max})^{(l-1)/99}$ 
for $l = 1, \dots, 100$.

2. For each $j \in [p]$, $k \in [5]$, and $l \in [100]$, compute
\[
\hat{w}_{(k,l)}^{j}
=
\argmin_{w \in \mathbb{R}^{p-1}} 
\left\{
\frac{1}{2} 
w^{\top} 
\nabla^{2}_{-j,-j,(-k)} \mathcal{L}(\hat{\beta}) w 
- 
w^{\top} 
\nabla^{2}_{-j,j,(-k)} \mathcal{L}(\hat{\beta}) 
+ 
\lambda_{(l)} \|w\|_1
\right\},
\]
and
\[
L_{j,k,l}
=
\frac{1}{2} 
\hat{w}_{(k,l)}^{j\top} 
\nabla^{2}_{-j,-j,(k)} \mathcal{L}(\hat{\beta}) 
\hat{w}_{(k,l)}^{j}
- 
\hat{w}_{(k,l)}^{j\top} 
\nabla^{2}_{-j,j,(k)} \mathcal{L}(\hat{\beta}).
\]

3. For each $j \in [p]$, compute 
$\overline{L}_{j,l} = \frac{1}{5} \sum_{k=1}^{5} L_{j,k,l}$ 
and find 
$l_{\argmin}^{j} = \argmin_{l=1,\dots,100} \overline{L}_{j,l}$.

4. Compute the sample standard deviation
\[
\sigma_{j,(L)} 
= 
\sqrt{
\frac{1}{4} 
\sum_{k=1}^{5} 
\left( L_{j,k,l_{\argmin}^{j}} - \overline{L}_{j,l_{\argmin}^{j}} \right)^2
}.
\]

5. Set $\lambda_j = \lambda_{l^j}$, where
\[
l^j 
= 
\min \left\{
l \in [100] : 
\overline{L}_{j,l} 
\ge 
\overline{L}_{j,l_{\argmin}^{j}} 
- 
\frac{2}{\sqrt{5}} \sigma_{j,(L)}
\right\}.
\]
\end{algorithm}

We first consider a simulation setting identical to the one used in \ref{sec.web.appendix.d.4}, namely \((n,p,\rho,s)=(400,600,0.8,30)\). Signal magnitude is $0.6$. The nominal coverage is 95\%. We carried out 100 Monte Carlo runs to examine the empirical coverage of different choices of \(\lambda_{j}\). For each Monte Carlo replication, we also randomly split the sample into two halves and evaluated the empirical coverage of all choices of \(\lambda_{j}\) on each half. Thus, we obtained results from 200 effective runs under \((n,p,\rho,s)=(200,600,0.8,30)\) as well. 

We compared our proposed choice of $\lambda_{j}$ detailed in Algorithm~\ref{alg:tuning} (denoted as ``CV+correction'') with the following approaches: (i) $\lambda_{j}=\sqrt{\log p/n}$ used by \citet{fang2017testing} (denoted as ``Fixed''), (ii) $\lambda_{j}=\lambda_{0}$ used by \citet{van2014asymptotically}, where $\lambda_{0}$ is the tuning parameter for the lasso estimator (denoted as ``LASSO''), and (iii) $\lambda_{j}=\lambda_{l_{\arg\min}^{j}}$, where $l_{\arg\min}^{j}$ is defined in equation~\eqref{eq.optimal.fake} (denoted as ``CV''). Since \citet{xia2023statistical} reported that empirical coverage typically deteriorates as signal magnitude increases, we reported the empirical coverage separately for null and non-null covariates at each sample size. Table~\ref{table.tuning.coverage} summarizes our findings. Specifically, ``$n=200$, null'' and ``$n=400$, null'' represent the average empirical coverage across all null covariates for $n=200$ and $n=400$, respectively, whereas ``$n=200$, non-null'' and ``$n=400$, non-null'' represent the average empirical coverage across all non-null covariates for $n=200$ and $n=400$, respectively.

As shown in Table~\ref{table.tuning.coverage}, all four methods achieved satisfactory coverage for the null covariates when $n=400$, while CV and CV+correction performed better than Fixed and LASSO in terms of the empirical coverage of null covariates at the smaller sample size $n=200$. Regarding the empirical coverage of non-null covariates, Fixed and LASSO performed poorly. Although CV improved upon these two methods, its coverage remained well below the nominal level of 95\% at both sample sizes. In contrast, CV+correction was the only method that consistently achieved satisfactory performance for non-null covariates.

\begin{table}
\caption{Empirical coverage for different choice of $\lambda_j$ when \((n,p,\rho,p_1)=(400,600,0.8,30)\). Signal magnitude is $0.6$. The nominal coverage is 95\%.}
\label{table.tuning.coverage}
\begin{center}
\begin{tabular}{ccccccc}
Method &  $n=200$, null & $n=400$, null & $n=200$, non-null & $n=400$, non-null \\ \hline
Fixed &  0.874 & 0.972  & 0.332 & 0.416 \\
LASSO &  0.875 & 0.975  & 0.335 &  0.470\\
CV &  0.965 &  0.977  &  0.833 & 0.725\\
CV+correction & 0.939  & 0.951 & 0.920 & 0.906 \\
\hline
\end{tabular}
\end{center}
\end{table}

\subsection{Rationale for tuning parameter selection in the eDS procedure}
\label{sec.supp.tuning.eds}

The eDS procedure described in Section~\ref{section.methodology} of the main article involves three tuning parameters: 
$\alpha_{\mathrm{thres}}$, $\epsilon_{1}$, and $\epsilon_{2}$. 
Equation~\eqref{eq.knockoff.threshold} of the main article is a modification of Equation~(13) in \citet{ren2024derandomised}. 
By heuristic arguments, \citet{ren2024derandomised} demonstrate that when testing individual features via aggregating multiple knockoff-based $e$-values (corresponding to $M>1$ in our case), naively setting 
$\alpha_{\mathrm{thres}} = \alpha$ leads to a powerless procedure, where $\alpha$ 
is the target level in the individual FDR control problem. Their simulation results show 
that $\alpha_{\mathrm{thres}}$ being nearly zero or $\alpha$ 
yields extremely low power across all settings, whereas $\alpha_{\mathrm{thres}} = \alpha / 2$ 
consistently achieves high power. When evaluating FDR control across layers 
$m = 1, \dots, M$ with target levels $\alpha_{1}, \dots, \alpha_{M}$, 
our empirical investigations indicate that setting 
$\alpha_{\mathrm{thres}} = \alpha_{1} / 2$ yields robust performance. 
We thus adopt $\alpha_{\mathrm{thres}} = \alpha_{1} / 2$ as the default.

The parameter $\epsilon_{1}$ can be viewed as adding $\epsilon_{1}$ pseudo-null rejections. 
This offset prevents 
anti-conservative behaviour in finite samples. 
There are two competing considerations for selecting $\epsilon_{1}$:
\begin{enumerate}
    \item[(a)] \emph{Avoiding the threshold phenomenon to detect sparse signals:} We want $\epsilon_{1}$ to be sufficiently small so that discoveries remain possible even when only one or two true signals exist. Specifically, if one sets $\epsilon_{1} = 1$—as commonly done in knockoff+ and data-splitting heuristics to enforce conservative finite-sample supermartingale bounds \citep{dai2023scale}—achieving a finite threshold $T_{b} < \infty$ requires
    \[
    \alpha_{\mathrm{thres}} \ge \frac{1 + \sum_{j\in [p]} \mathbf{1}(M_{j,b} \le -T_{b})}{\sum_{j\in [p]} \mathbf{1}(M_{j,b} \ge T_{b})} \ge \frac{1}{\sum_{j\in [p]} \mathbf{1}(M_{j,b} \ge T_{b})},
    \]
    forcing $\sum_{j\in [p]} \mathbf{1}(M_{j,b} \ge T_{b}) \ge 1 / \alpha_{\mathrm{thres}}$ (e.g., at least $1 / 0.1 = 10$ positive mirror statistics for $\alpha_{\mathrm{thres}} = 0.1$). This issue, known as the \emph{threshold phenomenon} \citep{luo2022improving, ren2024derandomised}, implies that in sparse signal settings, $T_{b} = \infty$ for almost all splits, yielding $e_{j,b} = 0$ for all $j \in [p]$ and severely compromising power. Setting $\epsilon_{1} \le \alpha_{\mathrm{thres}}$ overcomes this bottleneck: with $\epsilon_{1} = \alpha_{\mathrm{thres}}$, the condition $\epsilon_{1} / \sum_{j\in [p]} \mathbf{1}(M_{j,b} \ge T) \le \alpha_{\mathrm{thres}}$ is met as soon as $\sum_{j\in [p]} \mathbf{1}(M_{j,b} \ge T) \ge 1$, allowing $T_{b} < \infty$ even when only a single strong signal is present.

    \item[(b)] \emph{Concentrating the $e$-value budget onto strong signals:} Conversely, $\epsilon_{1}$ should not be set too small (e.g., $\epsilon_{1} = 0$). When $T_{b} < \infty$, the total sum of $e$-values across all covariates in each split satisfies
    \begin{align*}
    \sum_{j\in [p]} e_{j,b} 
    &= p \frac{\sum_{j\in [p]} \mathbf{1}(M_{j,b} \ge T_{b})}
    {\max\left\{ \epsilon_{2}, \sum_{k\in [p]} \mathbf{1}(M_{k,b} \le -T_{b}) \right\}} \\
    &\approx \frac{p}{\alpha_{\mathrm{thres}}} 
    \cdot \frac{\epsilon_{1} + \sum_{k\in [p]} \mathbf{1}(M_{k,b} \le -T_b)}
    {\max\left\{ \epsilon_{2}, \sum_{k\in [p]} \mathbf{1}(M_{k,b} \le -T_{b}) \right\}} 
    \approx \frac{p}{\alpha_{\mathrm{thres}}}.
    \end{align*}
    Because the sum of $e_{j,b}$ in each split is approximately fixed at $p / \alpha_{\mathrm{thres}}$, if $\epsilon_{1}$ is chosen too small, the threshold $T_{b}$ may become overly permissive, spreading this fixed total weight thinly across many covariates with weakly positive mirror statistics. This produces numerous small, non-zero $e$-values, none of which is large enough to exceed the rejection threshold of the downstream $e$-filter, causing a power collapse (no rejections). A properly calibrated $\epsilon_{1} > 0$ increases $T_{b}$, filtering out borderline noise and concentrating the total weight $p / \alpha_{\mathrm{thres}}$ onto the few truly strong signals, which elevates their individual and group $e$-values and boosts power.
\end{enumerate}

In high signal-to-noise ratio (SNR) settings, setting a slightly larger offset, such as $\epsilon_{1} = 2 \alpha_{\mathrm{thres}}$, can allocate the e-value budget to a small number of strong signals and improve power, as observed in our heatmap plots of FDR and power in \ref{sec.web.appendix.d.6}. In contrast, realistic biomedical applications—including our ROSMAP dementia cohort—more closely reflect a low-SNR setting with sparse signals, where an excessively large $\epsilon_{1}$ risks triggering the threshold phenomenon. Thus, setting $\epsilon_{1} = \alpha_{\mathrm{thres}}$ may achieve an ideal balance between enabling sparse discoveries and concentrating $e$-value weights. We therefore adopt $\epsilon_{1} = \alpha_{\mathrm{thres}}$ as the default in both our numerical simulations and real data analyses.

The parameter $\epsilon_{2}$ prevents an infinite $e_{j,b}$ 
in equation~\eqref{eq.ac.e.value} of the main article. 
We employ 
$\max\left\{ \epsilon_{2}, \sum_{k\in [p]} \mathbf{1}(M_{k,b} \le -T_{b}) \right\}$ 
rather than the additive regularizer 
$\epsilon_{2} + \sum_{k\in [p]} \mathbf{1}(M_{k,b} \le -T_{b})$ 
in (\ref{eq.ac.e.value}), so that $\epsilon_{2}$ has no effect whenever at least one $M_{j,b}$ 
is below $-T_{b}$. 
Under this condition, from equation~\eqref{eq.knockoff.threshold} of the main article,
\[
\sum_{j\in [p]} \mathbf{1}(M_{j,b} \ge T_{b})
\ge \frac{\epsilon_{1} + \sum_{j\in [p]} \mathbf{1}(M_{j,b} \le -T_{b})}{\alpha_{\mathrm{thres}}}
\ge \frac{1 + \epsilon_{1}}{\alpha_{\mathrm{thres}}}
\ge \frac{1}{\alpha_{\mathrm{thres}}}.
\]
Since at least $1 / \alpha_{\mathrm{thres}}$ covariates are expected to be claimed as being 
relevant to the outcome, this typically occurs in high-SNR or large-sample settings, 
where additional conservatism is unnecessary and $\epsilon_{2} = 0$ 
is asymptotically valid.

If $\sum_{k\in [p]} \mathbf{1}(M_{k,b} \le -T_{b}) = 0$, then 
$e_{j,b} = p \mathbf{1}(M_{j,b} \ge T_{b}) / \epsilon_{2}$. 
If $\epsilon_{2}$ were chosen too small, $e_{j,b}$ would become excessively large, 
distorting the average $\overline{e}_{j}$ and inflating the FDR in finite samples. On the other hand, setting $\epsilon_2$ too large would lead to excessively small $e$-values, hindering the power of the eDS procedure.
Empirically, we find that setting $\epsilon_{2} = 0.25$ 
when $\alpha = 0.2$ for individual-level FDR control, 
and $\epsilon_{2} = 0.2$ when $\alpha_{1} = \alpha_{2} = 0.2$ 
for multilayer FDR control, performs robustly across different scenarios. 
In practice, we recommend setting $\epsilon_{2}$ slightly larger than $\alpha$  for individual-level FDR control (e.g., $\epsilon_{2} = \alpha + 0.05$), 
and approximately equal to $\alpha_{1}$ for multilayer FDR control 
(e.g., $\epsilon_{2} = \alpha_1$). 
Our heatmap results in \ref{sec.web.appendix.d.6} further suggest that a slightly smaller $\epsilon_{2}$ 
is preferable in low- or high-SNR settings, while a larger $\epsilon_{2}$ is beneficial for controlling (multilayer) FDR under moderate SNR.
Determining the optimal choice of $\epsilon_{2}$ remains an open question 
for future research.

An additional tuning parameter is the number of splits $B$. 
Ideally, one would prefer to use a large $B$ to further reduce randomness. 
However, since computing the debiased lasso estimator $\tilde{\beta}_{j}$ 
described in Section~\ref{sec.debiased.lasso.estimator} of the main article is computationally demanding, 
and Figure~4 of \citet{dai2023false} indicates that increasing $B$ 
from $20$ to $250$ improves power by less than $0.01$, 
we use $B = 20$ splits in both simulation and real data analyses.

\section{The $e$-filter} \label{sec.web.appendix.b}
To simplify notation and maintain consistency with \cite{gablenz2025catch},  we denote the $e$-values as $e_{1}, \dots, e_{p}$ instead of 
$\overline{e}_{1}, \dots, \overline{e}_{p}$ in Algorithm~\ref{alg:efilter}.

\begin{algorithm} 
\caption{The $e$-filter \citep{gablenz2025catch}}
\label{alg:efilter}
\vspace{.3em}
1. Given $e_{1}, \dots, e_{p}$, for each layer $m = 1, \dots, M$, compute
\[
e_{\mathcal{A}_{g}^{m}} = \frac{1}{|\mathcal{A}_{g}^{m}|} \sum_{j \in \mathcal{A}_{g}^{m}} e_{j}
\]
for all groups $\mathcal{A}_{g}^{m}$ on the $m$th layer.

2. For a candidate threshold $\mathbf{t} = (t_{1}, \dots, t_{M}) \in [0, \infty]^{M}$, 
define the candidate rejection set
\[
\mathcal{R}(\mathbf{t}) = \left\{ j \in [p] : e_{\mathcal{A}_{g(j)}^{m}} \ge t_{m} \ \text{for all } m = 1, \dots, M \right\},
\]
where $g(j)$ denotes the index of the group to which covariate $X_{j}$ belongs 
on the $m$th layer. The corresponding rejection set on the $m$th layer is
\[
\mathcal{R}_{m}(\mathbf{t}) = \left\{ g \in [G_{m}] : \mathcal{A}_{g}^{m} \cap \mathcal{R}(\mathbf{t}) \neq \emptyset \right\}.
\]

3. The set of admissible thresholds is defined as
\[
\hat{\mathcal{T}}(\alpha_{1}, \dots, \alpha_{M}) = 
\left\{ \mathbf{t} \in [0, \infty]^{M} : 
t_{m} |\mathcal{R}_{m}(\mathbf{t})| \ge G_m / \alpha_{m} \text{ for all } m \right\}.
\]

4. For each $m = 1, \dots, M$, define
\[
\hat{t}_{m} = \min \left\{ t_{m} \in [0, \infty] : 
\exists \, t_{1}, \dots, t_{m-1}, t_{m+1}, \dots, t_{M} 
\text{ such that } (t_{1}, \dots, t_{M}) \in 
\hat{\mathcal{T}}(\alpha_{1}, \dots, \alpha_{M}) \right\}.
\]

5. Let $\hat{\mathbf{t}} = (\hat{t}_{1}, \dots, \hat{t}_{M})$. 
The final rejection set for covariates is $\mathcal{R}(\hat{\mathbf{t}})$.

\end{algorithm}

\section{Proof of theoretical results}

\subsection{Regularity assumptions for Theorem \ref{thm.eds}}
\label{sec.supp.assumptions}

We state here the formal regularity assumptions required for Theorem \ref{thm.eds} of the main article, along with their biological and methodological motivations. Recall that $w^{j\ast} = H_{-j,-j}^{\ast-1} H_{-j,j}^{\ast}$ denotes the target of the decorrelation estimator $\hat{w}^{j}$ defined in equation~\eqref{eq.tuning.second.debiased} of the main article and  $\Theta = H^{\ast-1}$ denotes the asymptotic covariance matrix of the debiased lasso estimator $\tilde{\beta}$. Denotes by $\Theta_{ij}^{0} = \Theta_{ij} / (\Theta_{ii}\Theta_{jj})^{1/2}$ the standardized version of $\Theta$, by $\varrho = \max_{i \neq j} |\Theta_{ij}^{0}|$ the maximum absolute off-diagonal entry, and by $s = \max_{j \in [p]} |\{ i : \Theta_{ij} \neq 0 \}|$ the maximum number of nonzero entries in a row of $\Theta$.

\begin{assumption} \label{assump.eds.1}
All components of the covariate vector are uniformly bounded almost surely, i.e., 
$
\|\mathbf{X}\|_{\infty} \le C_{X}
$
for some constant $C_{X} > 0$. 
\end{assumption}

\begin{assumption} \label{assump.eds.2}
It holds that 
\[
|\mathbf{X}^{\top}\beta^{\ast}| \le C_{\Lambda}
\]
almost surely for some constant $C_{\Lambda} > 0$,  ensuring that the true hazard of all subjects remains uniformly bounded over the study period $\tau$, and it also holds that $\Pr(Y(\tau)=1)>C_{\tau}>0$ for some positive constant $C_{\tau}$.
\end{assumption}

\begin{assumption} \label{assump.eds.3}
The maximum number of nonzero elements in $w^{j\ast}$ across all $j = 1, \dots, p$ is at most of the same order as $p_{1}$ , i.e., $\max_{j \in [p]} \|w^{j\ast}\|_{0} \le C_{\|w\|_0}p_{1}$ for some $C_{\|w\|_0}>0$. Furthermore,
\[
\max_{j \in [p]} |\mathbf{X}_{-j}^{\top} w^{j\ast}| \le C_{w}
\]
almost surely for some constant $C_{w} > 0$, where $\mathbf{X}_{-j}$ denotes the subvector of $\mathbf{X}$ obtained by removing its $j$th component.
\end{assumption}

\begin{assumption} \label{assump.eds.4}
The maximum and minimum eigenvalues of the information matrix $H^{\ast}$ are bounded away from zero and infinity, i.e.,
\[
C_{h}^{-1} \le \lambda_{\min}(H^{\ast}) \le \lambda_{\max}(H^{\ast}) \le C_{h}
\]
for some $C_{h} > 0$. 
\end{assumption}

\begin{assumption} \label{assump.eds.5}
It holds that $\max\left\{ p_{1},s\right\} \log^{3/2}p/\sqrt{n}=o(1)$,
$p_{1}p_{1,\mathrm{strong}}/p=o(1)$. Furthermore, there exist constants
$c_{1},c_{2}>0$ such that $c_{1}\sqrt{\log p/n}\le\lambda_{j}\le c_{2}\sqrt{\log p/n}$
for all $j=0,1,2,\dots,p$. In addition, there exist constants $a_{1} \in (0, (1 - \varrho) / (1 + \varrho))$, $a_{2} > 0$, $C_{1} > 0$, and $r > 1$ such that $s = O(p^{a_{1}})$, $p_{1,\mathrm{strong}} \ge C_{1} (\log p)^{a_{2}}$, and $p = O(n^{r})$. 
\end{assumption}

\begin{assumption} \label{assump.eds.6}
The group sizes $|\mathcal{A}_{g}^{m}|$ are uniformly bounded above, i.e.,
\[
\max_{m \in [M]} \max_{g\in [G_m]} |\mathcal{A}_{g}^{m}| \le C_{M}
\]
for some $C_{M} > 0$. 
\end{assumption}

\begin{assumption}\label{assump.eds.7}
Let $s_m(k, p)$ denote the number of groups with null group size $k$ on the $m$th layer when the total number of predictors is $p$, that is,
\[
s_m(k, p) = \sum_{g \in \mathcal{H}_0^{m}} \mathbf{1}\left( \left| \mathcal{A}_g^{m} \right| = k \right).
\]
For each $k$, we assume that for any sequence of the number of predictors $\{p_n\}_{n=1}^{\infty}$ increasing with the sample size $n$, the sequence can be partitioned into two disjoint subsequences $\{p_{(i,1)}\}_{i=1}^{\infty}$ and $\{p_{(i,2)}\}_{i=1}^{\infty}$ such that every $p_n$ belongs to exactly one of them, and 
$
s_m(k, p_{(i,1)}) \asymp p_{(i,1)}
$
and
$
s_m(k, p_{(i,2)}) = o\left( p_{(i,2)} \right)
$ 
as $i \to \infty$.
\end{assumption}

Assumption~\ref{assump.eds.1} is the bounded covariate condition, commonly adopted in high-dimensional Cox proportional hazards models \citep{bradic2011regularization,huang2013oracle,fang2017testing} and in multiple testing literature \citep{ma2021global,dai2023scale}, and holds in most real-world applications. The first half of Assumption~\ref{assump.eds.2} and Assumption~\ref{assump.eds.3} are adapted from Assumptions 3 and 4 in \citet{fang2017testing}, analogous to Assumption (iv) of Theorem 3.3 in \citet{van2014asymptotically}. These conditions are essential for establishing the asymptotic normality of the debiased lasso estimator $\tilde{\beta}_{j}$ introduced in Section~\ref{sec.debiased.lasso.estimator} of the main article. Assumption~\ref{assump.eds.2} also keeps the risk-set denominator $s^{(0)}(t,\beta^\ast)$, defined below, uniformly bounded away from zero on $[0,\tau]$. Assumption~\ref{assump.eds.4}, identical to Assumption 5 in \citet{fang2017testing}, ensures that the eigenvalues of the information matrix are bounded, a common requirement in data-splitting-based or modified BHq methods \citep{javanmard2019false,ma2021global,dai2023false,dai2023scale,xing2023controlling}. Assumption~\ref{assump.eds.5} imposes sparsity and dimensionality constraints similar to Assumption 4.1 in \citet{dai2023scale}, with modifications for the debiased lasso framework of \citet{fang2017testing}. 

Assumptions~\ref{assump.eds.6} and~\ref{assump.eds.7} impose conditions on the sizes of groups. Assumption~\ref{assump.eds.6} restricts group sizes to remain bounded. When SNPs are used as predictors, empirical studies such as gnomAD \citep{karczewski2020mutational} have shown that as the number of sequenced genomes increases, the discovery rate of new SNPs declines sharply. Consequently, although the number of SNPs per gene may grow moderately with improved sequencing resolution, it remains bounded due to biological constraints. Assumption~\ref{assump.eds.7} further requires that, as the covariate dimensionality $p_n$ increases, the sequence $\{p_n\}_{n=1}^\infty$ can be partitioned into two subsequences: one where the number of groups with a given size $k$ is of the same order as $p_n$, and another where it grows at a rate negligible compared to $p_n$. Under realistic GWAS architectures, the vast majority of genes contain only a small number of SNPs \citep[e.g., see Table~8 in][]{li2024kernel}. For such group sizes $k$, the covariate dimensionality $p_n$ may belong to the first subsequence, where $s_m(k, p_n) \asymp p_n$. In contrast, only a limited number of genes contain hundreds or thousands of SNPs. For these larger group sizes $k$, $p_n$ should belong to the second subsequence, where $s_m(k, p_n) = o(p_n)$. For a fixed group size $k$, the sequence $\{p_n\}_{n=1}^\infty$ may switch between the two subsequences as $n$ increases, since denser sequencing can reduce the number of genes with very few SNPs (e.g., one or two) while increasing the number of genes with moderate group sizes (e.g., tens of SNPs). For individual-level FDR control, Assumptions~\ref{assump.eds.6} and~\ref{assump.eds.7} are automatically satisfied, since all groups contain a single variable. A more general version of these conditions, replacing Assumptions~\ref{assump.eds.6} and~\ref{assump.eds.7}, is provided in \ref{sec.web.appendix.c.4}.

\subsection{Additional notation and key lemmas}
\label{sec.web.appendix.c.2}
For theoretical development, we introduce some additional notations.  
For a vector $v$, we denote $v^{\otimes 0}=1$, $v^{\otimes 1}=v$, and $v^{\otimes 2}=vv^{\top}$.  
We further define
\begin{align*}
s^{(r)}(u,\beta) & = \mathbb{E}\!\left[Y(u)\mathbf{X}^{\otimes r}\exp\!\left\{ \mathbf{X}^{\top}\beta\right\}\right], \quad && r=0,1,2,\\
S^{(r)}(u,\beta) & = \frac{1}{n}\sum_{i=1}^{n} Y_{i}(u)\mathbf{X}_{i}^{\otimes r}\exp\!\left\{ \mathbf{X}_{i}^{\top}\beta\right\}, \quad && r=0,1,2,\\
e(u,\beta) & = \frac{s^{(1)}(u,\beta)}{s^{(0)}(u,\beta)},\\
\overline{Z}(u,\beta) & = \frac{S^{(1)}(u,\beta)}{S^{(0)}(u,\beta)}.
\end{align*}
Then the (efficient) information matrix based on the partial likelihood is defined as
\[
H^{\ast} = \mathbb{E}\!\left[\int_{0}^{\tau}\!\left\{ \frac{s^{(2)}(u,\beta^{\ast})}{s^{(0)}(u,\beta^{\ast})} - e(u,\beta^{\ast})^{\otimes 2}\right\}\mathrm{d}N(u)\right].
\]
The gradient of $\mathcal{L}(\beta)$ is given by
\[
\nabla\mathcal{L}(\beta)
= -\frac{1}{n}\sum_{i=1}^{n}\int_{0}^{\tau}\!\left\{ \mathbf{X}_{i} - \overline{Z}(u,\beta) \right\}\mathrm{d}N_{i}(u),
\]
and the Hessian matrix of $\mathcal{L}(\beta)$ is
\[
\nabla^{2}\mathcal{L}(\beta)
= \frac{1}{n}\!\int_{0}^{\tau}\!\left\{ \frac{S^{(2)}(u,\beta)}{S^{(0)}(u,\beta)} - \overline{Z}(u,\beta)^{\otimes 2}\right\}\mathrm{d}\overline{N}(u),
\]
where $\overline{N}(u)=\sum_{i=1}^{n}N_i(u)$.

For $j=1,\dots,p$, define $v^{j\ast}\in\mathbb{R}^{p}$ such that $v_{j}^{j\ast}=1$ and $v_{-j}^{j\ast}=-w^{j\ast}$, where $w^{j\ast}$ is defined in Section 3.  
We further let
\[
\nabla_{j\mid -j}^{2}\mathcal{L}(\hat{\beta})
= \nabla_{j,j}^{2}\mathcal{L}(\hat{\beta}) - \hat{w}^{j\top}\nabla_{-j,j}^{2}\mathcal{L}(\hat{\beta}),
\]
which is used in the variance estimation of the debiased lasso estimator in (\ref{eq.variance.second.debiased}).

For each $j \in [p]$ and any $\alpha \in \mathbb{R}$, we define the decorrelated score function
\begin{equation} \label{eq.supp.score.function}
\hat{U}_j(\alpha) = 
\nabla_j \mathcal{L}(\beta) \bigg|_{\beta_j = \alpha, \beta_{-j} = \hat{\beta}_{-j}} 
- 
\hat{w}^{j\top} \nabla_{-j} \mathcal{L}(\beta) 
\bigg|_{\beta_j = \alpha, \beta_{-j} = \hat{\beta}_{-j}}.
\end{equation}
Note that $\hat{U}_j(\hat{\beta}_j) = \nabla_j \mathcal{L}(\hat{\beta}) - \hat{w}^{j\top} \nabla_{-j} \mathcal{L}(\hat{\beta})$ and $\frac{\partial \hat{U}_j}{\partial \alpha}\big|_{\alpha = \hat{\beta}_j} = \nabla_{j\mid -j}^{2}\mathcal{L}(\hat{\beta})$. Consequently, the one-step debiased lasso estimator $\tilde{\beta}_j$ defined in equation~\eqref{eq.compute.second.debiased} of the main article can be equivalently expressed in score-statistic form as
\[
\tilde{\beta}_j = \hat{\beta}_j - \left\{ \frac{\partial \hat{U}_j}{\partial \alpha} \bigg|_{\alpha = \hat{\beta}_j} \right\}^{-1} \hat{U}_j(\hat{\beta}_j).
\]

Let $\lambda^{\ast}$ denote the true baseline hazard function on $[0,\infty)$, and define $M_{i}(u) = N_{i}(u) - \int_{0}^{u}Y_{i}(t)\lambda^{\ast}(t)\mathrm{d}t$.  
To bound the bias of the debiased lasso estimator $\tilde{\beta}$, we define
\begin{align*}
Z_{j} & = n^{-1/2} H_{j\mid -j}^{\ast -1} v^{j\ast\top}
\sum_{i=1}^{n}\!\int_{0}^{\tau}\!\left\{ X_{i} - e(u,\beta^{\ast})\right\}\mathrm{d}M_{i}(u),\\
\Delta_{j} & = n^{1/2}(\tilde{\beta}_{j} - \beta_{j}^{\ast}) - Z_{j},
\end{align*}
and set $\Delta = (\Delta_{1},\dots,\Delta_{p})^{\top}$.  
Throughout the proofs, $C>0$ denotes a generic positive constant that may vary from line to line.

\subsection{Two Important Lemmas}

We present two important lemmas used in the proof of Theorem~\ref{thm.eds.2}. Lemma~\ref{lemma.RE} establishes the restricted eigenvalue condition (and hence lower bounds on the compatibility and weak $\ell_{2}$-cone-invertibility factors) for the Cox partial-likelihood Hessian $\nabla^{2}\mathcal{L}(\beta^{\ast})$, which allows us to invoke the $\ell_{1}$- and $\ell_{2}$-error bounds for the Cox lasso estimator in \citet{huang2013oracle}.

Let $S = \{ j \in [p] : \beta_{j}^{\ast} \neq 0 \}$ denote the active set of $\beta^{\ast}$ with cardinality $|S| = p_{1}$, and let $S^{c} = [p] \setminus S$. For any $\xi_{0} > 1$, define the cone
\[
\mathcal{C}(\xi_{0}, S) = \left\{ b \in \mathbb{R}^{p} : \|b_{S^{c}}\|_{1} \le \xi_{0}\|b_{S}\|_{1} \right\},
\]
and define the restricted eigenvalue, compatibility factor, and weak $\ell_{2}$-cone-invertibility factor of $\nabla^{2}\mathcal{L}(\beta^{\ast})$ as in \citet{huang2013oracle}:
\begin{align*}
\mathrm{RE}\!\left(\xi_{0}, S; \nabla^{2}\mathcal{L}(\beta^{\ast})\right)
&= \inf_{0 \neq b \in \mathcal{C}(\xi_{0}, S)} \frac{\left\{b^{\top}\nabla^{2}\mathcal{L}(\beta^{\ast})b\right\}^{1/2}}{\|b\|_{2}}, \\
\kappa\!\left(\xi_{0}, S; \nabla^{2}\mathcal{L}(\beta^{\ast})\right)
&= \inf_{0 \neq b \in \mathcal{C}(\xi_{0}, S)} \frac{p_{1}^{1/2}\left\{b^{\top}\nabla^{2}\mathcal{L}(\beta^{\ast})b\right\}^{1/2}}{\|b_{S}\|_{1}}, \\
F_{2}\!\left(\xi_{0}, S; \nabla^{2}\mathcal{L}(\beta^{\ast})\right)
&= \inf_{0 \neq b \in \mathcal{C}(\xi_{0}, S)} \frac{p_{1}^{1/2}b^{\top}\nabla^{2}\mathcal{L}(\beta^{\ast})b}{\|b_{S}\|_{1}\|b\|_{2}}.
\end{align*}

\begin{lemma} \label{lemma.RE}
Under Assumptions~\ref{assump.eds.1}, \ref{assump.eds.2}, \ref{assump.eds.4}, and \ref{assump.eds.5}, for any $\xi_{0} > 1$, we have with probability tending to $1$ as $n, p \to \infty$ that
\[
\mathrm{RE}^{2}\!\left(\xi_{0}, S; \nabla^{2}\mathcal{L}(\beta^{\ast})\right) \ge \frac{1}{2}C_{h}^{-1} > 0,
\]
and consequently both
\[
\kappa\!\left(\xi_{0}, S; \nabla^{2}\mathcal{L}(\beta^{\ast})\right) \ge \frac{1}{\sqrt{2}}C_{h}^{-1/2} > 0
\qquad \text{and} \qquad
F_{2}\!\left(\xi_{0}, S; \nabla^{2}\mathcal{L}(\beta^{\ast})\right) \ge \frac{1}{2}C_{h}^{-1} > 0
\]
hold with probability tending to $1$.
\end{lemma}

\noindent\textit{Proof.} For any nonzero $b \in \mathcal{C}(\xi_{0}, S)$, the Cauchy--Schwarz inequality gives
\[
\|b\|_{1} = \|b_{S}\|_{1} + \|b_{S^{c}}\|_{1} \le (1 + \xi_{0})\|b_{S}\|_{1} \le (1 + \xi_{0})p_{1}^{1/2}\|b_{S}\|_{2} \le (1 + \xi_{0})p_{1}^{1/2}\|b\|_{2}.
\]
Setting $D_{2} := \nabla^{2}\mathcal{L}(\beta^{\ast}) - H^{\ast}$, it follows from Assumption~\ref{assump.eds.4} ($\lambda_{\min}(H^{\ast}) \ge C_{h}^{-1}$) that
\begin{align*}
b^{\top}\nabla^{2}\mathcal{L}(\beta^{\ast})b
&= b^{\top}H^{\ast}b + b^{\top}D_{2}b \\
&\ge \lambda_{\min}(H^{\ast})\|b\|_{2}^{2} - \|D_{2}\|_{\infty}\|b\|_{1}^{2} \\
&\ge \left\{ C_{h}^{-1} - (1 + \xi_{0})^{2} p_{1}\|D_{2}\|_{\infty} \right\} \|b\|_{2}^{2}.
\end{align*}
By Lemma~E.3 of \citet{fang2017testing} (which holds under Assumptions~\ref{assump.eds.1}, \ref{assump.eds.2}, and \ref{assump.eds.4}), $\|D_{2}\|_{\infty} = O_{P}(\sqrt{\log p / n})$. Together with Assumption~\ref{assump.eds.5} ($p_{1}\log^{3/2}p / \sqrt{n} = o(1)$, so $p_{1}\sqrt{\log p / n} = o(1)$), we have $(1 + \xi_{0})^{2} p_{1}\|D_{2}\|_{\infty} \le \frac{1}{2}C_{h}^{-1}$ with probability tending to $1$, which yields $\mathrm{RE}^{2}(\xi_{0}, S; \nabla^{2}\mathcal{L}(\beta^{\ast})) \ge \frac{1}{2}C_{h}^{-1}$. Finally, by Lemma~4.1(i) of \citet{huang2013oracle} (since $\|b_{S}\|_{1} \le p_{1}^{1/2}\|b\|_{2}$), we have 
\[
\kappa^{2}(\xi_{0}, S; \nabla^{2}\mathcal{L}(\beta^{\ast})) \ge \mathrm{RE}^{2}(\xi_{0}, S; \nabla^{2}\mathcal{L}(\beta^{\ast}))
\]
and \[
F_{2}(\xi_{0}, S; \nabla^{2}\mathcal{L}(\beta^{\ast})) \ge \mathrm{RE}^{2}(\xi_{0}, S; \nabla^{2}\mathcal{L}(\beta^{\ast})),
\]
completing the proof.

\medskip
\noindent\textbf{Remark.} Although \citet{huang2013oracle} devote Section~4 of their paper to establishing lower bounds on the restricted eigenvalue, compatibility factor, and cone invertibility factors, our proof of Lemma~\ref{lemma.RE} is substantially simpler for three reasons. First, we directly invoke the elementwise Hessian concentration bound $\|\nabla^{2}\mathcal{L}(\beta^{\ast}) - H^{\ast}\|_{\infty} = O_{P}(\sqrt{\log p / n})$ from Lemma~E.3 of \citet{fang2017testing}, where the main probabilistic work (empirical-process entropy bounds, Talagrand's inequality, and Hoeffding's inequality) has already been carried out; given this $\ell_{\infty}$ bound, Lemma~4.1(i)--(ii) of \citet{huang2013oracle} reduces the restricted eigenvalue bound to two lines. Second, our Assumption~\ref{assump.eds.2} imposes uniformly bounded linear predictors $|\mathbf{X}^{\top}\beta^{\ast}| \le C_{\Lambda}$, a finite study duration $\tau < \infty$, and $\Pr(Y(\tau)=1) > C_{\tau} > 0$, keeping the risk-set denominator $s^{(0)}(t, \beta^{\ast})$ bounded away from zero and infinity on $[0, \tau]$; in contrast, \citet{huang2013oracle} integrate over $[0, \infty)$ and allow unbounded hazard ratios as well as vanishing risk sets in the tail, which precludes a direct $\ell_{\infty}$ comparison between $\nabla^{2}\mathcal{L}(\beta^{\ast})$ and $H^{\ast}$ and necessitates a two-stage truncation in time and at-risk weights together with a degenerate $V$-statistic Bernstein inequality. Third, our covariates $\mathbf{X}$ are time-independent and Assumption~\ref{assump.eds.4} directly bounds $\lambda_{\min}(H^{\ast})$ from below by $C_{h}^{-1}$, whereas \citet{huang2013oracle} accommodate general predictable time-dependent covariates and only assume positivity of the minimum eigenvalue of a truncated population Hessian matrix.

Crucially, Lemma~\ref{lemma.RE} guarantees that the compatibility and weak $\ell_{2}$-cone-invertibility factors of $\nabla^{2}\mathcal{L}(\beta^{\ast})$ are bounded away from zero with probability tending to $1$. Under Assumptions~\ref{assump.eds.1}, \ref{assump.eds.2}, \ref{assump.eds.4}, and \ref{assump.eds.5} (with a sufficiently large constant $c_{1}$ relative to $C_{X}$), Lemma~\ref{lemma.RE} and Theorem~3.2 of \citet{huang2013oracle} (with $q = 1, 2$)  yield the $\ell_{1}$- and $\ell_{2}$-norm error bounds for the initial Cox lasso estimator $\hat{\beta}$:
\begin{equation} \label{eq.lasso.l1l2}
\|\hat{\beta} - \beta^{\ast}\|_{1} = O_{P}\!\left(p_{1}\sqrt{\frac{\log p}{n}}\right),
\qquad
\|\hat{\beta} - \beta^{\ast}\|_{2} = O_{P}\!\left(\sqrt{\frac{p_{1}\log p}{n}}\right),
\end{equation}
which are used in the proof of Lemma~\ref{lemma.Delta} below (in particular, the $\ell_{2}$-norm bound is used in Step~5).

We then present Lemma \ref{lemma.Delta}, which provides an asymptotic bound on $\|\Delta\|_{\infty}$ and is analogous to Proposition 4.1 in \cite{dai2023scale}. Lemma \ref{lemma.Delta} is crucial for us to adapt proof of Proposition 4.2 in \cite{dai2023scale}, in order to prove our Theorem \ref{thm.eds.2} below. Specifically, Lemma \ref{lemma.Delta} indicates that
for some suitable constant $C>0$, 
\[
E_{1}=\left\{ \max_{i\in\left\{ 1,2\right\} }\|\Delta^{(i)}\|_{\infty}\le Cn^{-1/2}p_{1}\log p\right\} 
\]
is indeed a high probability event, where $\Delta^{(1)}$ and $\Delta^{(2)}$ are the bias terms $\Delta$ for two halves of a sample from a random split respectively. $Z^{(i)}_{j}$, $H^{\ast(i)}_{j\mid-j}$ and $\nabla^{2}_{j\mid-j}\mathcal{L}(\hat{\beta})^{(i)}$
could be defined similarly. Furthermore, 
\[
E_{2}=\left\{ \max_{j\in[p],i\in\left\{ 1,2\right\} }\bigg|Z^{(i)}_{j}\left(H^{\ast(i)}_{j\mid-j}\right)^{1/2}\bigg|\le C\sqrt{\log p}\right\} 
\]
is a high probability event due to concentration inequality for the
maximum of standard Gaussian variables, and 
\[
E_{3}=\left\{ \max_{j\in[p],i\in\left\{ 1,2\right\} }\bigg|\left(\nabla^{2}_{j\mid-j}\mathcal{L}(\hat{\beta})^{(i)}\right)^{1/2}-\left(H^{\ast(i)}_{j\mid-j}\right)^{1/2}\bigg|\le Cp_{1}\sqrt{\log p/n}\right\} 
\]
is also a high probability event from our Step 2 in our proof of Lemma
\ref{lemma.Delta}. These altogether allows us to modify proof of Proposition 4.2 in \cite{dai2023scale} to obtain similar results (see equations \ref{eq.thm2.proof.5}, \ref{eq.thm2.proof.6} and \ref{eq.thm2.proof.8}).  

\begin{lemma} \label{lemma.Delta}
Under Assumptions \ref{assump.eds.1}--\ref{assump.eds.5}, we have $\|\Delta\|_{\infty} = O_{P}(n^{-1/2}p_{1}\log p)$.
\end{lemma}

\noindent\textit{Proof.}  \noindent\textbf{Step 1.} We first note that
\[
\max_{j\in[p]}\|\hat{w}^{j} - w^{j\ast}\|_{1}
= O_{P}\!\left(n^{-1/2}p_{1}\sqrt{\log p}\right),
\]
following arguments similar to the proof of Lemma 1 in \cite{fang2017testing}.
Moreover, by Assumptions S3--S4 and the Cauchy--Schwarz inequality,
\begin{align*}
\max_{j\in[p]}\|w^{j\ast}\|_{1}
& \le \max_{j\in[p]}\sqrt{\|w^{j\ast}\|_{0}}\cdot\max_{j\in[p]}\|w^{j\ast}\|_{2}
\le C\sqrt{p_{1}}\cdot \sup_{j\in[p]}\|H_{-j,-j}^{\ast -1}H_{-j,j}^{\ast}\|_{2}\\
& \le C\sqrt{p_{1}}\,\lambda_{\min}(H^{\ast})^{-1}\sup_{j\in[p]}\|H_{-j,j}^{\ast}\|_{2}
\le C\sqrt{p_{1}}\sup_{j\in[p]}\|H_{j,}^{\ast}\|_{2}
= C\sqrt{p_{1}}\sup_{j\in[p]}\|H^{\ast}e_{j}\|_{2}
\le C\sqrt{p_{1}},
\end{align*}
where $e_{j}$ denotes the $j$th unit vector.

\medskip
\noindent\textbf{Step 2.} We show that 
\begin{align*}
\sup_{j\in[p]}|\nabla^{2}_{j\mid-j}\mathcal{L}(\hat{\beta})-H^{\ast}_{j\mid-j}| & =O_{P}\left(n^{-1/2}p_{1}\sqrt{\log p}\right),\\
\sup_{j\in[p]}|\nabla^{2}_{j\mid-j}\mathcal{L}(\hat{\beta})^{-1}-H^{\ast-1}_{j\mid-j}| & =O_{P}\left(n^{-1/2}p_{1}\sqrt{\log p}\right).
\end{align*}
Following proof of Lemma 2 in \cite{fang2017testing}, 
\begin{align*}
\sup_{j\in[p]}|\nabla^{2}_{j\mid-j}\mathcal{L}(\hat{\beta}) & -H^{\ast}_{j\mid-j}|\\
 & \le\sup_{j\in[p]}\bigg|\nabla^{2}_{j,j}\mathcal{L}(\hat{\beta})-H^{\ast}_{j,j}\bigg|+\sup_{j\in[p]}\bigg|(w^{j\ast})^{T}H^{\ast}_{-j,j}-(\hat{w}^{j})^{T}\nabla^{2}_{-j,j}\mathcal{L}(\hat{\beta})\bigg|\\
 & \le\sup_{j\in[p]}\bigg|\nabla^{2}_{j,j}\mathcal{L}(\hat{\beta})-H^{\ast}_{j,j}\bigg|+\sup_{j\in[p]}\|w^{j\ast}\|_{1}\cdot\sup_{j\in[p]}\|H^{\ast}_{-j,j}-\nabla^{2}_{-j,j}\mathcal{L}(\beta^{\ast})\|_{\infty}\\
 & \quad\quad+\sup_{j\in[p]}\bigg|(w^{j\ast})^{T}\left(\nabla^{2}_{-j,j}\mathcal{L}(\hat{\beta})-\nabla^{2}_{-j,j}\mathcal{L}(\beta^{\ast})\right)\bigg|+\sup_{j\in[p]}\|\hat{w}^{j}-w^{j\ast}\|_{1}\cdot\sup_{j\in[p]}\|\nabla^{2}_{-j,j}\mathcal{L}(\hat{\beta})\|_{\infty}.
\end{align*}
The first term is bounded by $O_{P}\left(p_{1}\sqrt{\log p/n}\right)$
due to Lemma 5 (Lemma I.3) in \cite{fang2017testing}. The second
term is bounded by $O_{P}\left(\sqrt{p_{1}\log p/n}\right)$ due to
our result in the Step 1 and Lemma E.3 in \cite{fang2017testing}.
The last term is bounded by $O_{P}\left(p_{1}\sqrt{\log p/n}\right)$
due to our result in Step 1 and Lemma 5 in \cite{fang2017testing}. 

For the third term, for simplicity, let
\begin{align*}
D_{\mathcal{\hat{\beta}},1} & :=\nabla^{2}\mathcal{L}(\hat{\beta})-\nabla^{2}\mathcal{L}(\beta^{\ast}),\\
D_{2} & :=\nabla^{2}\mathcal{L}(\beta^{\ast})-H^{\ast},\\
\xi & :=\sup_{i,j}|(\hat{\beta}-\beta)^{T}(\mathbf{X}_{i}-\mathbf{X}_{j})|.
\end{align*}
By proof of Lemma 5 in \cite{fang2017testing}, 
\[
\exp(-2\xi)\nabla^{2}\mathcal{L}(\beta^{\ast})\preceq\nabla^{2}\mathcal{L}(\hat{\beta})\preceq\exp(2\xi)\nabla^{2}\mathcal{L}(\beta^{\ast}),
\]
where $A\preceq B$ means the matrix $B-A$ is positive semidefinite,
and $\xi=O_{P}(p_{1}\sqrt{\log p/n})$. For $j=1,\dots,p$, let $u^{j*}\in\mathbb{R}^{p}$
be the vector such that $u^{j\ast}_{j}=0$, $u^{j\ast}_{-j}=w^{j\ast}$.
Then 
\begin{align*}
\bigg|(w^{j\ast})^{T} & \left(\nabla^{2}_{-j,j}\mathcal{L}(\hat{\beta})-\nabla^{2}_{-j,j}\mathcal{L}(\beta^{\ast})\right)\bigg|=\bigg|e^{T}_{j}D_{\mathcal{\hat{\beta}},1}u^{j\ast}\bigg|\\
 & =\frac{1}{4}\bigg|(e_{j}+u^{j*})^{T}D_{\mathcal{\hat{\beta}},1}(e_{j}+u^{j*})-(e_{j}-u^{j*})^{T}D_{\mathcal{\hat{\beta}},1}(e_{j}-u^{j*})\bigg|\\
 & \le\frac{1}{4}\left(\bigg|(e_{j}+u^{j*})^{T}D_{\mathcal{\hat{\beta}},1}(e_{j}+u^{j*})\bigg|+\bigg|(e_{j}-u^{j*})^{T}D_{\mathcal{\hat{\beta}},1}(e_{j}-u^{j*})\bigg|\right)\\
 & \le\frac{1}{4}\left(2\xi+o(\xi)\right)\left((e_{j}+u^{j*})^{T}\nabla^{2}\mathcal{L}(\beta^{\ast})(e_{j}+u^{j*})+(e_{j}-u^{j*})^{T}\nabla^{2}\mathcal{L}(\beta^{\ast})(e_{j}-u^{j*})\right).
\end{align*}
Note that $\|H^{\ast}\|_{\infty}=O(1)$ from Assumption S4, $\sup_{j\in[p]}\|e_{j}+u^{j\ast}\|_{2}=O(1)$ from Step 1, $\|D_{2}\|_{\infty}=O_{P}(\sqrt{\log p/n})$ from Lemma E.3 in \cite{fang2017testing}, and $\sup_{j\in[p]}\|e_{j}+u^{j*}\|_{1}^2=O(p_{1})$
from Step 1, so 
\begin{align*}
\sup_{j\in[p]}\left\{ (e_{j}+u^{j*})^{T}\nabla^{2}\mathcal{L}(\beta^{\ast})(e_{j}+u^{j*})\right\}  & =\sup_{j\in[p]}\left\{ (e_{j}+u^{j*})^{T}H^{\ast}(e_{j}+u^{j*})+(e_{j}+u^{j*})^{T}D_{2}(e_{j}+u^{j*})\right\} \\
 & \le\sup_{j\in[p]}\left\{ \|H^{\ast}\|_{\infty}\cdot\|e_{j}+u^{j\ast}\|^{2}_{2}+\|D_{2}\|_{\infty}\|e_{j}+u^{j*}\|^{2}_{1}\right\} \\
 & =O(1)+O_{P}(p_{1}\sqrt{\log p/n})=O_{P}(1).
\end{align*}
By similar arguments, 
\[
\sup_{j\in[p]}\left\{ (e_{j}-u^{j*})^{T}\nabla^{2}\mathcal{L}(\beta^{\ast})(e_{j}-u^{j*})\right\} =O_{P}(1).
\]
Thus, 
\[
\sup_{j\in[p]}\bigg|(w^{j\ast})^{T}\left(\nabla^{2}_{-j,j}\mathcal{L}(\hat{\beta})-\nabla^{2}_{-j,j}\mathcal{L}(\beta^{\ast})\right)\bigg|=O_{P}(\xi)=O_{P}\left(n^{-1/2}p_{1}\sqrt{\log p}\right).
\]

\medskip
\noindent\textbf{Step 3.} We show that
\[
\sup_{j\in[p]}\big|n^{1/2}H_{j\mid -j}^{\ast -1}v^{j\ast\top}\nabla\mathcal{L}(\beta^{\ast}) + Z_{j}\big|
= O_{P}\!\left(n^{-1/2}\sqrt{p_{1}\log p}\right).
\]
Following proof of Lemma 3 in \cite{fang2017testing}, we obtain
\begin{align*}
\sup_{j\in[p]}\bigg|n^{1/2}H_{j\mid-j}^{\ast-1}v^{j\ast\top}\nabla\mathcal{L}(\beta^{\ast})+Z_{j}\bigg| & =n^{-1/2}\sup_{j\in[p]}H_{j\mid-j}^{\ast-1}\bigg|v^{j\ast\top}\sum_{i=1}^{n}\int_{0}^{\tau}\left\{ e(u,\beta^{\ast})-\overline{Z}(u,\beta^{\ast})\right\} dM_{i}(u)\bigg|\\
 & \le Cn^{-1/2}\|v^{j\ast}\|_{1}\sup_{u\in[0,\tau]}\|e(u,\beta^{\ast})-\overline{Z}(u,\beta^{\ast})\|_{\infty}\int_{0}^{\tau}\bigg|\sum_{i=1}^{n}1dM_{i}(u)\bigg|\\
 & =C\sqrt{p_{1}}\cdot O_{P}\left(\sqrt{\log p/n}\right)\\
 & =O_{P}\left(n^{-1/2}\sqrt{p_{1}\log p}\right).
\end{align*}

\medskip
\noindent\textbf{Step 4.} We show that 
\[
\sup_{j\in[p]}\bigg|n^{1/2}H^{\ast-1}_{j\mid-j}\hat{U}_{j}(\beta^{\ast}_{j})+Z_{j}\bigg|=O_{P}\left(n^{-1/2}p_{1}\log p\right).
\]
Following proof of Theorem 1 in \cite{fang2017testing}, 
\begin{align*}
\sup_{j\in[p]}\bigg|\hat{U}_{j}(\beta^{\ast}_{j}) & -v^{j\ast\top}\nabla\mathcal{L}(\beta^{\ast})\bigg|\le\bigg\|\nabla\mathcal{L}(\beta^{\ast})\bigg\|_{\infty}\cdot\sup_{j\in[p]}\|\hat{w}^{j}-w^{j\ast}\|_{1}\\
 & \quad+\sup_{j\in[p]}\left\{ \left(\nabla^{2}\mathcal{L}_{j,-j}|_{\beta_{j}=\beta^{\ast}_{j},\beta_{-j}=\overline{\beta}_{-j}}-w^{j\ast T}\nabla^{2}\mathcal{L}_{-j,-j}|_{\beta_{j}=\beta^{\ast}_{j},\beta_{-j}=\check{\beta}_{-j}}\right)\left(\hat{\beta}_{-j}-\beta^{\ast}_{-j}\right)\right\} \\
 & \quad+\sup_{j\in[p]}\left\{ \left(\hat{w}^{j}-w^{j\ast}\right)^{T}\nabla^{2}\mathcal{L}_{-j,-j}|_{\beta_{j}=\beta^{\ast}_{j},\beta_{-j}=\check{\beta}_{-j}}\left(\hat{\beta}_{-j}-\beta^{\ast}_{-j}\right)\right\} ,
\end{align*}
where both $\overline{\beta}_{-j}$ and $\check{\beta}_{-j}$ are
on the segment connecting $\hat{\beta}_{-j}$ and $\beta^{\ast}_{-j}$
for $j=1,\dots,p$. 

Note that $\bigg\|\nabla\mathcal{L}(\beta^{\ast})\bigg\|_{\infty}=O_{P}\left(\sqrt{\log p/n}\right)$
by Lemma 4 in \cite{fang2017testing}, the first term is bounded by
$O_{P}\left(p_{1}\log p/n\right)$. For the third term, by similar
arguments as in proof of Lemma 5 in \cite{fang2017testing}, 
\[
\sup_{j\in[p]}\|\nabla^{2}\mathcal{L}|_{\beta_{j}=\beta^{\ast}_{j},\beta_{-j}=\check{\beta}_{-j}}-\nabla^{2}\mathcal{L}(\beta^{\ast})\|_{\infty}=O_{P}(\xi)=O_{P}(p_{1}\sqrt{\log p/n}),
\]
so by similar arguments as in proof of Lemma 1 in \cite{fang2017testing},
the third term is bounded by $O_{P}\left(p_{1}\log p/n\right)$.

The second term is bounded by 
\begin{align*}
\sup_{j\in[p]}\|\nabla^{2}\mathcal{L}_{j,-j}(\beta^{\ast}) & -w^{j\ast T}\nabla^{2}\mathcal{L}_{-j,-j}(\beta^{\ast})\|_{\infty}\cdot\sup_{j\in[p]}\|\hat{\beta}_{-j}-\beta^{\ast}_{-j}\|_{1}\\
 & +\sup_{j\in[p]}\left\{ \left(\nabla^{2}\mathcal{L}_{j,-j}|_{\beta_{j}=\beta^{\ast}_{j},\beta_{-j}=\overline{\beta}_{-j}}-\nabla^{2}\mathcal{L}_{j,-j}(\beta^{\ast})\right)\left(\hat{\beta}_{-j}-\beta^{\ast}_{-j}\right)\right\} \\
 & +\sup_{j\in[p]}\left\{ w^{j\ast T}\left(\nabla^{2}\mathcal{L}_{-j,-j}|_{\beta_{j}=\beta^{\ast}_{j},\beta_{-j}=\check{\beta}_{-j}}-\nabla^{2}\mathcal{L}_{-j,-j}(\beta^{\ast})\right)\left(\hat{\beta}_{-j}-\beta^{\ast}_{-j}\right)\right\} .
\end{align*}
By Lemma E.3 as well as proof of Lemma 1 (known as Lemma 4.4 in Supplementary Materials) in \cite{fang2017testing},
the second term is also bounded by $O_{P}\left(p_{1}\log p/n\right)$.

Combining with the result in the Step 3, we have 
\[
\sup_{j\in[p]}\bigg|n^{1/2}H_{j\mid-j}^{\ast-1}\hat{U}_{j}(\beta_{j}^{\ast})+Z_{j}\bigg|=O_{P}\left(n^{-1/2}p_{1}\log p\right).
\]

\medskip
\noindent\textbf{Step 5.} Finally, we show that 
\[
\|\Delta\|_{\infty}=O_{P}\left(n^{-1/2}p_{1}\log p\right).
\]
Recall from \ref{sec.web.appendix.c.2} and equation~\eqref{eq.supp.score.function} that $\tilde{\beta}_{j} = \hat{\beta}_{j} - \nabla_{j\mid-j}^{2}\mathcal{L}(\hat{\beta})^{-1}\hat{U}_{j}(\hat{\beta}_{j})$, where $\nabla_{j\mid-j}^{2}\mathcal{L}(\hat{\beta}) = \frac{\partial\hat{U}_{j}}{\partial\alpha}\big|_{\alpha=\hat{\beta}_{j}}$. By the mean value theorem applied to $\alpha \mapsto \hat{U}_{j}(\alpha)$,
\[
\hat{U}_{j}(\hat{\beta}_{j}) = \hat{U}_{j}(\beta_{j}^{\ast}) + (\hat{\beta}_{j} - \beta_{j}^{\ast})\frac{\partial\hat{U}_{j}}{\partial\alpha}\bigg|_{\alpha=\overline{\beta}_{j}}
\]
for some $\overline{\beta}_{j}$ on the segment between $\hat{\beta}_{j}$ and $\beta_{j}^{\ast}$ ($j=1,\dots,p$). Substituting this expansion into $\Delta_{j} = n^{1/2}(\tilde{\beta}_{j} - \beta_{j}^{\ast}) - Z_{j}$ and regrouping gives
\begin{align*}
\Delta_{j}
&= n^{1/2}(\hat{\beta}_{j} - \beta_{j}^{\ast}) - n^{1/2}\nabla_{j\mid-j}^{2}\mathcal{L}(\hat{\beta})^{-1}\left\{\hat{U}_{j}(\beta_{j}^{\ast}) + (\hat{\beta}_{j} - \beta_{j}^{\ast})\frac{\partial\hat{U}_{j}}{\partial\alpha}\bigg|_{\alpha=\overline{\beta}_{j}}\right\} - Z_{j} \\
&= -\left\{n^{1/2}H_{j\mid-j}^{\ast-1}\hat{U}_{j}(\beta_{j}^{\ast}) + Z_{j}\right\} - n^{1/2}\hat{U}_{j}(\beta_{j}^{\ast})\left(\nabla_{j\mid-j}^{2}\mathcal{L}(\hat{\beta})^{-1} - H_{j\mid-j}^{\ast-1}\right) \\
&\quad + n^{1/2}(\hat{\beta}_{j} - \beta_{j}^{\ast})\nabla_{j\mid-j}^{2}\mathcal{L}(\hat{\beta})^{-1}\left(\frac{\partial\hat{U}_{j}}{\partial\alpha}\bigg|_{\alpha=\hat{\beta}_{j}} - \frac{\partial\hat{U}_{j}}{\partial\alpha}\bigg|_{\alpha=\overline{\beta}_{j}}\right).
\end{align*}

For the first term, Step~4 already establishes
\[
\sup_{j\in[p]}\bigg|n^{1/2}H_{j\mid-j}^{\ast-1}\hat{U}_{j}(\beta_{j}^{\ast}) + Z_{j}\bigg| = O_{P}\left(n^{-1/2}p_{1}\log p\right).
\]

For the second term, write $Z_{j} = n^{-1/2}\sum_{i=1}^{n}\eta_{ij}$, where $\eta_{ij} := H_{j\mid-j}^{\ast-1}\int_{0}^{\tau}v^{j\ast\top}\{\mathbf{X}_{i} - e(u,\beta^{\ast})\}\,\mathrm{d}M_{i}(u)$ and $M_{i}(u) = N_{i}(u) - \int_{0}^{u}Y_{i}(t)\exp(\mathbf{X}_{i}^{\top}\beta^{\ast})\lambda^{\ast}(t)\,\mathrm{d}t$ is the counting-process martingale. Across $i \in [n]$, $\eta_{ij}$ are i.i.d.\ with $\mathbb{E}[\eta_{ij}] = 0$. By Assumption~\ref{assump.eds.4}, $0 < H_{j\mid-j}^{\ast-1} = \Theta_{jj} \le \lambda_{\max}(\Theta) = \lambda_{\min}(H^{\ast})^{-1} \le C_{h}$; by Assumptions~\ref{assump.eds.1} and~\ref{assump.eds.3}, $|v^{j\ast\top}\mathbf{X}_{i}| = |X_{ij} - \mathbf{X}_{i,-j}^{\top}w^{j\ast}| \le C_{X} + C_{w}$ almost surely and $|v^{j\ast\top}e(u,\beta^{\ast})| = |\mathbb{E}[Y(u)v^{j\ast\top}\mathbf{X}\exp(\mathbf{X}^{\top}\beta^{\ast})]/\mathbb{E}[Y(u)\exp(\mathbf{X}^{\top}\beta^{\ast})]| \le C_{X} + C_{w}$ for all $u \in [0,\tau]$; and by Assumption~\ref{assump.eds.2}, $\int_{0}^{\tau}|\mathrm{d}M_{i}(u)| \le N_{i}(\tau) + \int_{0}^{\tau}Y_{i}(u)\exp(\mathbf{X}_{i}^{\top}\beta^{\ast})\lambda^{\ast}(u)\,\mathrm{d}u \le 1 + e^{C_{\Lambda}}\Lambda^{\ast}(\tau) < \infty$. Hence $|\eta_{ij}| \le 2C_{h}(C_{X} + C_{w})(1 + e^{C_{\Lambda}}\Lambda^{\ast}(\tau)) < \infty$ almost surely, uniformly in $i \in [n]$ and $j \in [p]$. By Hoeffding's inequality and a union bound over $j \in [p]$, $\sup_{j\in[p]}|Z_{j}| = O_{P}(\sqrt{\log p})$. Combining this with Step~4, Assumption~\ref{assump.eds.4} ($H_{j\mid-j}^{\ast} \le \lambda_{\max}(H^{\ast}) \le C_{h}$), and Assumption~\ref{assump.eds.5} ($p_{1}\sqrt{\log p / n} = o(1)$) yields
\[
\sup_{j\in[p]}\left|\hat{U}_{j}(\beta_{j}^{\ast})\right|
\le C_{h}n^{-1/2}\left(\sup_{j\in[p]}|Z_{j}| + \sup_{j\in[p]}\bigg|n^{1/2}H_{j\mid-j}^{\ast-1}\hat{U}_{j}(\beta_{j}^{\ast}) + Z_{j}\bigg|\right)
= O_{P}\!\left(\sqrt{\frac{\log p}{n}}\right).
\]
Multiplying by $n^{1/2}$ and $\sup_{j\in[p]}|\nabla_{j\mid-j}^{2}\mathcal{L}(\hat{\beta})^{-1} - H_{j\mid-j}^{\ast-1}| = O_{P}(n^{-1/2}p_{1}\sqrt{\log p})$ from Step~2 shows that the second term is $O_{P}(n^{-1/2}p_{1}\log p)$ uniformly over $j \in [p]$.

For the third term, for each $j \in [p]$, define $\overline{\beta}^{(j)} \in \mathbb{R}^{p}$ by $\overline{\beta}^{(j)}_{j} = \overline{\beta}_{j}$ and $\overline{\beta}^{(j)}_{-j} = \hat{\beta}_{-j}$, and let $\hat{v}^{j} \in \mathbb{R}^{p}$ satisfy $\hat{v}^{j}_{j} = 1$ and $\hat{v}^{j}_{-j} = -\hat{w}^{j}$. Then
\[
\frac{\partial\hat{U}_{j}}{\partial\alpha}\bigg|_{\alpha=\hat{\beta}_{j}} - \frac{\partial\hat{U}_{j}}{\partial\alpha}\bigg|_{\alpha=\overline{\beta}_{j}}
= \hat{v}^{j\top}\left\{\nabla^{2}\mathcal{L}(\hat{\beta}) - \nabla^{2}\mathcal{L}(\overline{\beta}^{(j)})\right\}e_{j}.
\]
Because $\hat{\beta}$ and $\overline{\beta}^{(j)}$ differ only in the $j$th coordinate and $|\hat{\beta}_{j} - \overline{\beta}_{j}| \le |\hat{\beta}_{j} - \beta_{j}^{\ast}|$, Assumption~\ref{assump.eds.1} gives
\[
\xi_{j} := \max_{i,k \in [n]}\left|(\hat{\beta} - \overline{\beta}^{(j)})^{\top}(\mathbf{X}_{i} - \mathbf{X}_{k})\right| = \max_{i,k \in [n]}\left|(\hat{\beta}_{j} - \overline{\beta}_{j})(X_{ij} - X_{kj})\right| \le 2C_{X}|\hat{\beta}_{j} - \beta_{j}^{\ast}|.
\]
By Lemma~3.2 of \citet{huang2013oracle}, $\exp(-2\xi_{j})\nabla^{2}\mathcal{L}(\hat{\beta}) \preceq \nabla^{2}\mathcal{L}(\overline{\beta}^{(j)}) \preceq \exp(2\xi_{j})\nabla^{2}\mathcal{L}(\hat{\beta})$. Setting $A_{j} := \nabla^{2}\mathcal{L}(\hat{\beta}) - \nabla^{2}\mathcal{L}(\overline{\beta}^{(j)})$ and noting $1 - e^{-2\xi_{j}} \le e^{2\xi_{j}} - 1$ for $\xi_{j} \ge 0$, we have $|a^{\top}A_{j}a| \le (e^{2\xi_{j}} - 1)a^{\top}\nabla^{2}\mathcal{L}(\hat{\beta})a$ for all $a \in \mathbb{R}^{p}$. Applying the polarization identity (as in Step~2) yields
\begin{align*}
\left|\hat{v}^{j\top}A_{j}e_{j}\right|
&= \frac{1}{4}\left|(\hat{v}^{j} + e_{j})^{\top}A_{j}(\hat{v}^{j} + e_{j}) - (\hat{v}^{j} - e_{j})^{\top}A_{j}(\hat{v}^{j} - e_{j})\right| \\
&\le \frac{e^{2\xi_{j}} - 1}{4}\left\{(\hat{v}^{j} + e_{j})^{\top}\nabla^{2}\mathcal{L}(\hat{\beta})(\hat{v}^{j} + e_{j}) + (\hat{v}^{j} - e_{j})^{\top}\nabla^{2}\mathcal{L}(\hat{\beta})(\hat{v}^{j} - e_{j})\right\} \\
&= \frac{e^{2\xi_{j}} - 1}{2}\left\{\hat{v}^{j\top}\nabla^{2}\mathcal{L}(\hat{\beta})\hat{v}^{j} + e_{j}^{\top}\nabla^{2}\mathcal{L}(\hat{\beta})e_{j}\right\}.
\end{align*}
Recall from Step~2 that $\nabla^{2}\mathcal{L}(\hat{\beta}) \preceq e^{2\xi}\nabla^{2}\mathcal{L}(\beta^{\ast})$ with $\xi = O_{P}(p_{1}\sqrt{\log p / n}) = o_{P}(1)$, and for any $a \in \mathbb{R}^{p}$,
\[
a^{\top}\nabla^{2}\mathcal{L}(\beta^{\ast})a = a^{\top}H^{\ast}a + a^{\top}D_{2}a \le \lambda_{\max}(H^{\ast})\|a\|_{2}^{2} + \|D_{2}\|_{\infty}\|a\|_{1}^{2}.
\]
For $a = e_{j}$, $\|e_{j}\|_{2} = \|e_{j}\|_{1} = 1$; for $a = \hat{v}^{j}$, Step~1 gives $\sup_{j\in[p]}\|v^{j\ast}\|_{2} = O(1)$, $\sup_{j\in[p]}\|v^{j\ast}\|_{1} = O(\sqrt{p_{1}})$, and $\sup_{j\in[p]}\|\hat{v}^{j} - v^{j\ast}\|_{1} = \sup_{j\in[p]}\|\hat{w}^{j} - w^{j\ast}\|_{1} = O_{P}(n^{-1/2}p_{1}\sqrt{\log p}) = o_{P}(1)$, so $\sup_{j\in[p]}\|\hat{v}^{j}\|_{2} = O_{P}(1)$ and $\sup_{j\in[p]}\|\hat{v}^{j}\|_{1} = O_{P}(\sqrt{p_{1}})$. Since $\lambda_{\max}(H^{\ast}) \le C_{h}$ (Assumption~\ref{assump.eds.4}), $\|D_{2}\|_{\infty} = O_{P}(\sqrt{\log p / n})$ (Lemma~E.3 of \citealp{fang2017testing}), and $p_{1}\sqrt{\log p / n} = o(1)$ (Assumption~\ref{assump.eds.5}), we obtain
\[
\max_{j\in[p]}\left\{\hat{v}^{j\top}\nabla^{2}\mathcal{L}(\hat{\beta})\hat{v}^{j} + e_{j}^{\top}\nabla^{2}\mathcal{L}(\hat{\beta})e_{j}\right\} = O_{P}(1).
\]
Moreover, $\max_{j\in[p]}\xi_{j} \le 2C_{X}\|\hat{\beta} - \beta^{\ast}\|_{1} = O_{P}(p_{1}\sqrt{\log p / n}) = o_{P}(1)$ by (\ref{eq.lasso.l1l2}) and Assumption~\ref{assump.eds.5}, so on the high-probability event $\{\max_{j\in[p]}2\xi_{j} \le 1\}$, $e^{2\xi_{j}} - 1 \le 2e\xi_{j} \le 4eC_{X}|\hat{\beta}_{j} - \beta_{j}^{\ast}|$ for all $j \in [p]$. Consequently, uniformly in $j \in [p]$,
\[
\left|\frac{\partial\hat{U}_{j}}{\partial\alpha}\bigg|_{\alpha=\hat{\beta}_{j}} - \frac{\partial\hat{U}_{j}}{\partial\alpha}\bigg|_{\alpha=\overline{\beta}_{j}}\right| \le O_{P}(1)\cdot|\hat{\beta}_{j} - \beta_{j}^{\ast}|.
\]
Since $\sup_{j\in[p]}|\nabla_{j\mid-j}^{2}\mathcal{L}(\hat{\beta})^{-1}| \le C_{h} + o_{P}(1) = O_{P}(1)$ by Step~2 and Assumption~\ref{assump.eds.4}, and $\|\hat{\beta} - \beta^{\ast}\|_{2} = O_{P}(\sqrt{p_{1}\log p / n})$ by Lemma~\ref{lemma.RE} and (\ref{eq.lasso.l1l2}), the third term is bounded uniformly over $j \in [p]$ by
\[
O_{P}(1)\cdot n^{1/2}\|\hat{\beta} - \beta^{\ast}\|_{\infty}^{2} \le O_{P}(1)\cdot n^{1/2}\|\hat{\beta} - \beta^{\ast}\|_{2}^{2} = O_{P}\left(n^{-1/2}p_{1}\log p\right).
\]
Combining the bounds for all three terms gives $\|\Delta\|_{\infty} = \sup_{j\in[p]}|\Delta_{j}| = O_{P}(n^{-1/2}p_{1}\log p)$, which is our desired result. 


\subsection{A more general set of assumptions in place of Assumptions~S6 and S7}
\label{sec.web.appendix.c.4}
For each layer $m=1,\dots,M$, let $\mathcal{A}_{m}$ denote the set of all possible values of $|\mathcal{A}_{g}^{m}|$ for $g\in\mathcal{H}_{0}^{m}$. Recall that 
\[
s_{m}(k,p) = \sum_{g\in\mathcal{H}_{0}^{m}} \mathbf{1}\!\left( \left|\mathcal{A}_{g}^{m}\right| = k \right),
\]
as defined in Assumption~S7. 

\begin{assumption} \label{assump.eds.8}
For each $m=1,\dots,M$, the set $\mathcal{A}_{m}$ can be partitioned into two disjoint subsets, $\mathcal{A}_{m,1}$ and $\mathcal{A}_{m,2}$, such that $\mathcal{A}_{m} = \mathcal{A}_{m,1} \cup \mathcal{A}_{m,2}$, $\mathcal{A}_{m,1} \cap \mathcal{A}_{m,2} = \emptyset$, and 

(i) $|\mathcal{A}_{m,1}| \ge 1$, and 
\[
p_{m} := \min_{k \in \mathcal{A}_{m,1}} \{ k s_{m}(k,p) \}
\]
is of the same order as $p$, i.e., $p_{m} \asymp p$, 

(ii)
\[
\frac{1}{G_{m}} \sum_{k \in \mathcal{A}_{m,2}} s_{m}(k,p) \longrightarrow 0,
\]

(iii)
\[
G_{m} \min(\mathcal{A}_{m,2}) \ge \frac{\sum_{g\in\mathcal{H}^{m}_{0}}|\mathcal{A}^{m}_{g}|}{C}
\]
for some sufficiently large constant $C>0$, where $\min(\mathcal{A}_{m,2}) := \min_{k \in \mathcal{A}_{m,2}} k$, and $\sum_{g\in\mathcal{H}^{m}_{0}}|\mathcal{A}^{m}_{g}|$ is the total number of null covariates in the null groups on the $m$th layer,

(iv) 
\[
\max(\mathcal{A}_{m,2}) \le C \min(\mathcal{A}_{m,2})
\]
for some sufficiently large constant $C>0$, where $\max(\mathcal{A}_{m,2}) := \max_{k \in \mathcal{A}_{m,2}} k$.
\end{assumption}

Assumption~\ref{assump.eds.8} provides a more general set of conditions compared to Assumptions~S6 and~S7.  
We refer to elements in $\mathcal{A}_{m,1}$ as \emph{good group sizes}, and to those in $\mathcal{A}_{m,2}$ as \emph{bad group sizes}.  
For each layer, Assumption~\ref{assump.eds.8}(i) ensures that there are sufficiently many covariates in the null groups with good group sizes.  
Assumption~\ref{assump.eds.8}(ii) requires that the number of null groups with bad group sizes is negligible relative to the total number of groups in the layer.  
Assumption~\ref{assump.eds.8}(iii)--(iv) further constrain the bad group sizes to be neither too small nor too heterogeneous in magnitude. If there is no bad group size, Assumption~\ref{assump.eds.8}(ii)--(iv) are no longer needed.

Note that if Assumption~S6 holds---namely, the group sizes are uniformly bounded by a constant $C_{M}>0$---then Assumption~\ref{assump.eds.8}(iii)--(iv) are automatically satisfied.  
If Assumption~S7 also holds, to satisfy Assumption~\ref{assump.eds.8}(i)--(ii), for each $k$, we can assign $k\in\mathcal{A}_{m,1}$ if the corresponding $p_{n}$ in Assumption~S7 belongs to the first subsequence, and $k\in\mathcal{A}_{m,2}$ otherwise.  
This also ensures that $\mathcal{A}_{m,1}$ is nonempty, since
\[
\sum_{k\in[C_{M}]}ks_{m}(k,p)=\sum_{k\in\mathcal{A}_{m}}ks_{m}(k,p)\ge p-C_{M}p_{1}
\]
implies that
\[
\max_{k\in\mathcal{A}_{m}}s_{m}(k,p)\ge\frac{1}{C_{M}}\max_{k\in\mathcal{A}_{m}}ks_{m}(k,p)\ge\frac{1}{C^{2}_{M}}\sum_{k\in\mathcal{A}_{m}}ks_{m}(k,p)\ge\frac{p-C_{M}p_{1}}{C^{2}_{M}}.
\]

\begin{theorem} \label{thm.eds.2}
For any multilayer FDR control levels $\alpha_{1}, \dots, \alpha_{M} \in (0, 1)$, under Assumptions~\ref{assump.eds.1}--\ref{assump.eds.5} and \ref{assump.eds.8}, we have 
\[
\limsup_{n,p \to \infty} \mathrm{FDR}_{m} \le \alpha_{m}, \quad \text{for all } m = 1, \dots, M,
\]
for the eDS procedure outlined in Algorithm~1, with any fixed tuning parameters $\alpha_{\mathrm{thres}} \in (0, 1)$, $\epsilon_{1} \ge 0$, $\epsilon_{2} > 0$, and fixed number of splits $B \ge 1$.
\end{theorem}

Since the above theorem implies Theorem 1, we just prove Theorem~\ref{thm.eds.2} in the following. 

\subsection{Proof of Theorem~\ref{thm.eds.2}}
\label{sec.web.appendix.c.5}
Following the proof of Theorem S.4 of \cite{gablenz2025catch},
\[
\mathrm{FDP}_{m}\le\frac{\alpha_{m}}{G_{m}}\sum_{g\in\mathcal{H}_{0}^{m}}e_{\mathcal{A}_{g}^{m}},
\]
where $e_{A_{g}^{m}}$, $g\in[G_{m}]$ are computed from 
\[
e_{A_{g}^{m}}=\frac{1}{|\mathcal{A}_{g}^{m}|}\sum_{j\in\mathcal{A}_{g}^{m}}\overline{e}_{j}.
\]
In order to prove Theorem~\ref{thm.eds.2}, it is suffice to show that for all $m=1,\dots,M$,
\[
\frac{1}{G_{m}}\sum_{g\in\mathcal{H}_{0}^{m}}e_{\mathcal{A}_{g}^{m}}\le1+o_{P}(1),
\]
or equivalently, 
\begin{equation} \label{eq.thm2.proof.1}
\frac{1}{G_{m}}\sum_{g\in\mathcal{H}_{0}^{m}}\left(\frac{1}{|\mathcal{A}_{g}^{m}|}\sum_{j\in\mathcal{A}_{g}^{m}}\overline{e}_{j}\right)\le1+o_{P}(1).
\end{equation}
Since $\overline{e}_{j}=\frac{1}{B}\sum_{b\in[B]}e_{j,b}$, (\ref{eq.thm2.proof.1}) could
be proved as long as for each split $b=1,\dots,B$, we have 
\[
\frac{1}{G_{m}}\sum_{g\in\mathcal{H}_{0}^{m}}\left(\frac{1}{|\mathcal{A}_{g}^{m}|}\sum_{j\in\mathcal{A}_{g}^{m}}e_{j,b}\right)\le1+o_{P}(1).
\]
Since all splits are random splits, we could suppress the subscript
$b$ here and it is suffice to prove that 
\begin{equation} \label{eq.thm2.proof.2}
\frac{1}{G_{m}}\sum_{g\in\mathcal{H}_{0}^{m}}\left(\frac{1}{|\mathcal{A}_{g}^{m}|}\sum_{j\in\mathcal{A}_{g}^{m}}e_{j}\right)\le1+o_{P}(1),
\end{equation}
where $e_{j}$, $j\in[p]$ are computed from a general split. In addition,
in the following proof, a general layer $m\in[M]$ will be considered.

For a general threshold $T$, 
\[
e_{j}=p\frac{\mathbf{1}(M_{j}\ge T)}{\max\left\{ \epsilon_{2},\sum_{k\in[p]}\mathbf{1}(M_{k}\le-T)\right\} }
\]
from equation \eqref{eq.ac.e.value}. So the left-hand side of (\ref{eq.thm2.proof.2}) could be written
as 
\begin{align}
\frac{1}{G_{m}} & \sum_{g\in\mathcal{H}_{0}^{m}}\left(\frac{1}{|\mathcal{A}_{g}^{m}|}\sum_{j\in\mathcal{A}_{g}^{m}}e_{j}\right)\nonumber \\
 & \quad\quad\quad=\frac{1}{G_{m}}\sum_{g\in\mathcal{H}_{0}^{m}}\left(\frac{p}{|\mathcal{A}_{g}^{m}|}\sum_{j\in\mathcal{A}_{g}^{m}}\frac{\mathbf{1}(M_{j}\ge T)}{\max\left\{ \epsilon_{2},\sum_{k\in[p]}\mathbf{1}(M_{k}\le-T)\right\} }\right)\nonumber \\
 & \quad\quad\quad=\frac{p/G_{m}}{\max\left\{ \epsilon_{2},\sum_{j\in[p]}\mathbf{1}(M_{j}\le-T)\right\} }\sum_{g\in\mathcal{H}_{0}^{m}}\left\{ \frac{1}{|\mathcal{A}_{g}^{m}|}\sum_{j\in\mathcal{A}_{g}^{m}}\mathbf{1}(M_{j}\ge T)\right\} , \label{eq.thm2.proof.3}
\end{align}
where 
\begin{align}
\sum_{g\in\mathcal{H}_{0}^{m}}\left\{ \frac{1}{|\mathcal{A}_{g}^{m}|}\sum_{j\in\mathcal{A}_{g}^{m}}\mathbf{1}(M_{j}\ge T)\right\}  & =\sum_{k\in\mathcal{A}_{m,1}}\left\{ \frac{1}{k}\sum_{g\in\mathcal{H}_{0}^{m}}\sum_{j\in\mathcal{A}_{g}^{m}}\mathbf{1}\left(M_{j}\ge T,|\mathcal{A}_{g}^{m}|=k\right)\right\} \nonumber \\
 & \quad\quad\quad+\sum_{k\in\mathcal{A}_{m,2}}\left\{ \frac{1}{k}\sum_{g\in\mathcal{H}_{0}^{m}}\sum_{j\in\mathcal{A}_{g}^{m}}\mathbf{1}\left(M_{j}\ge T,|\mathcal{A}_{g}^{m}|=k\right)\right\} . \label{eq.thm2.proof.4}
\end{align}

For $t>0$, denote 
\[
H(t)=\Pr\left(\mathrm{sign}(Z_{1}Z_{2})f(|Z_{1}|,|Z_{2}|)>t\right),
\]
where $Z_{1},Z_{2}$ independently follow the standard Gaussian distribution.
Since $H(t)$ is strictly monotonely decreasing on $\mathbb{R}^{+}$,
we let $t^{\ast}>0$ be the unique value that satisfies
\[
H(t^{\ast})=\frac{\alpha_{\mathrm{thres}}p_{1,\mathrm{strong}}}{2(1-\alpha_{\mathrm{thres}})p_{0}}.
\]
By similar arguments as in step 6 of proof of Proposition 4.2 in \cite{dai2023scale},
the threshold $T_{b}$ defined in equation~\eqref{eq.knockoff.threshold} satisfy $T_{b}\le t^{\ast}$
almost surely for any $\alpha_{\mathrm{thres}}\in(0,1)$. In addition, by similar
arguments as in proof of Proposition 4.2 in \cite{dai2023scale},
\begin{align}
\sup_{T\in(0,t^{\ast}]}\bigg|\frac{\sum_{j\in\mathcal{H}_{0}}\mathbf{1}(M_{j}\le-T)}{p_{0}H(T)}-1\bigg| & \longrightarrow0\quad\quad\text{in probability}, \label{eq.thm2.proof.5} \\
\sup_{T\in(0,t^{\ast}]}\bigg|\frac{\sum_{j\in\mathcal{H}_{0}}\mathbf{1}(M_{j}\ge T)}{p_{0}H(T)}-1\bigg| & \longrightarrow0\quad\quad\text{in probability}, \label{eq.thm2.proof.6}
\end{align}
By (\ref{eq.thm2.proof.5}), 
\begin{equation} \label{eq.thm2.proof.7}
\sum_{j\in[p]}\mathbf{1}(M_{j}\le-T)\ge\sum_{j\in\mathcal{H}_{0}}(M_{j}\le-T)\ge(1-\epsilon)p_{0}H(T),
\end{equation}
where $\epsilon>0$ is sufficiently small when $n,p\to\infty$. 

For the first term in the right-hand side of (\ref{eq.thm2.proof.4}), since $ks_{m}(k,p)\asymp p$
for all $k\in\mathcal{A}_{m,1}$, again by similar arguments as in
proof of Proposition 4.2 in \cite{dai2023scale}, for all $k\in\mathcal{A}_{m,1}$,
\begin{equation} \label{eq.thm2.proof.8}
\sup_{T\in(0,t^{\ast}]}\bigg|\frac{\sum_{g\in\mathcal{H}_{0}^{m}}\sum_{j\in\mathcal{A}_{g}^{m}}\mathbf{1}\left(M_{j}\ge T,|\mathcal{A}_{g}^{m}|=k\right)}{H(T)\cdot ks_{m}(k,p)}-1\bigg|\longrightarrow0\quad\quad\text{in probability},
\end{equation}
and
\begin{equation} \label{eq.thm2.proof.8.5}
\sup_{T\in(0,t^{\ast}]}\bigg|\frac{\sum_{g\in\mathcal{H}^{m}_{0}}\sum_{j\in\mathcal{A}^{m}_{g}}\mathbf{1}\left(M_{j}\ge T\right)}{H(T)\cdot\sum_{g\in\mathcal{H}^{m}_{0}}|\mathcal{A}^{m}_{g}|}-1\bigg|\longrightarrow0\quad\quad\text{in probability}.
\end{equation}
Note that $|\mathcal{A}_{m,1}|$ is bounded since $p_{m}\asymp p$
and $|\mathcal{A}_{m,1}|p_{m}\le p$, so for some sufficiently small
$\epsilon>0$, 
\begin{align}
\sum_{k\in\mathcal{A}_{m,1}}\left\{ \frac{1}{k}\sum_{g\in\mathcal{H}_{0}^{m}}\sum_{j\in\mathcal{A}_{g}^{m}}\mathbf{1}\left(M_{j}\ge T,|\mathcal{A}_{g}^{m}|=k\right)\right\}  & \le(1+\epsilon)H(T)\sum_{k\in\mathcal{A}_{m,1}}s_{m}(k,p)\nonumber \\
 & =(1+\epsilon)H(T)\left\{ G_{m}-\sum_{k\in\mathcal{A}_{m,2}}s_{m}(k,p)\right\} , \label{eq.thm2.proof.9}
\end{align}
when $n,p\to\infty$. 

Now we deal with the second term in the right-hand side of (\ref{eq.thm2.proof.4}). By
(\ref{eq.thm2.proof.6}), (\ref{eq.thm2.proof.8}) and (\ref{eq.thm2.proof.8.5}), for some sufficiently small $\epsilon>0$, 
\begin{align}
\sum_{k\in\mathcal{A}_{m,2}}\sum_{g\in\mathcal{H}_{0}^{m}} & \sum_{j\in\mathcal{A}_{g}^{m}}\mathbf{1}\left(M_{j}\ge T,|\mathcal{A}_{g}^{m}|=k\right)\nonumber \\
 & =\sum_{g\in\mathcal{H}^{m}_{0}}\sum_{j\in\mathcal{A}^{m}_{g}}\mathbf{1}\left(M_{j}\ge T\right)-\sum_{k\in\mathcal{A}_{m,1}}\sum_{g\in\mathcal{H}_{0}^{m}}\sum_{j\in\mathcal{A}_{g}^{m}}\mathbf{1}\left(M_{j}\ge T,|\mathcal{A}_{g}^{m}|=k\right)\nonumber \\
 & \le(1+\epsilon)H(T)\sum_{g\in\mathcal{H}^{m}_{0}}|\mathcal{A}^{m}_{g}|-(1-\epsilon)H(T)\sum_{k\in\mathcal{A}_{m,1}}ks_{m}(k,p)\nonumber \\
 & =(1-\epsilon)H(T)\sum_{k\in\mathcal{A}_{m,2}}ks_{m}(k,p)+2\epsilon H(T)\sum_{g\in\mathcal{H}^{m}_{0}}|\mathcal{A}^{m}_{g}|. \label{eq.thm2.proof.10}
\end{align}
Since 
\begin{equation} \label{eq.thm2.proof.11}
\sum_{k\in\mathcal{A}_{m,2}}ks_{m}(k,p)\le\max(\mathcal{A}_{m,2})\sum_{k\in\mathcal{A}_{m,2}}s_{m}(k,p),
\end{equation}
combining (\ref{eq.thm2.proof.10}) with (\ref{eq.thm2.proof.11}), we have
\begin{align}
\sum_{k\in\mathcal{A}_{m,2}} & \left\{ \frac{1}{k}\sum_{g\in\mathcal{H}_{0}^{m}}\sum_{j\in\mathcal{A}_{g}^{m}}\mathbf{1}\left(M_{j}\ge T,|\mathcal{A}_{g}^{m}|=k\right)\right\} \nonumber \\
 & \quad\quad\quad\le\frac{1}{\min(\mathcal{A}_{m,2})}\sum_{k\in\mathcal{A}_{m,2}}\sum_{g\in\mathcal{H}_{0}^{m}}\sum_{j\in\mathcal{A}_{g}^{m}}\mathbf{1}\left(M_{j}\ge T,|\mathcal{A}_{g}^{m}|=k\right)\nonumber \\
 & \quad\quad\quad\le(1-\epsilon)H(T)\frac{\max(\mathcal{A}_{m,2})}{\min(\mathcal{A}_{m,2})}\sum_{k\in\mathcal{A}_{m,2}}s_{m}(k,p)+2\epsilon H(T)\frac{\sum_{g\in\mathcal{H}^{m}_{0}}|\mathcal{A}^{m}_{g}|}{\min(\mathcal{A}_{m,2})}. \label{eq.thm2.proof.12}
\end{align}

Now combining (\ref{eq.thm2.proof.3}), (\ref{eq.thm2.proof.4}), (\ref{eq.thm2.proof.7}), (\ref{eq.thm2.proof.9}), and (\ref{eq.thm2.proof.12}) together, for some
sufficiently small $\epsilon>0$, we have 
\begin{align*}
\frac{1}{G_{m}} & \sum_{g\in\mathcal{H}_{0}^{m}}\left(\frac{1}{|\mathcal{A}_{g}^{m}|}\sum_{j\in\mathcal{A}_{g}^{m}}e_{j}\right)\\
 & \quad\le\frac{p/G_{m}}{(1-\epsilon)p_{0}}\left[(1+\epsilon)G_{m}+\frac{2\epsilon \sum_{g\in\mathcal{H}^{m}_{0}}|\mathcal{A}^{m}_{g}|}{\min(\mathcal{A}_{m,2})}+\left\{ (1-\epsilon)\frac{\max(\mathcal{A}_{m,2})}{\min(\mathcal{A}_{m,2})}-(1+\epsilon)\right\} \sum_{k\in\mathcal{A}_{m,2}}s_{m}(k,p)\right]\\
 & \quad=\frac{(1+\epsilon)p}{(1-\epsilon)p_{0}}+\frac{2\epsilon}{1-\epsilon}\cdot\frac{p}{p_{0}}\cdot\frac{\sum_{g\in\mathcal{H}^{m}_{0}}|\mathcal{A}^{m}_{g}|}{G_{m}\min(\mathcal{A}_{m,2})}\\
 & \quad\quad\quad\quad+\frac{p}{(1-\epsilon)p_{0}}\cdot\left\{ (1-\epsilon)\frac{\max(\mathcal{A}_{m,2})}{\min(\mathcal{A}_{m,2})}-(1+\epsilon)\right\} \cdot\frac{1}{G_{m}}\sum_{k\in\mathcal{A}_{m,2}}s_{m}(k,p),
\end{align*}
when $n,p\to\infty$. Since $p_{0}/p\to1$ due to Assumption S5, the result follows by applying Assumption \ref{assump.eds.8}.

\section{Detailed simulation setup and additional simulation results}
\label{sec.supp.simulations}

\subsection{Detailed simulation design and data-generating process}
\label{sec.supp.sim.design}
We provide here the complete mathematical details of the simulation models and operational procedures summarized in Section~\ref{section.simulations} of the main article.

\subsubsection{Hierarchical predictor structure and correlation}
Predictor features are generated by first sampling a latent multivariate normal vector $\mathbf{Z} = (Z_1, \dots, Z_p)^\top \sim N_p(0, \Sigma)$, where $\Sigma$ possesses a block-diagonal AR(1) structure with $\Sigma_{ij} = \rho^{|i-j|}$ within each gene group $\mathcal{A}_g^2$ ($\rho = 0.9$ or $0.8$) and zero across different groups. To mimic single nucleotide polymorphisms (SNPs) in genome-wide association studies, the minor allele frequency (MAF) $p_{\mathrm{MAF}, j}$ for each SNP $j \in [p]$ is independently drawn from $\mathrm{Unif}(0.05, 0.20)$. The continuous latent component $Z_j$ is then trichotomized into discrete minor allele counts $X_j \in \{0, 1, 2\}$ under Hardy--Weinberg equilibrium by applying cutoff thresholds:
\[
X_j = \begin{cases} 
0, & \text{if } Z_j < \Phi^{-1}((1 - p_{\mathrm{MAF}, j})^2), \\ 
1, & \text{if } \Phi^{-1}((1 - p_{\mathrm{MAF}, j})^2) \le Z_j < \Phi^{-1}(1 - p_{\mathrm{MAF}, j}^2), \\ 
2, & \text{if } Z_j \ge \Phi^{-1}(1 - p_{\mathrm{MAF}, j}^2),
\end{cases}
\]
where $\Phi(\cdot)$ denotes the standard normal cumulative distribution function. In the $(n, p) = (400, 600)$ regime, predictors are grouped into 60 groups (20 groups each of size 5, 10, and 15). In the $(n, p) = (800, 1200)$ regime, predictors are grouped into 80 groups (16 groups each of size 5, 10, 15, 20, and 25).

\subsubsection{Survival event times and dependent censoring}
Failure times $T$ are generated from a Cox proportional hazards model with a Weibull baseline hazard function:
\[
\Lambda(t \mid \mathbf{X}) = (\eta t)^\kappa \exp(\beta^{*\top}\mathbf{X}),
\]
with scale parameter $\eta = 1$ and shape parameter $\kappa = 1.5$. The event time is generated via probability integral transform as $T = \{-\log(U_T) / (\eta^\kappa \exp(\beta^{*\top}\mathbf{X}))\}^{1/\kappa}$, where $U_T \sim \mathrm{Unif}(0, 1)$ independently of $\mathbf{X}$. The non-null covariates $\mathcal{H}_1$ are selected as follows:
\begin{itemize}
    \item When $(n, p) = (400, 600)$, 6 non-null groups are selected at random, and $p_1 = 10$ predictors randomly selected within these groups are assigned nonzero coefficients in $\beta^*$. Five coefficients are set to $+A$ and five to $-A$, where $A$ denotes the signal magnitude marked on the horizontal axis of Figures~\ref{figure.1.eds}--\ref{figure.4.eds}.
    \item When $(n, p) = (800, 1200)$, 8 non-null groups are selected at random, and $p_1 = 20$ predictors randomly selected within these groups are assigned nonzero coefficients (10 positive and 10 negative).
\end{itemize}
To induce realistic, covariate-dependent censoring, censoring times are generated as
\[
C = \min\{U, E\},
\]
where $U \sim \mathrm{Unif}(25, 35)$ represents administrative study termination time, and $E \sim \mathrm{Exp}(\lambda)$ represents time at loss to follow-up, with hazard rate $\lambda = \exp(\beta_{\mathrm{censor}}^\top \mathbf{X}) + \epsilon_C$. In the $p = 600$ setting, the censoring vector $\beta_{\mathrm{censor}}$ contains $2p_1 = 20$ nonzero entries: 10 entries share identical positions and values with the true coefficients in $\beta^*$, while the other 10 are assigned to other covariates with equal magnitudes $A$ (five positive and five negative). The scalar offset $\epsilon_C$ is calibrated to yield an empirical censoring rate of approximately 28\%. In the $p = 1200$ setting, $\beta_{\mathrm{censor}}$ contains $2p_1 = 40$ nonzero coefficients constructed analogously.

\subsubsection{Evaluation metrics and competing procedures}
For each simulation setting, 100 independent Monte Carlo replications are conducted. In replication $r \in [100]$, let $\mathcal{R}_1^{(r)}$ and $\mathcal{R}_2^{(r)}$ denote the set of rejected covariates (individual level) and rejected groups (group level), respectively. The empirical false discovery rate and empirical power are computed as:
\begin{align*}
\mathrm{FDR}_1 & = \frac{1}{100} \sum_{r=1}^{100} \frac{|\mathcal{R}_1^{(r)} \cap \mathcal{H}_0|}{\max\{|\mathcal{R}_1^{(r)}|, 1\}}, 
\quad\quad 
\mathrm{Power}_1 = \frac{1}{100} \sum_{r=1}^{100} \frac{|\mathcal{R}_1^{(r)} \cap \mathcal{H}_1|}{p_1}, \\
\mathrm{FDR}_2 & = \frac{1}{100} \sum_{r=1}^{100} \frac{|\mathcal{R}_2^{(r)} \cap \mathcal{H}_0^2|}{\max\{|\mathcal{R}_2^{(r)}|, 1\}}, 
\quad\quad 
\mathrm{Power}_2 = \frac{1}{100} \sum_{r=1}^{100} \frac{|\mathcal{R}_2^{(r)} \cap \mathcal{H}_1^2|}{G_{2,1}},
\end{align*}
where $\mathcal{H}_1^2$ and $G_{2,1} = |\mathcal{H}_1^2|$ denote the set and number of non-null groups, respectively.

All methods employ the same debiased lasso estimator described in Section~\ref{sec.debiased.lasso.estimator} of the main article, with the decorrelation tuning parameter $\lambda_j$ chosen by the 5-fold cross-validation procedure in \ref{sec.supp.tuning.debiased}. The single data-splitting method (DS) \citep{dai2023scale}  and its ad hoc multilayer extension split the sample once into two equal halves ($n/2$ each). The multiple data-splitting method (MDS)  \citep{dai2023scale}, its ad hoc multilayer extension and our proposed eDS procedure all perform $B = 20$ random sample splits. 

\subsection{Simulation results under a small-signal-magnitude setting for $(n, p, \rho, p_1) = (400, 600, 0.9, 10)$}
\begin{figure}[htb] 
\centering
\includegraphics[scale = 0.4]{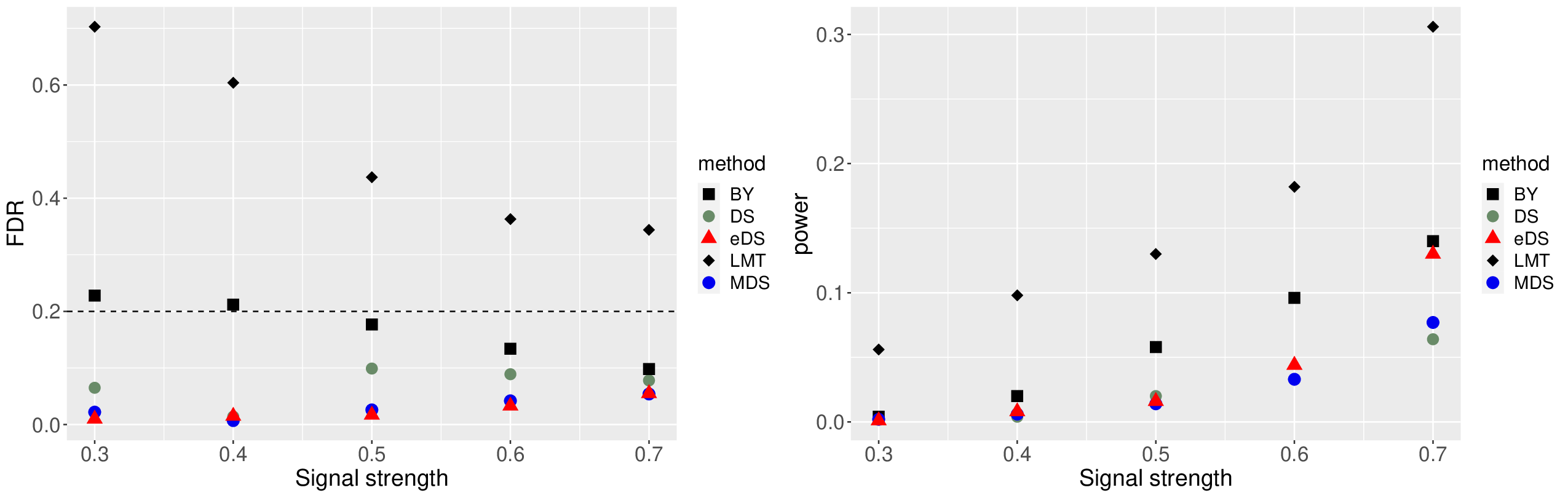}
  \caption{Empirical individual level FDRs and powers for $(n, p, \rho, p_1) = (400, 600, 0.9, 10)$ under a small-signal-magnitude setting. Nominal FDR level $\alpha=0.2$ was used.} \label{Figure.S1.eds}
\end{figure} 

\subsection{Simulation results for $(n, p, \rho, p_1) = (400, 600, 0.8, 10)$}
\label{sec.web.appendix.d.3}
\begin{figure}[htb]
\centering
\includegraphics[scale = 0.4]{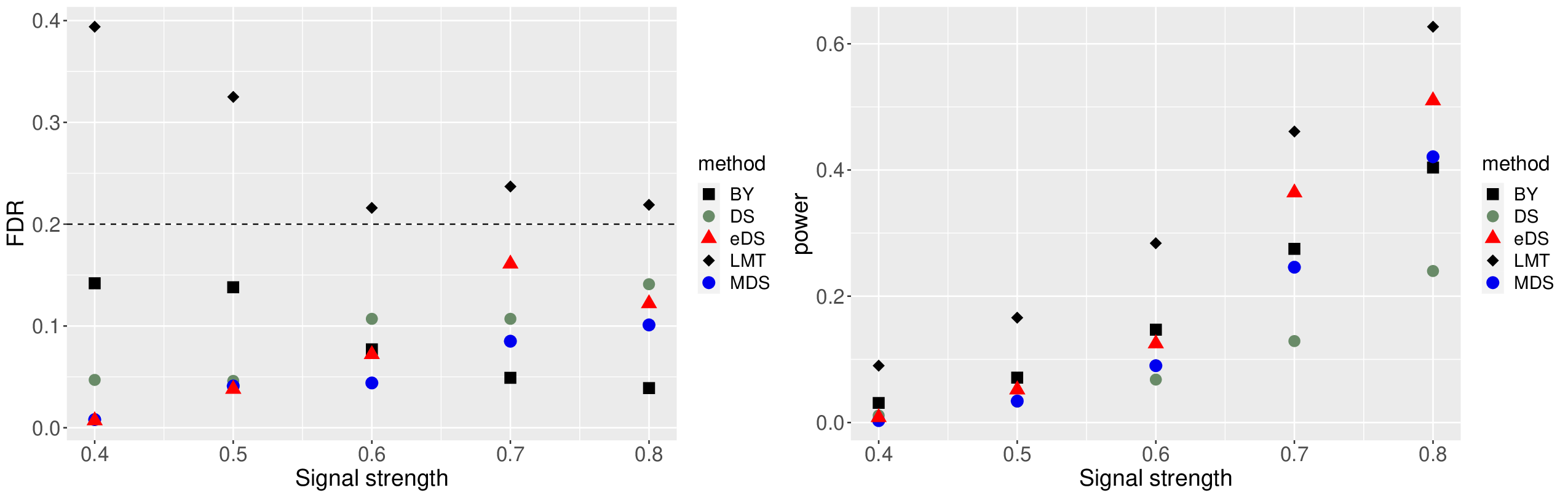}
  \caption{Empirical individual level FDRs and powers for $(n, p, \rho, p_1) = (400, 600, 0.8, 10)$. Nominal FDR level $\alpha=0.2$ was used.}
\end{figure} 

\begin{figure}[htb]
\centering
\includegraphics[scale = 0.4]{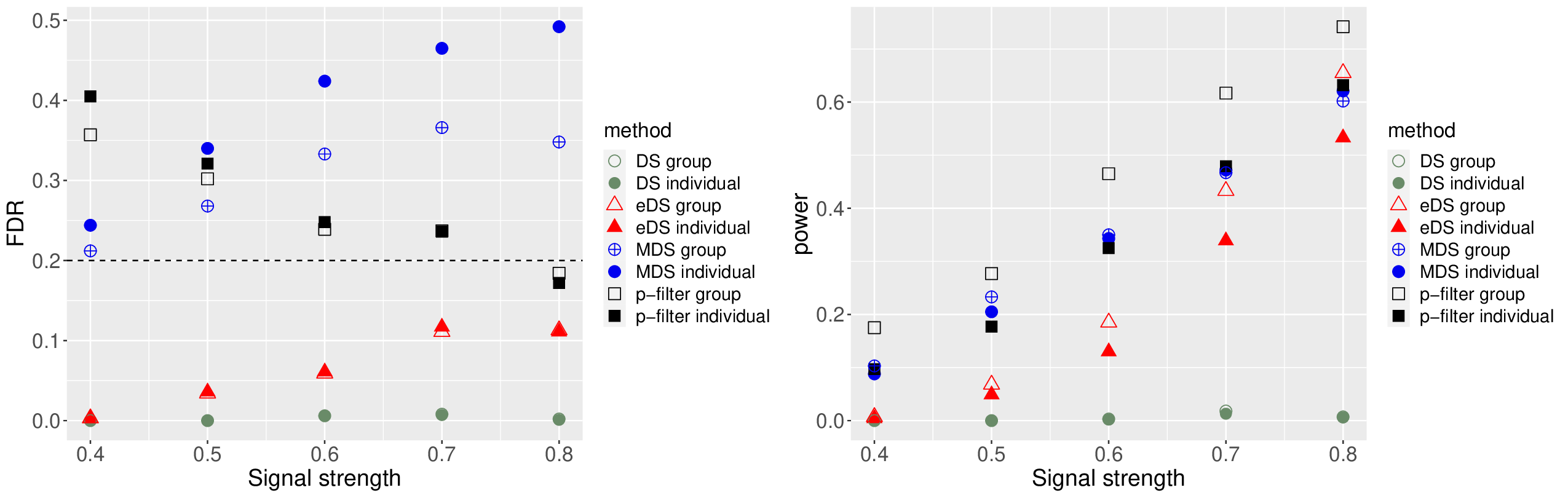}
  \caption{Empirical FDRs and powers for $(n, p, \rho, p_1) = (400, 600, 0.8, 10)$ under the multilayer FDR control setting. Nominal FDR levels $\alpha_1=\alpha_2=0.2$ were used.}
\end{figure} 

\subsection{Simulation results for $(n, p, \rho, p_1) = (400, 600, 0.8, 30)$} \label{sec.web.appendix.d.4}
The scenario here is constructed similar to those in \ref{sec.web.appendix.d.3}, but with 9 non-null groups and $2p_1 = 60$ nonzero coefficients in $\beta_{\mathrm{censor}}$.
\begin{figure}[htb]
\centering
\includegraphics[scale = 0.4]{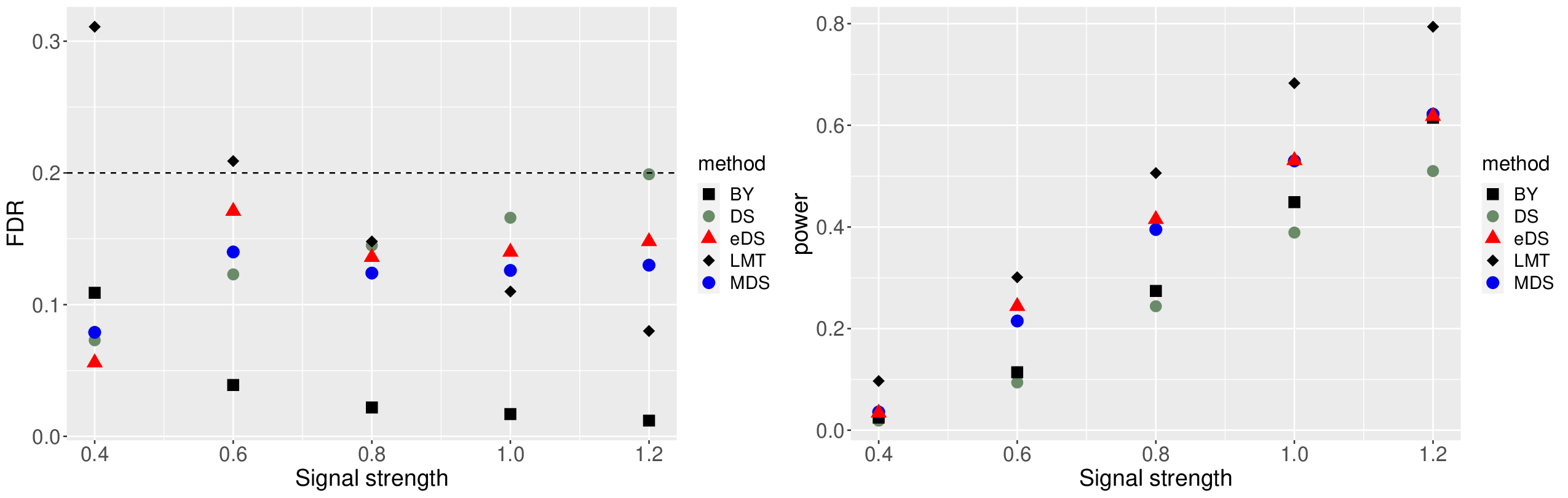}
  \caption{Empirical individual level FDRs and powers for $(n, p, \rho, p_1) = (400, 600, 0.8, 30)$. Nominal FDR level $\alpha=0.2$ was used.}
\end{figure} 

\begin{figure}[htb]
\centering
\includegraphics[scale = 0.4]{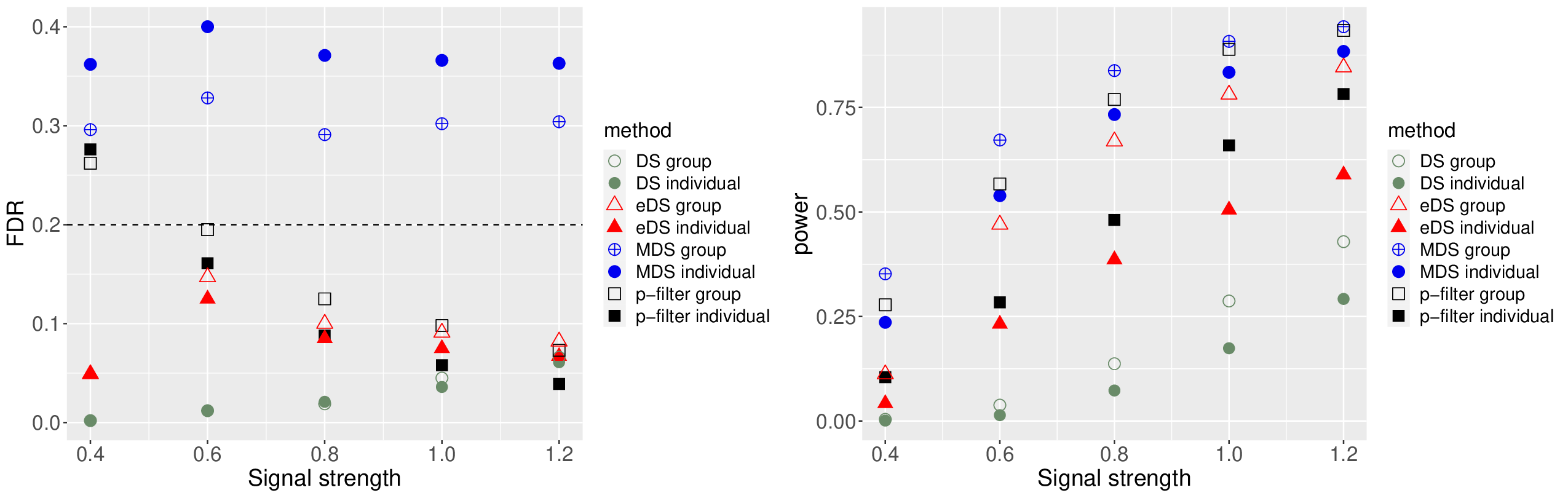}
  \caption{Empirical FDRs and powers for $(n, p, \rho, p_1) = (400, 600, 0.8, 30)$ under the multilayer FDR control setting. Nominal FDR levels $\alpha_1=\alpha_2=0.2$ were used.}\label{Figure.S5.eds}
\end{figure} 

\subsection{FDR and power under multilayer FDR control when $\epsilon_2=0.165,0.17,0.175,0.18,0.185$} \label{sec.web.appendix.d.5}
In the main simulation study, we used the default choice
$\epsilon_2=\alpha_1=0.2$ for multilayer FDR control at
$\alpha_1=\alpha_2=0.2$. In the ROSMAP application, we additionally
considered the smaller value $\epsilon_2=0.175$ as an exploratory
sensitivity choice. We therefore examined the
finite-sample behavior of eDS over the local grid
\[
\epsilon_2\in\{0.165,\;0.17,\;0.175,\;0.18,\;0.185\}
\]
using the same multilayer simulation configurations as in
Section~\ref{section.simulations}.

\begin{figure}[htb]
\centering
\includegraphics[scale = 0.8]{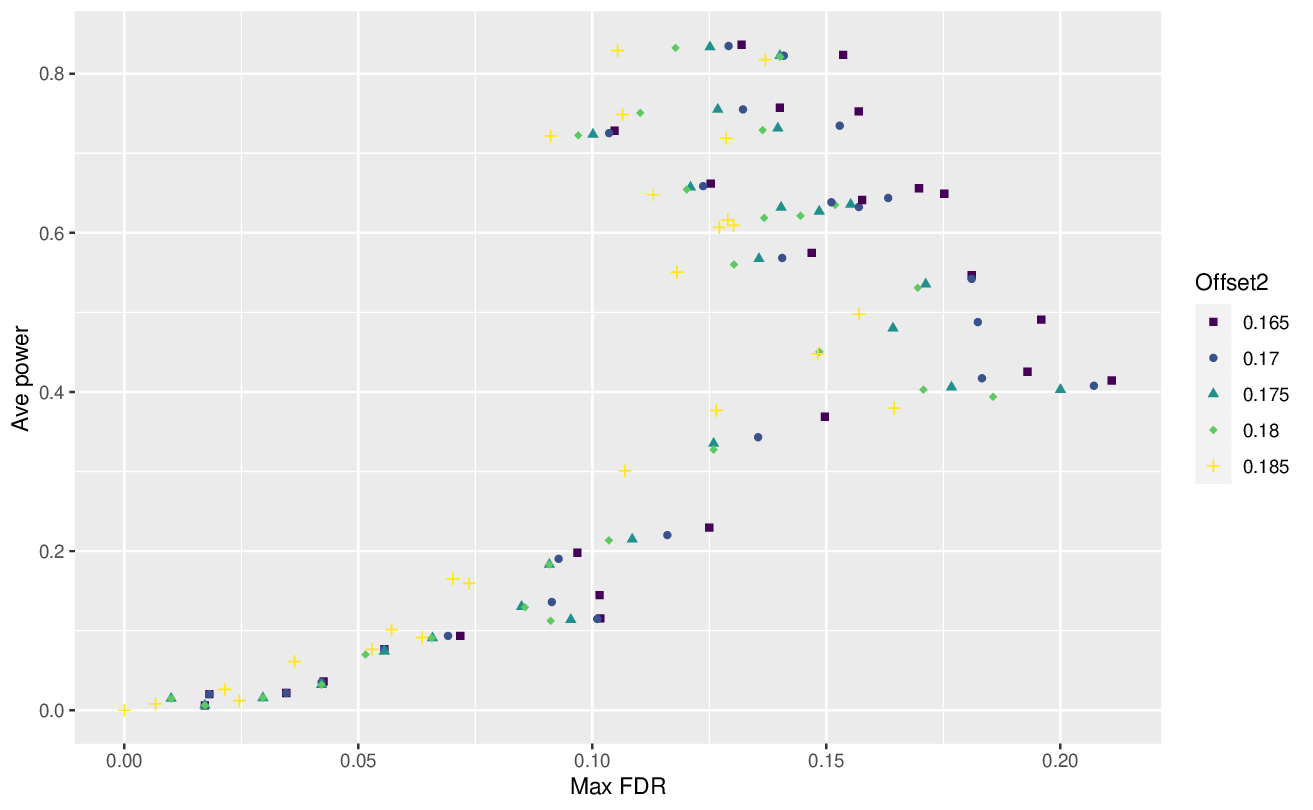}
  \caption{Plot of maximum FDR and average power using $\epsilon_2=0.165,0.17,0.175,0.18,0.185$ across all simulation scenarios under multilayer FDR control.}   \label{fig.supp.curve}
\end{figure}

Figure~\ref{fig.supp.curve} summarizes the results. Each point corresponds
to one simulation scenario; the horizontal axis is the larger of the
individual- and group-level empirical FDRs, and the vertical axis is the
average of the individual- and group-level empirical powers. For
$\epsilon_2=0.175$, the maximum empirical FDR remains smaller than the nominal
level $0.2$ across the simulated scenarios. These results
provide finite-sample evidence that the smaller value $0.175$ does not
cause a marked loss of FDR control in the simulated regimes. They are
exploratory: the grid does not include the default value $0.2$, and the
simulation results cannot establish FDR control for the ROSMAP dataset,
where the null covariates are unknown and only one dataset is analyzed.

Accordingly, we report the results for $\epsilon_2=0.175$ in Section~\ref{section.application.rosmap} as
an exploratory sensitivity analysis. The primary analysis uses the default
$\epsilon_2=0.2$; the analysis with $\epsilon_2=0.175$ shows that the additional
SNP-level and gene-level findings are obtained under a nearby tuning choice
that behaves reasonably in the simulation sensitivity check

\subsection{Heatmap plots regarding the impact of $\epsilon_1$ and $\epsilon_2$ on FDR and power} \label{sec.web.appendix.d.6}
\subsubsection{Heatmap plots for individual-level FDR control}
\begin{figure}[htb]
\centering
\includegraphics[scale = 1]{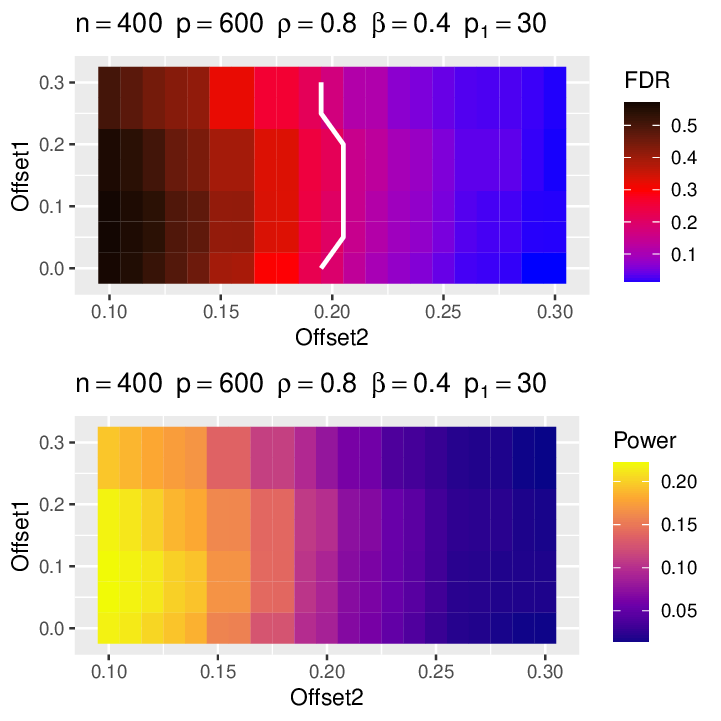}
  \caption{Heatmap plot of FDR and power under various choices of $\epsilon_1$ and $\epsilon_2$ when $n=400$, $p=600$, $\rho=0.8$ and  $p_1=30$. Signal magnitude is $0.4$.}
\end{figure} 

\begin{figure}[htb]
\centering
\includegraphics[scale = 1]{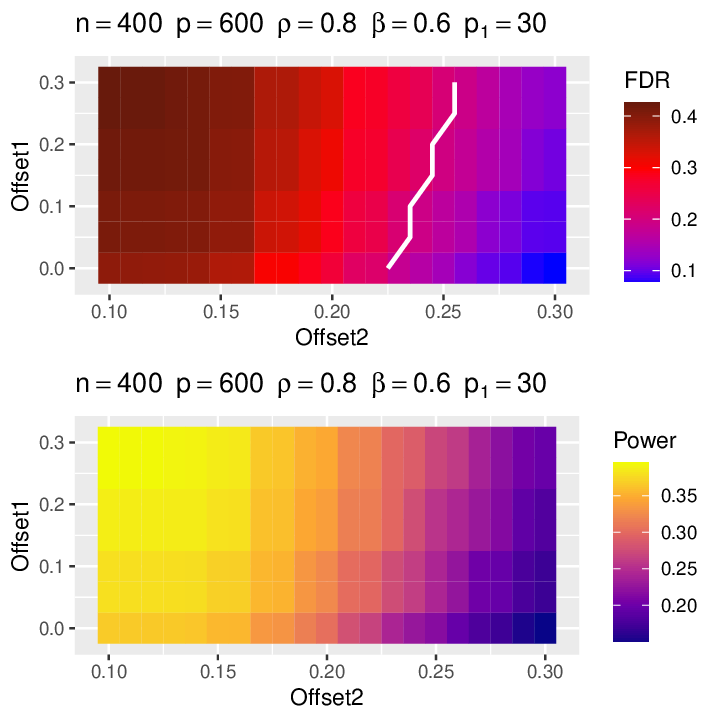}
  \caption{Heatmap plot of FDR and power under various choices of $\epsilon_1$ and $\epsilon_2$ when $n=400$, $p=600$, $\rho=0.8$ and  $p_1=30$. Signal magnitude is $0.6$.}
\end{figure} 

\begin{figure}[htb]
\centering
\includegraphics[scale = 1]{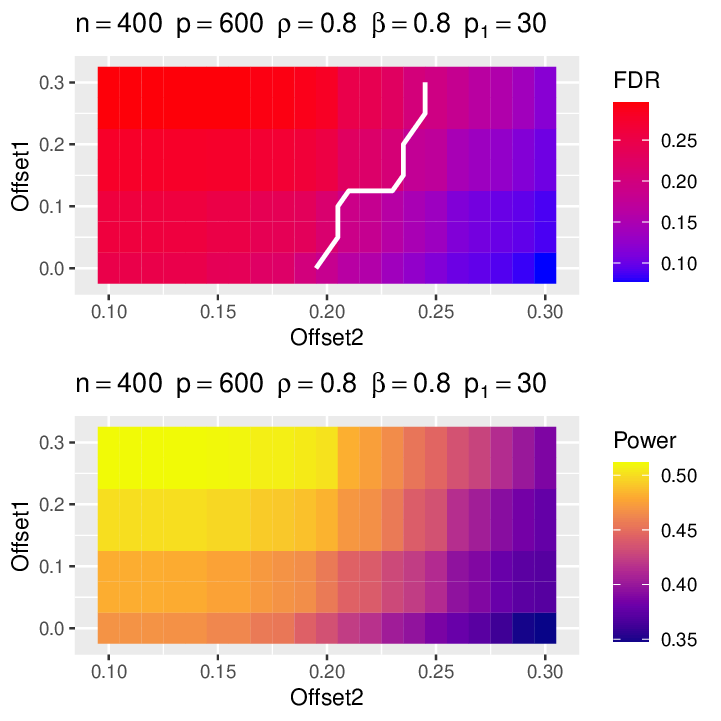}
  \caption{Heatmap plot of FDR and power under various choices of $\epsilon_1$ and $\epsilon_2$ when $n=400$, $p=600$, $\rho=0.8$ and  $p_1=30$. Signal magnitude is $0.8$.}
\end{figure} 

\begin{figure}[htb]
\centering
\includegraphics[scale = 1]{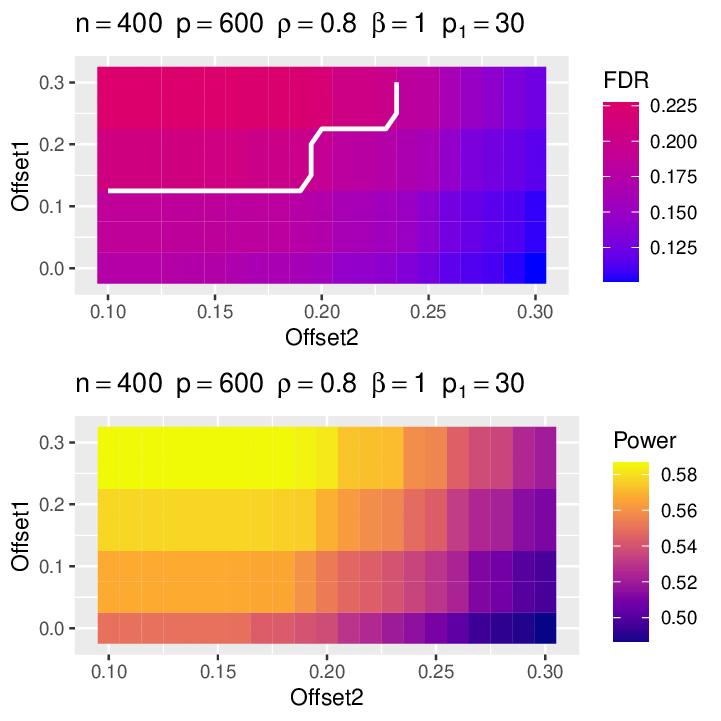}
  \caption{Heatmap plot of FDR and power under various choices of $\epsilon_1$ and $\epsilon_2$ when $n=400$, $p=600$, $\rho=0.8$ and $p_1=30$. Signal magnitude is $1$.}
\end{figure} 

\begin{figure}[htb]
\centering
\includegraphics[scale = 1]{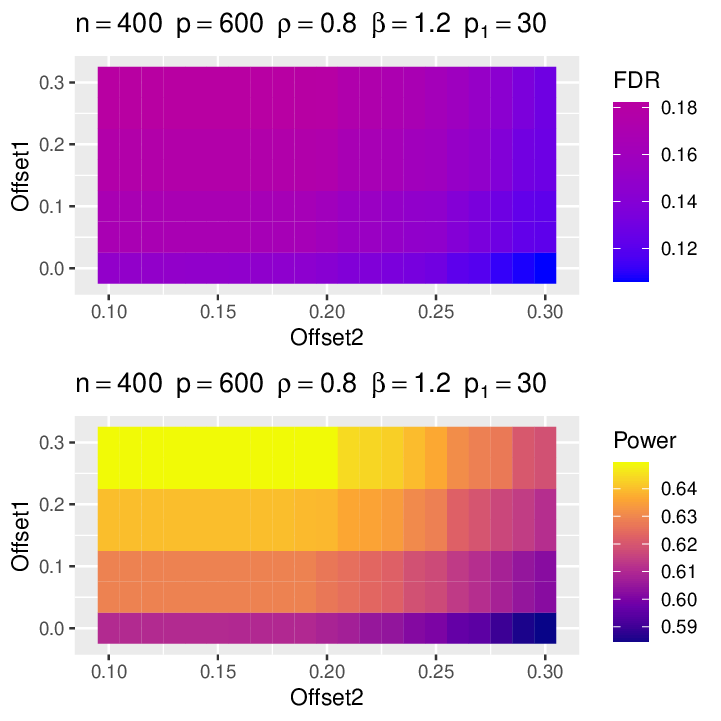}
  \caption{Heatmap plot of FDR and power under various choices of $\epsilon_1$ and $\epsilon_2$ when $n=400$, $p=600$, $\rho=0.8$ and  $p_1=30$. Signal magnitude is $1.2$.}
\end{figure} 

\begin{figure}[htb]
\centering
\includegraphics[scale = 1]{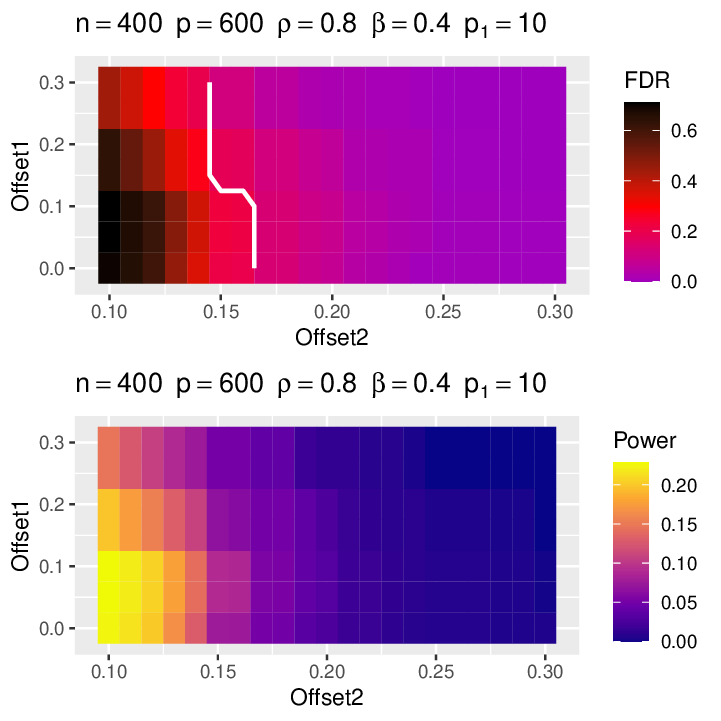}
  \caption{Heatmap plot of FDR and power under various choices of $\epsilon_1$ and $\epsilon_2$ when $n=400$, $p=600$, $\rho=0.8$ and $p_1=10$. Signal magnitude is $0.4$.}
\end{figure} 

\begin{figure}[htb]
\centering
\includegraphics[scale = 1]{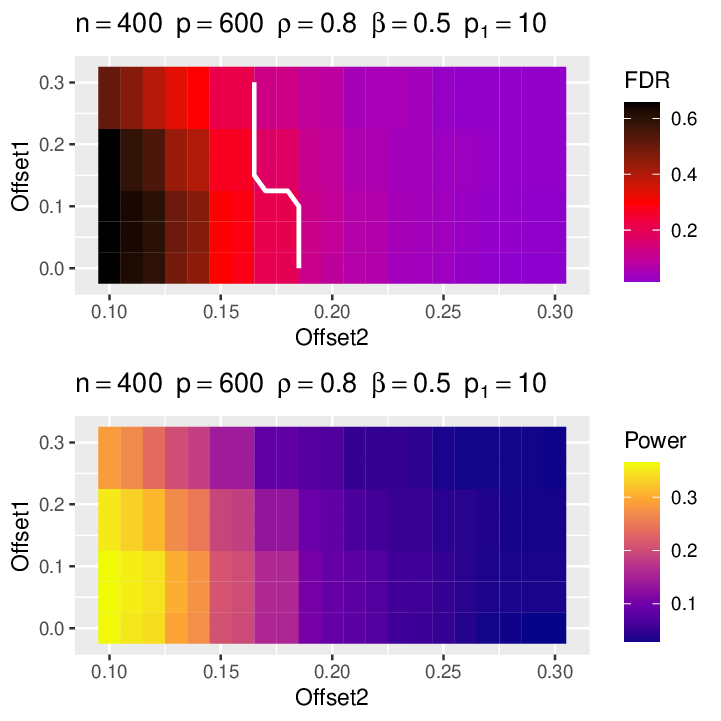}
  \caption{Heatmap plot of FDR and power under various choices of $\epsilon_1$ and $\epsilon_2$ when $n=400$, $p=600$, $\rho=0.8$ and $p_1=10$. Signal magnitude is $0.5$.}
\end{figure} 

\begin{figure}[htb]
\centering
\includegraphics[scale = 1]{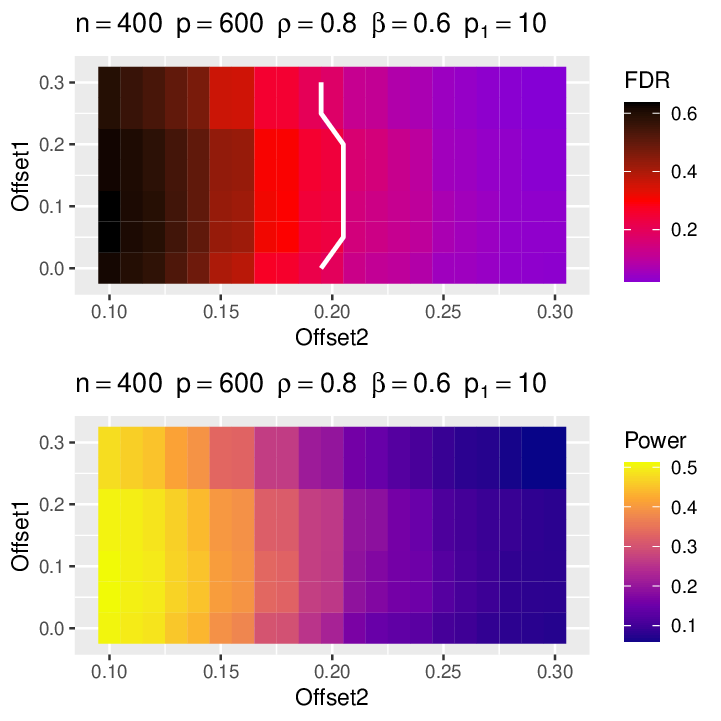}
  \caption{Heatmap plot of FDR and power under various choices of $\epsilon_1$ and $\epsilon_2$ when $n=400$, $p=600$, $\rho=0.8$ and $p_1=10$. Signal magnitude is $0.6$.}
\end{figure} 

\begin{figure}[htb]
\centering
\includegraphics[scale = 1]{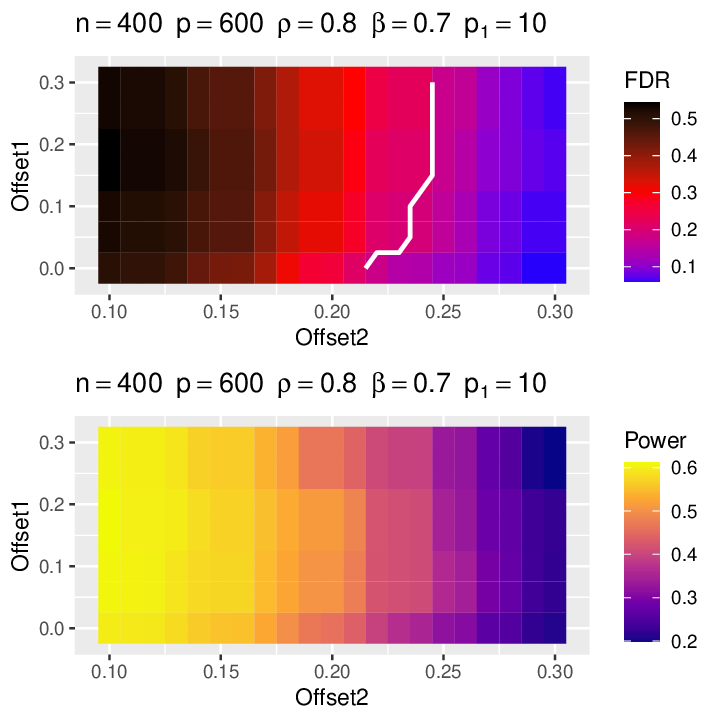}
  \caption{Heatmap plot of FDR and power under various choices of $\epsilon_1$ and $\epsilon_2$ when $n=400$, $p=600$, $\rho=0.8$ and $p_1=10$. Signal magnitude is $0.7$.}
\end{figure} 

\begin{figure}[htb]
\centering
\includegraphics[scale = 1]{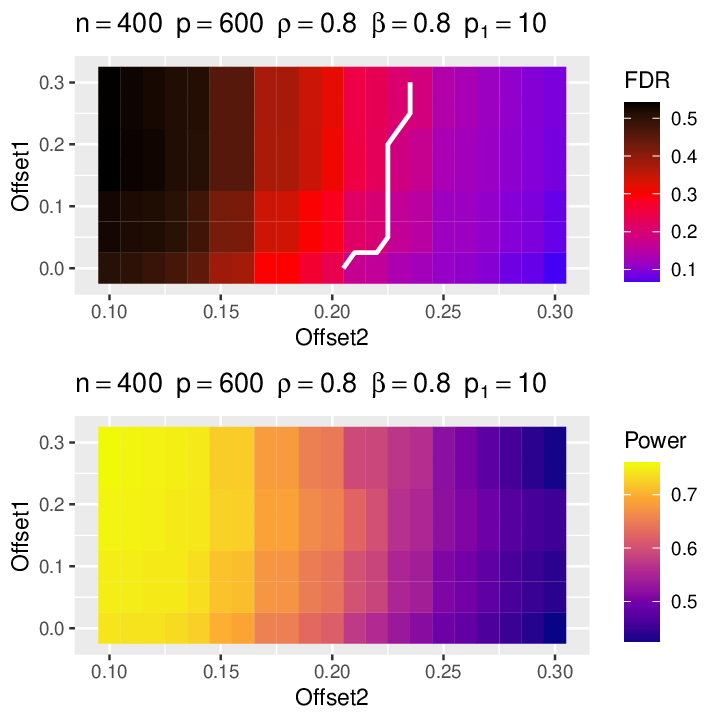}
  \caption{Heatmap plot of FDR and power under various choices of $\epsilon_1$ and $\epsilon_2$ when $n=400$, $p=600$, $\rho=0.8$ and $p_1=10$. Signal magnitude is $0.8$.}
\end{figure} 

\begin{figure}[htb]
\centering
\includegraphics[scale = 1]{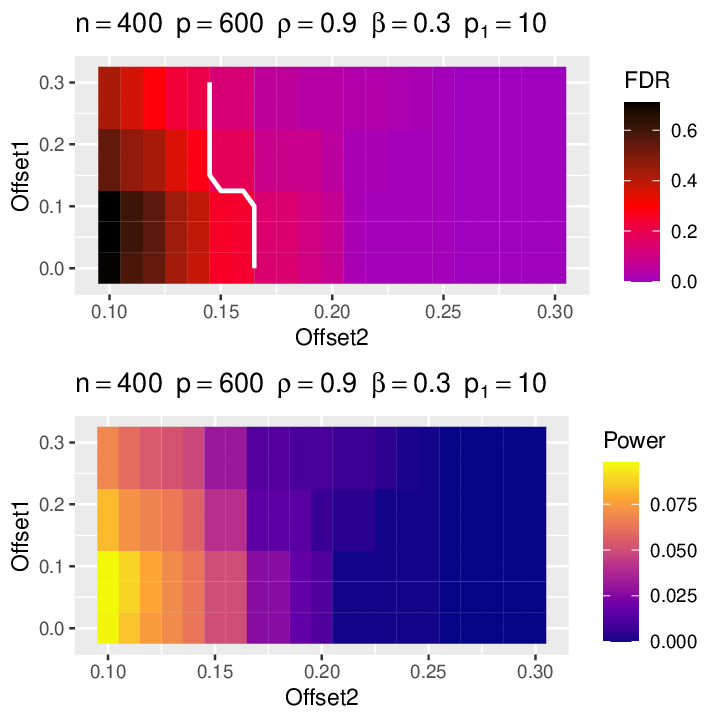}
  \caption{Heatmap plot of FDR and power under various choices of $\epsilon_1$ and $\epsilon_2$ when $n=400$, $p=600$, $\rho=0.9$ and $p_1=10$. Signal magnitude is $0.3$.}
\end{figure} 

\begin{figure}[htb]
\centering
\includegraphics[scale = 1]{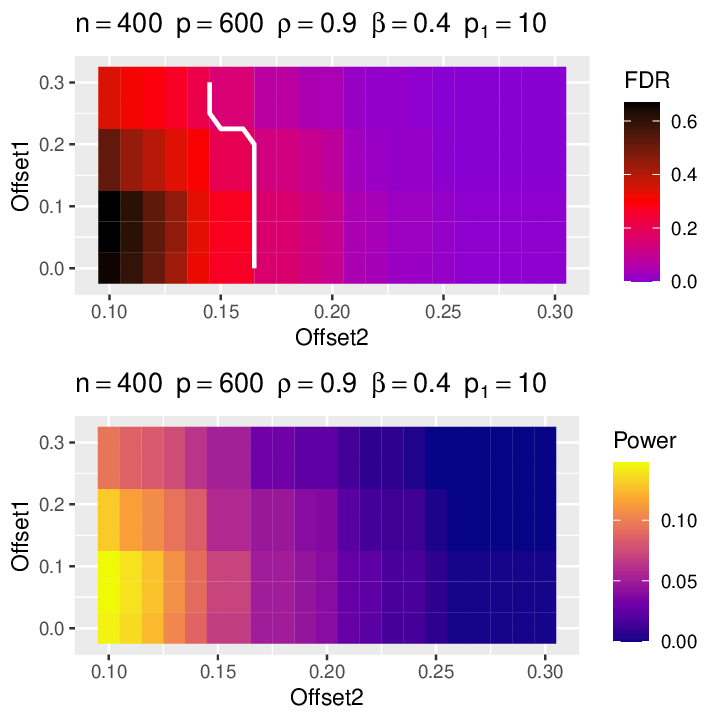}
  \caption{Heatmap plot of FDR and power under various choices of $\epsilon_1$ and $\epsilon_2$ when $n=400$, $p=600$, $\rho=0.9$ and $p_1=10$. Signal magnitude is $0.4$.}
\end{figure} 

\begin{figure}[htb]
\centering
\includegraphics[scale = 1]{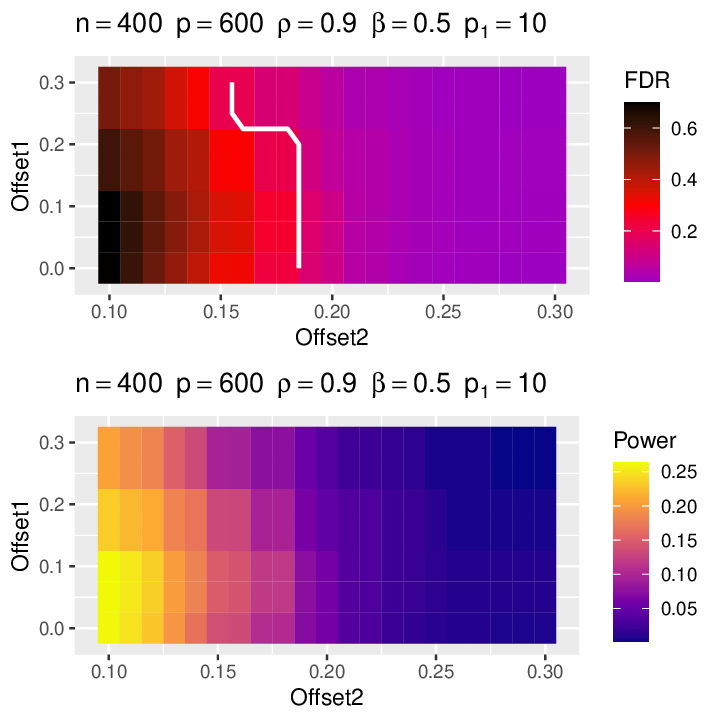}
  \caption{Heatmap plot of FDR and power under various choices of $\epsilon_1$ and $\epsilon_2$ when $n=400$, $p=600$, $\rho=0.9$ and $p_1=10$. Signal magnitude is $0.5$.}
\end{figure} 

\begin{figure}[htb]
\centering
\includegraphics[scale = 1]{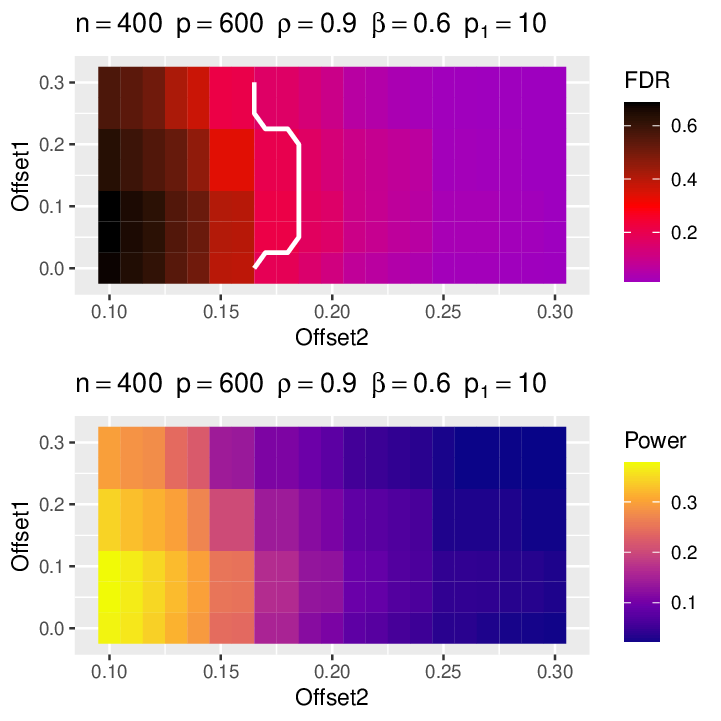}
  \caption{Heatmap plot of FDR and power under various choices of $\epsilon_1$ and $\epsilon_2$ when $n=400$, $p=600$, $\rho=0.9$ and $p_1=10$. Signal magnitude is $0.6$.}
\end{figure} 

\begin{figure}[htb]
\centering
\includegraphics[scale = 1]{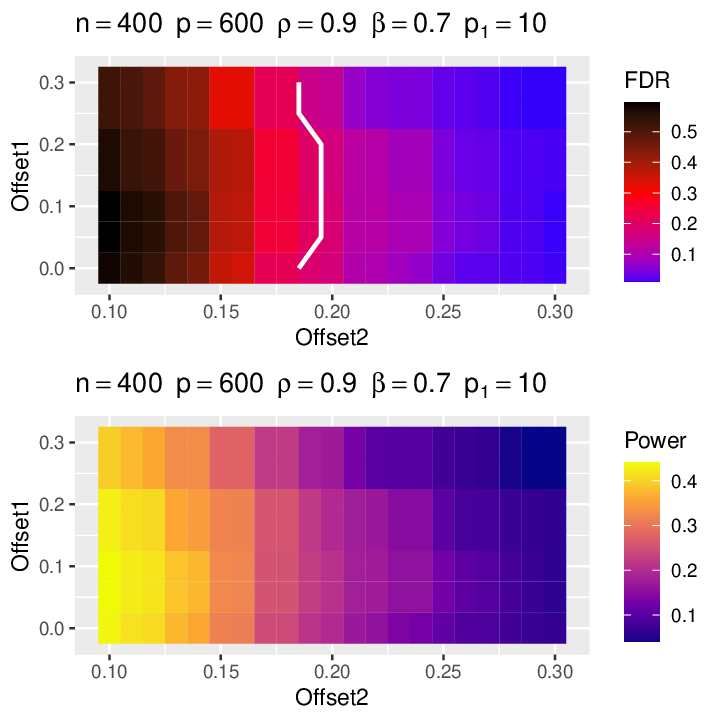}
  \caption{Heatmap plot of FDR and power under various choices of $\epsilon_1$ and $\epsilon_2$ when $n=400$, $p=600$, $\rho=0.9$ and $p_1=10$. Signal magnitude is $0.7$.}
\end{figure}

\begin{figure}[htb]
\centering
\includegraphics[scale = 1]{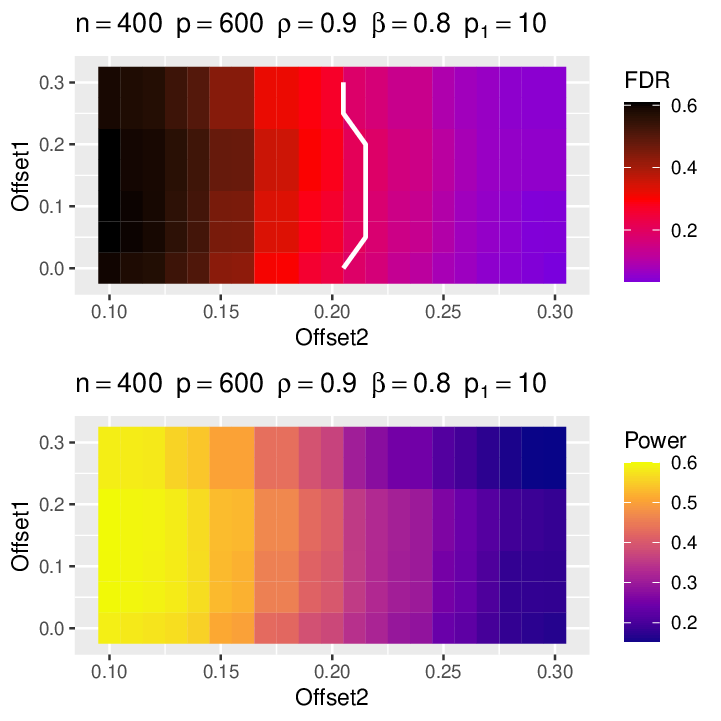}
  \caption{Heatmap plot of FDR and power under various choices of $\epsilon_1$ and $\epsilon_2$ when $n=400$, $p=600$, $\rho=0.9$ and $p_1=10$. Signal magnitude is $0.8$.}
\end{figure} 

\begin{figure}[htb]
\centering
\includegraphics[scale = 1]{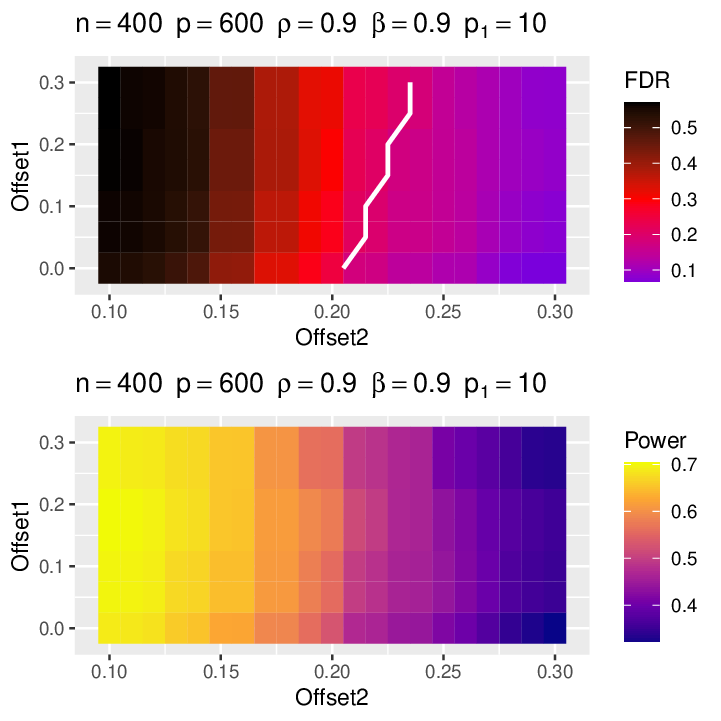}
  \caption{Heatmap plot of FDR and power under various choices of $\epsilon_1$ and $\epsilon_2$ when $n=400$, $p=600$, $\rho=0.9$ and $p_1=10$. Signal magnitude is $0.9$.}
\end{figure}

\begin{figure}[htb]
\centering
\includegraphics[scale = 1]{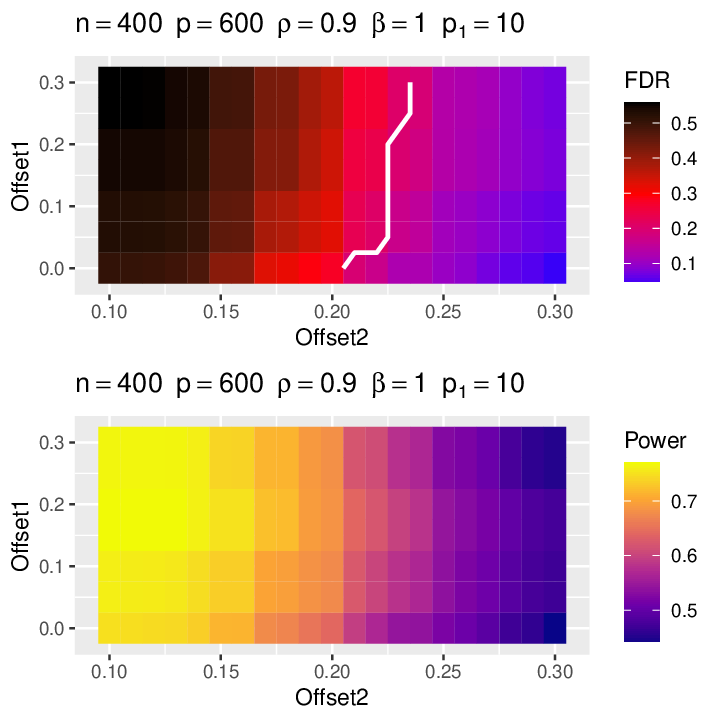}
  \caption{Heatmap plot of FDR and power under various choices of $\epsilon_1$ and $\epsilon_2$ when $n=400$, $p=600$, $\rho=0.9$ and $p_1=10$. Signal magnitude is $1$.}
\end{figure} 

\begin{figure}[htb]
\centering
\includegraphics[scale = 1]{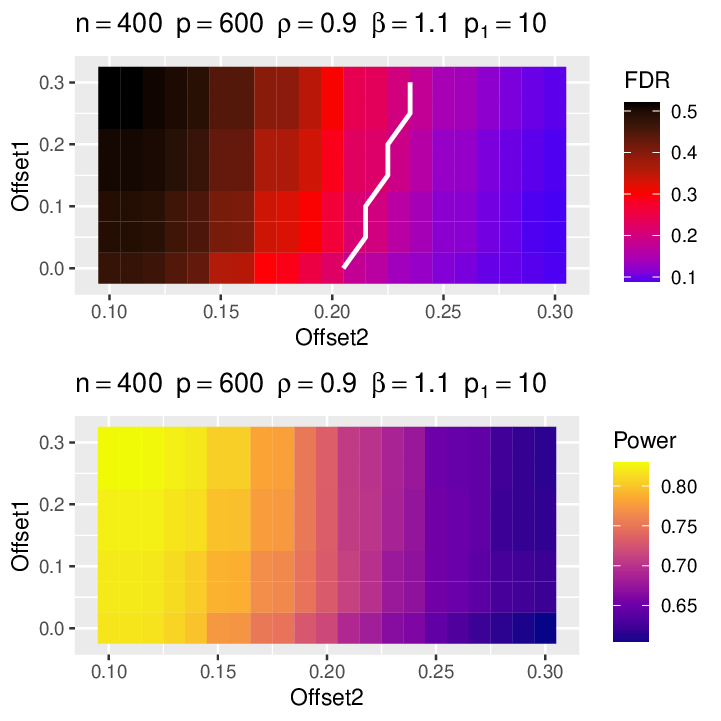}
  \caption{Heatmap plot of FDR and power under various choices of $\epsilon_1$ and $\epsilon_2$ when $n=400$, $p=600$, $\rho=0.9$ and $p_1=10$. Signal magnitude is $1.1$.}
\end{figure} 

\begin{figure}[htb]
\centering
\includegraphics[scale = 1]{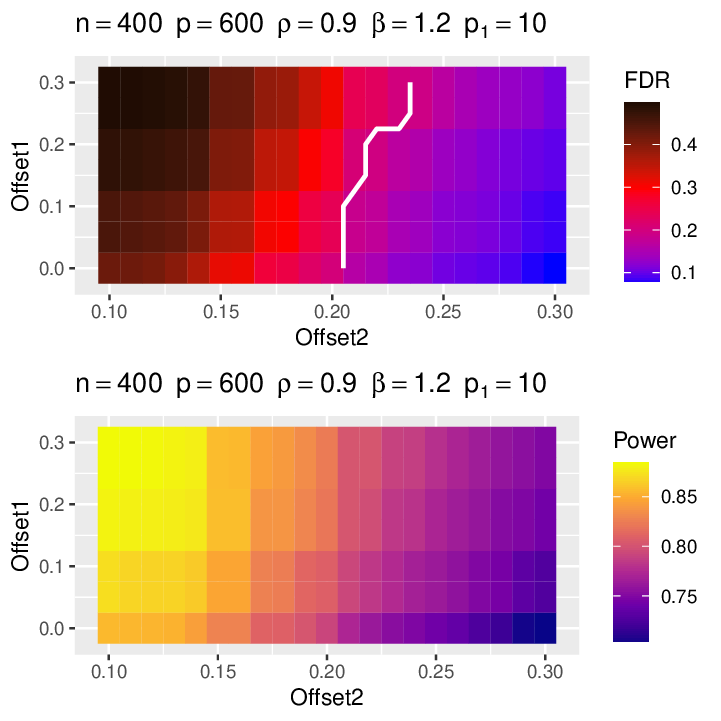}
  \caption{Heatmap plot of FDR and power under various choices of $\epsilon_1$ and $\epsilon_2$ when $n=400$, $p=600$, $\rho=0.9$ and $p_1=10$. Signal magnitude is $1.2$.}
\end{figure} 

\begin{figure}[htb]
\centering
\includegraphics[scale = 1]{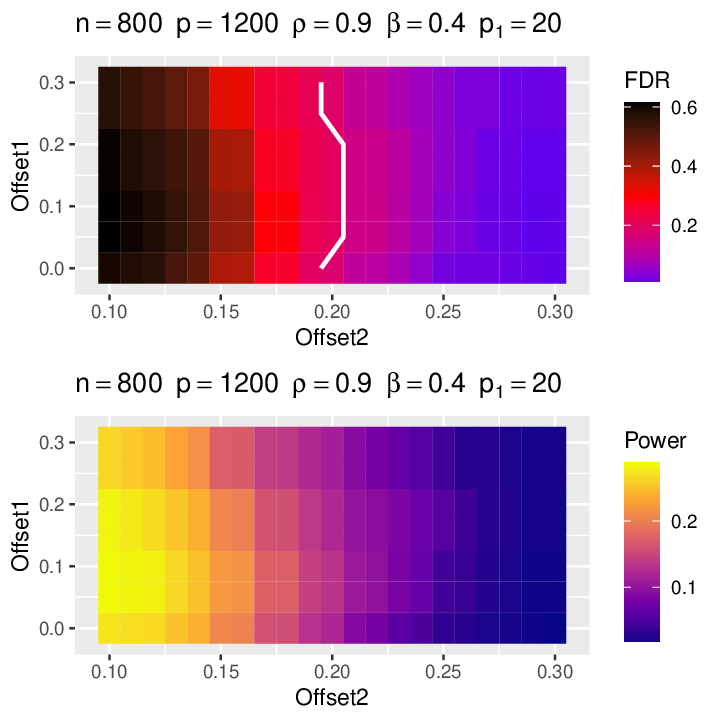}
  \caption{Heatmap plot of FDR and power under various choices of $\epsilon_1$ and $\epsilon_2$ when $n=800$, $p=1200$, $\rho=0.9$ and $p_1=20$. Signal magnitude is $0.4$.}
\end{figure} 

\begin{figure}[htb]
\centering
\includegraphics[scale = 1]{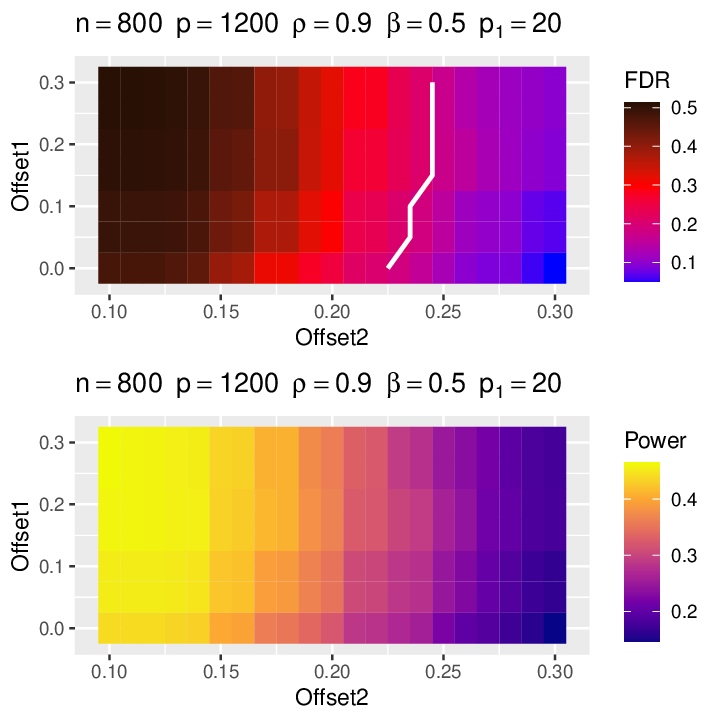}
  \caption{Heatmap plot of FDR and power under various choices of $\epsilon_1$ and $\epsilon_2$ when $n=800$, $p=1200$, $\rho=0.9$ and $p_1=20$. Signal magnitude is $0.5$.}
\end{figure} 

\begin{figure}[htb]
\centering
\includegraphics[scale = 1]{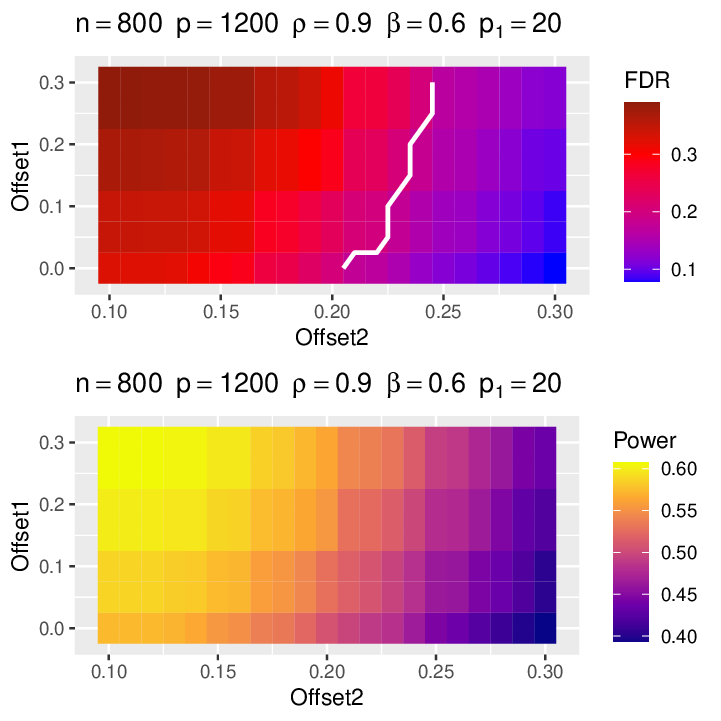}
  \caption{Heatmap plot of FDR and power under various choices of $\epsilon_1$ and $\epsilon_2$ when $n=800$, $p=1200$, $\rho=0.9$ and $p_1=20$. Signal magnitude is $0.6$.}
\end{figure} 

\begin{figure}[htb]
\centering
\includegraphics[scale = 1]{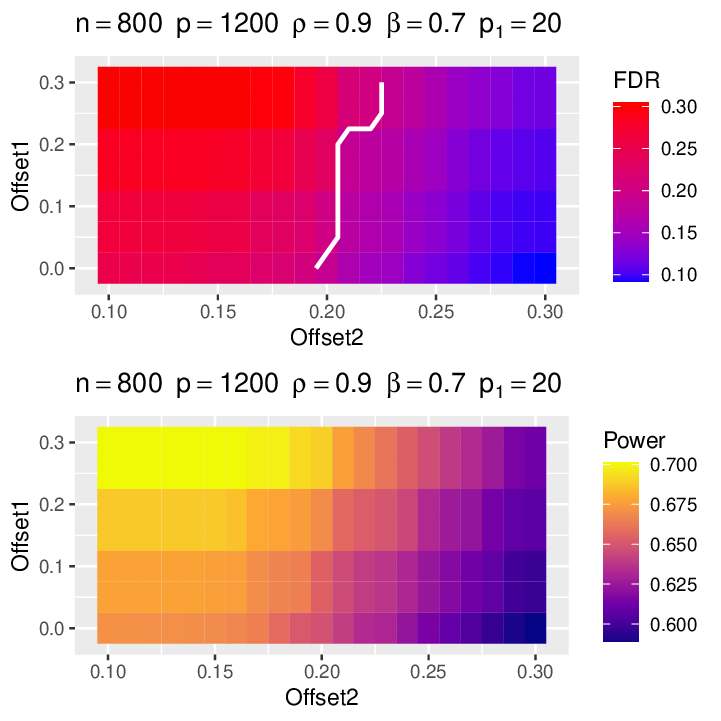}
  \caption{Heatmap plot of FDR and power under various choices of $\epsilon_1$ and $\epsilon_2$ when $n=800$, $p=1200$, $\rho=0.9$ and $p_1=20$. Signal magnitude is $0.7$.}
\end{figure} 

\begin{figure}[htb]
\centering
\includegraphics[scale = 1]{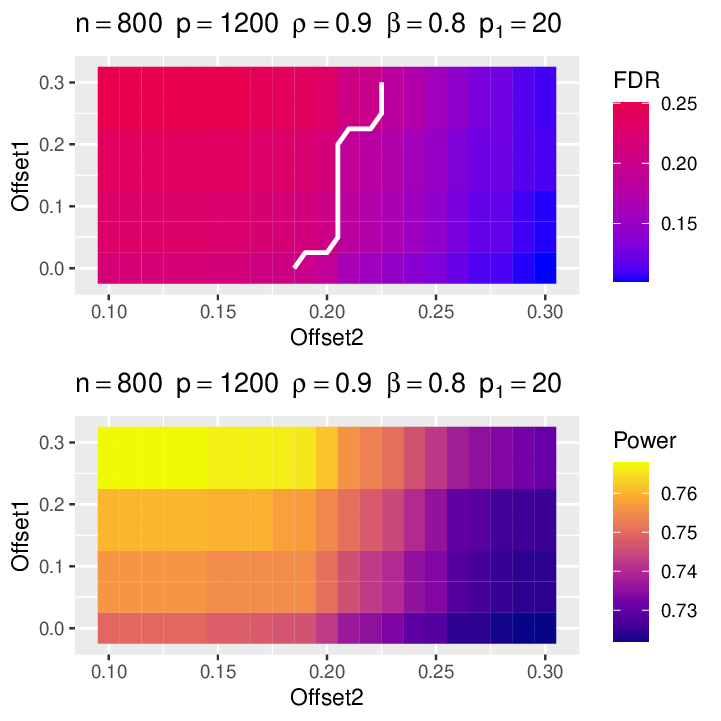}
  \caption{Heatmap plot of FDR and power under various choices of $\epsilon_1$ and $\epsilon_2$ when $n=800$, $p=1200$, $\rho=0.9$ and $p_1=20$. Signal magnitude is $0.8$.}
\end{figure}

\subsubsection{Heatmap plots for multilayer FDR control}
Here we report the maximum between individual-level FDR and group-level FDR, as well as the average between individual-level power and group-level power.

\begin{figure}[htb]
\centering
\includegraphics[scale = 1]{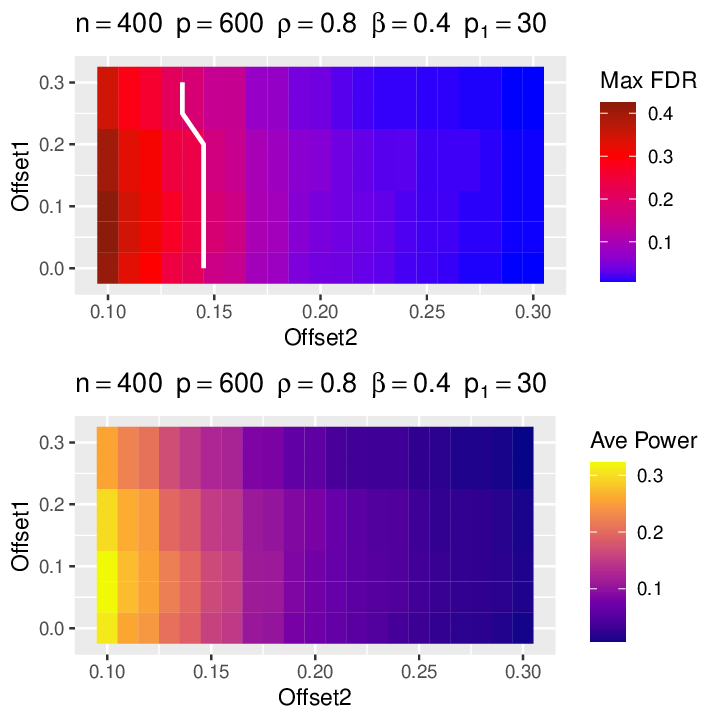}
  \caption{Heatmap plot of maximum FDR and average power under various choices of $\epsilon_1$ and $\epsilon_2$ when $n=400$, $p=600$, $\rho=0.8$ and $p_1=30$. Signal magnitude is $0.4$.}
\end{figure} 

\begin{figure}[htb]
\centering
\includegraphics[scale = 1]{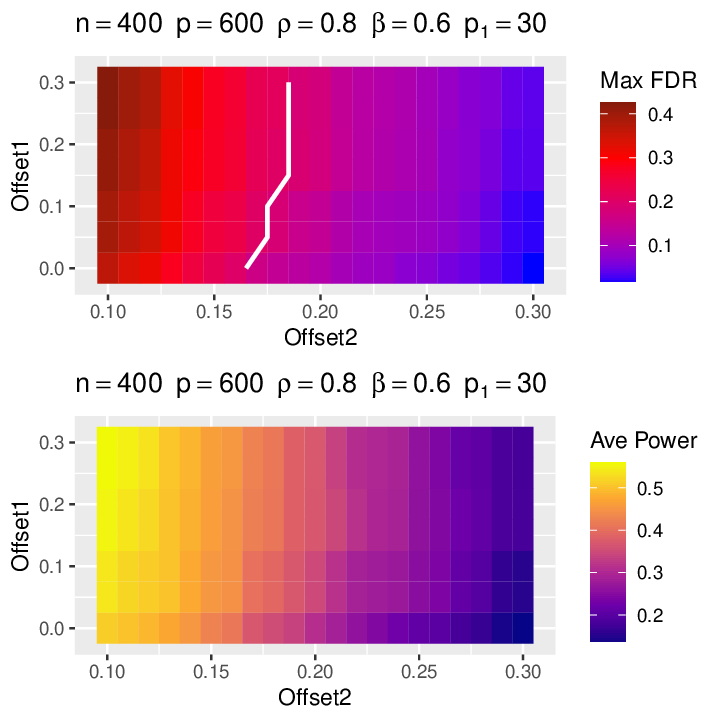}
  \caption{Heatmap plot of maximum FDR and average power under various choices of $\epsilon_1$ and $\epsilon_2$ when $n=400$, $p=600$, $\rho=0.8$ and $p_1=30$. Signal magnitude is $0.6$.}
\end{figure} 

\begin{figure}[htb]
\centering
\includegraphics[scale = 1]{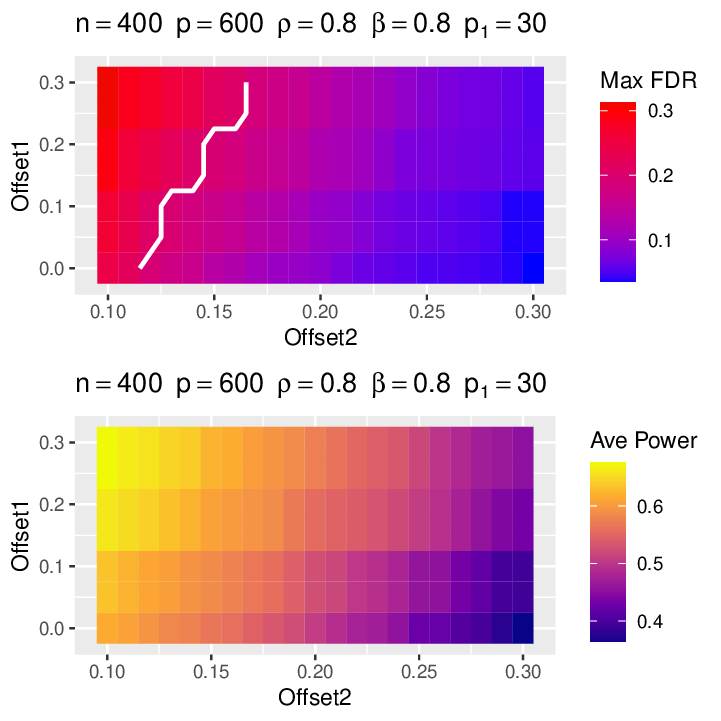}
  \caption{Heatmap plot of maximum FDR and average power under various choices of $\epsilon_1$ and $\epsilon_2$ when $n=400$, $p=600$, $\rho=0.8$ and $p_1=30$. Signal magnitude is $0.8$.}
\end{figure} 

\begin{figure}[htb]
\centering
\includegraphics[scale = 1]{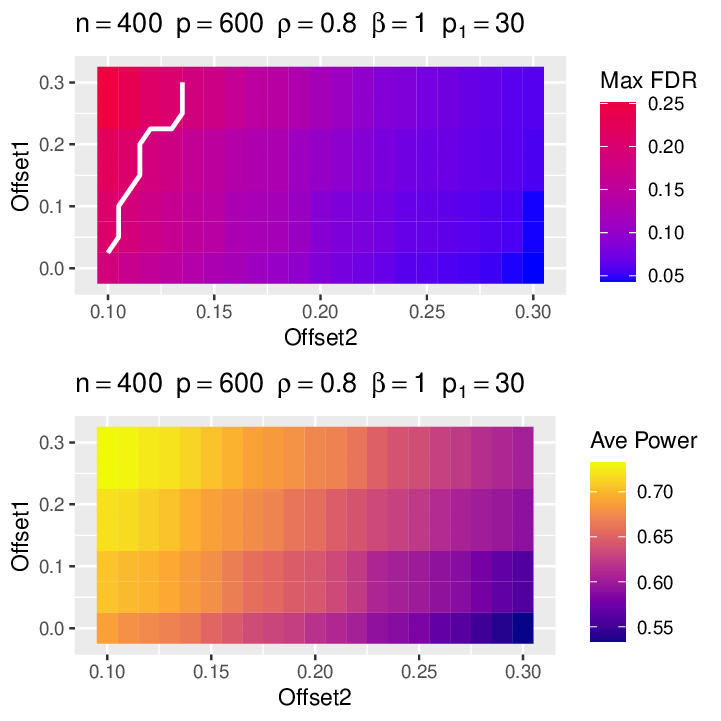}
  \caption{Heatmap plot of maximum FDR and average power under various choices of $\epsilon_1$ and $\epsilon_2$ when $n=400$, $p=600$, $\rho=0.8$ and $p_1=30$. Signal magnitude is $1$.}
\end{figure} 

\begin{figure}[htb]
\centering
\includegraphics[scale = 1]{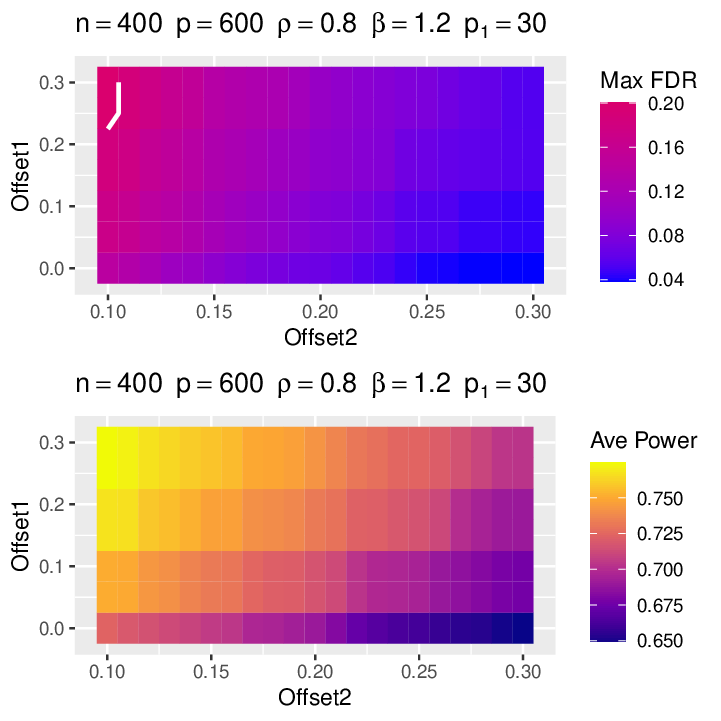}
  \caption{Heatmap plot of maximum FDR and average power under various choices of $\epsilon_1$ and $\epsilon_2$ when $n=400$, $p=600$, $\rho=0.8$ and $p_1=30$. Signal magnitude is $1.2$.}
\end{figure}

\begin{figure}[htb]
\centering
\includegraphics[scale = 1]{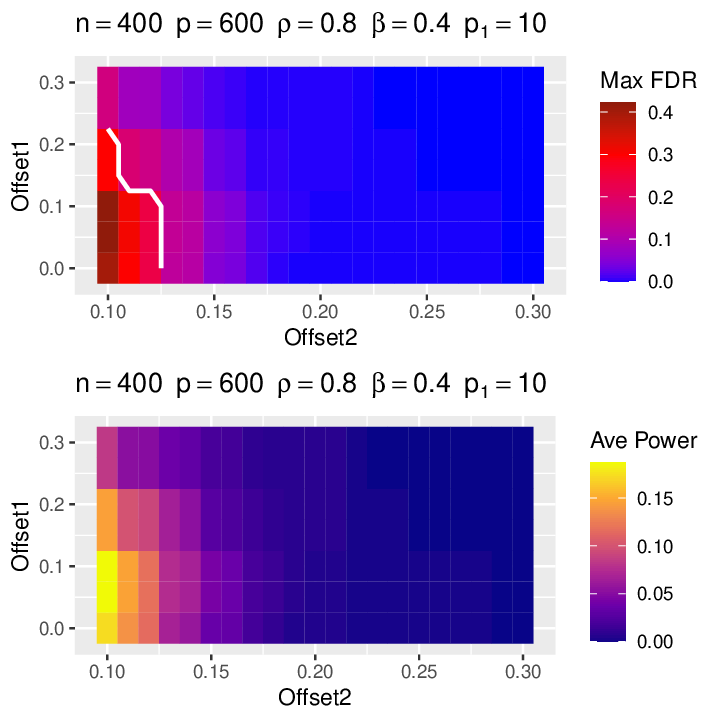}
  \caption{Heatmap plot of maximum FDR and average power under various choices of $\epsilon_1$ and $\epsilon_2$ when $n=400$, $p=600$, $\rho=0.8$ and $p_1=10$. Signal magnitude is $0.4$.}
\end{figure} 

\begin{figure}[htb]
\centering
\includegraphics[scale = 1]{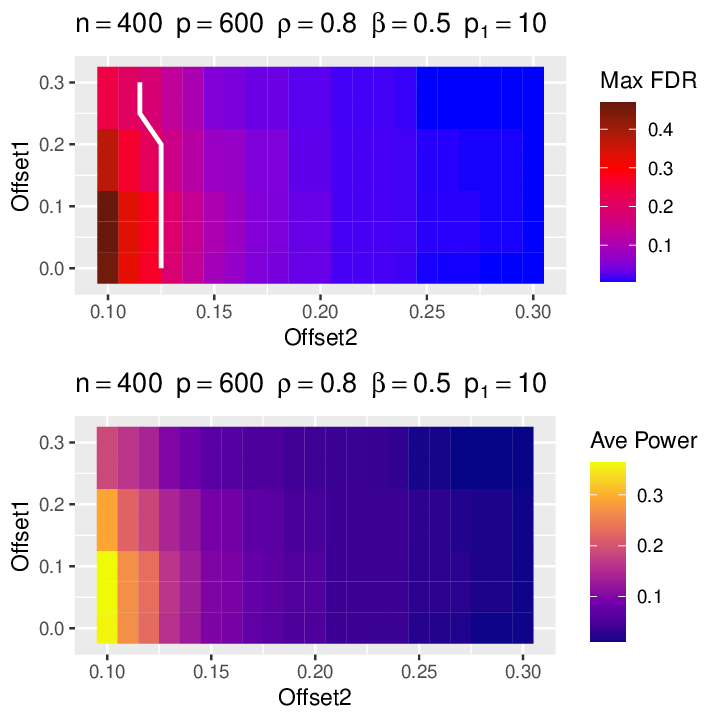}
  \caption{Heatmap plot of maximum FDR and average power under various choices of $\epsilon_1$ and $\epsilon_2$ when $n=400$, $p=600$, $\rho=0.8$ and $p_1=10$. Signal magnitude is $0.5$.}
\end{figure} 

\begin{figure}[htb]
\centering
\includegraphics[scale = 1]{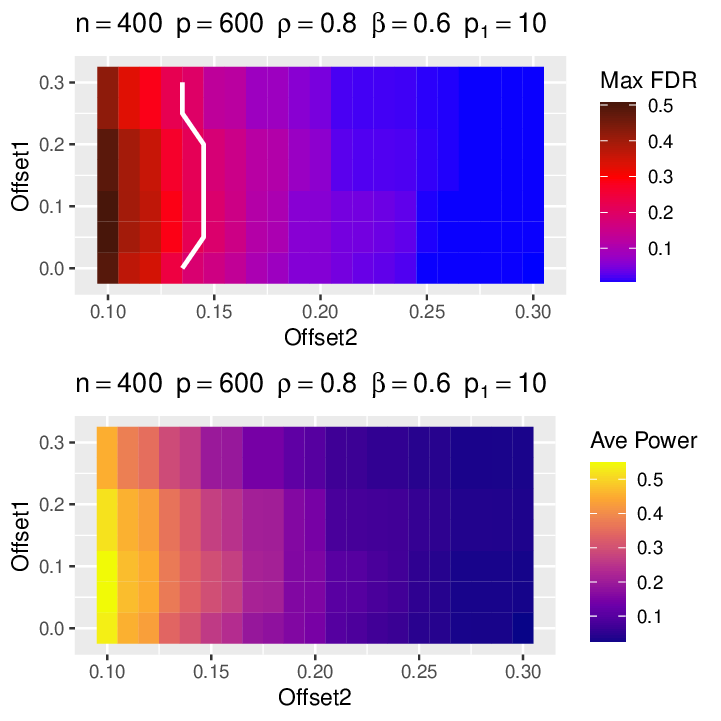}
  \caption{Heatmap plot of maximum FDR and average power under various choices of $\epsilon_1$ and $\epsilon_2$ when $n=400$, $p=600$, $\rho=0.8$ and $p_1=10$. Signal magnitude is $0.6$.}
\end{figure} 

\begin{figure}[htb]
\centering
\includegraphics[scale = 1]{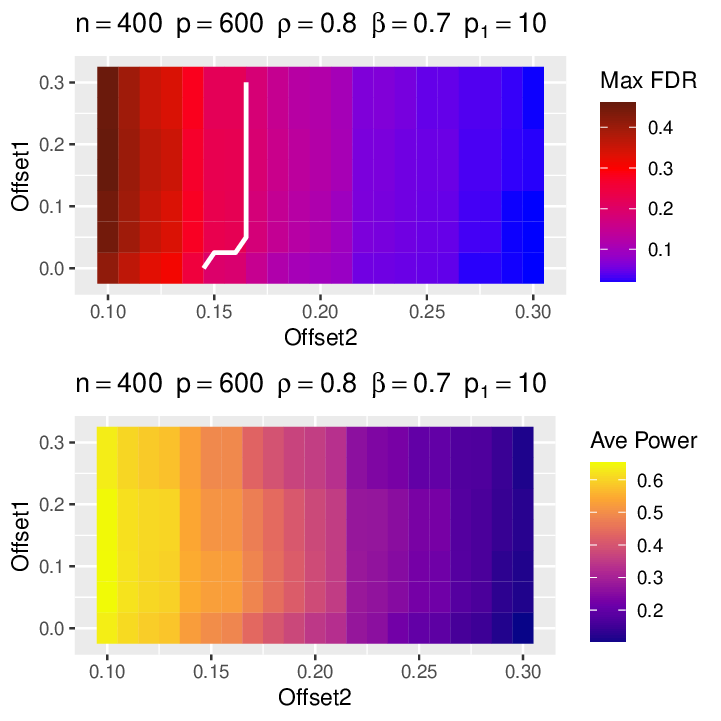}
  \caption{Heatmap plot of maximum FDR and average power under various choices of $\epsilon_1$ and $\epsilon_2$ when $n=400$, $p=600$, $\rho=0.8$ and $p_1=10$. Signal magnitude is $0.7$.}
\end{figure} 

\begin{figure}[htb]
\centering
\includegraphics[scale = 1]{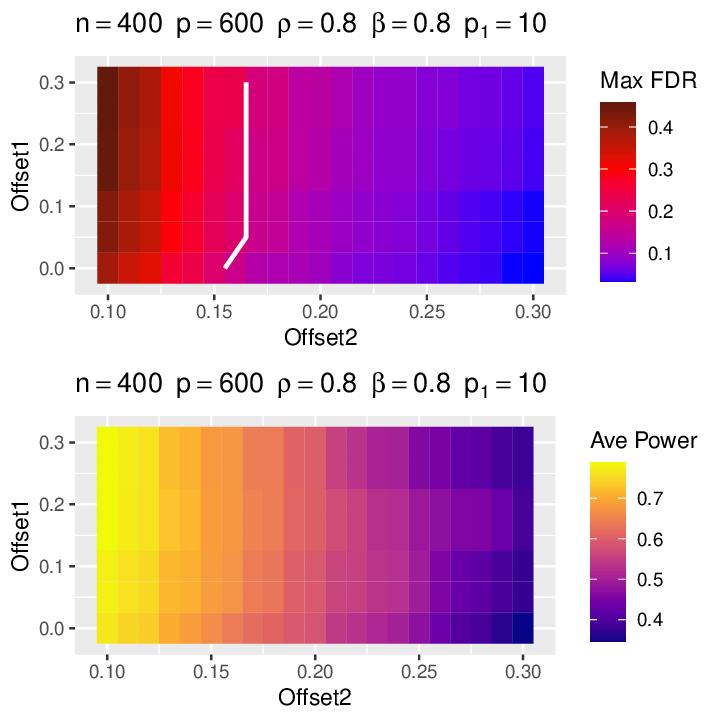}
  \caption{Heatmap plot of maximum FDR and average power under various choices of $\epsilon_1$ and $\epsilon_2$ when $n=400$, $p=600$, $\rho=0.8$ and $p_1=10$. Signal magnitude is $0.8$.}
\end{figure} 

\begin{figure}[htb]
\centering
\includegraphics[scale = 1]{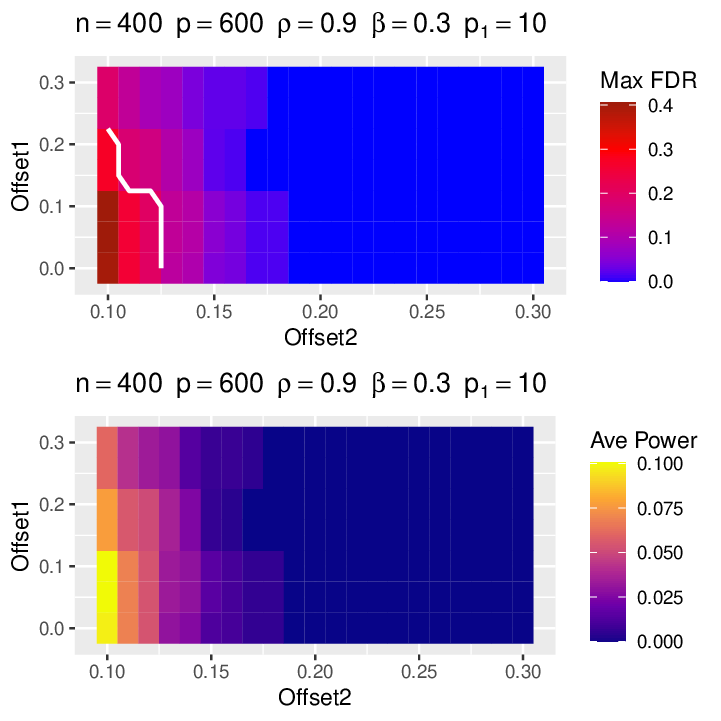}
  \caption{Heatmap plot of maximum FDR and average power under various choices of $\epsilon_1$ and $\epsilon_2$ when $n=400$, $p=600$, $\rho=0.9$ and $p_1=10$. Signal magnitude is $0.3$.}
\end{figure} 

\begin{figure}[htb]
\centering
\includegraphics[scale = 1]{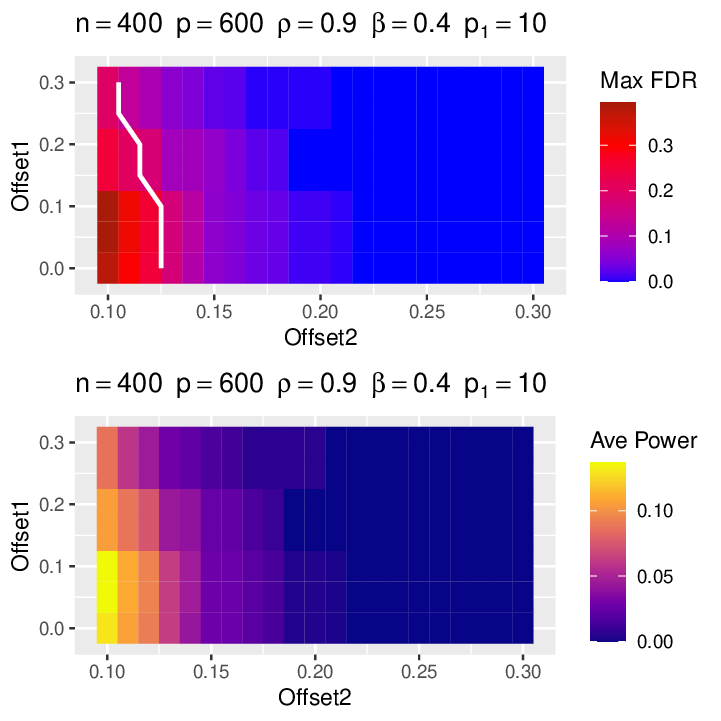}
  \caption{Heatmap plot of maximum FDR and average power under various choices of $\epsilon_1$ and $\epsilon_2$ when $n=400$, $p=600$, $\rho=0.9$ and $p_1=10$. Signal magnitude is $0.4$.}
\end{figure}

\begin{figure}[htb]
\centering
\includegraphics[scale = 1]{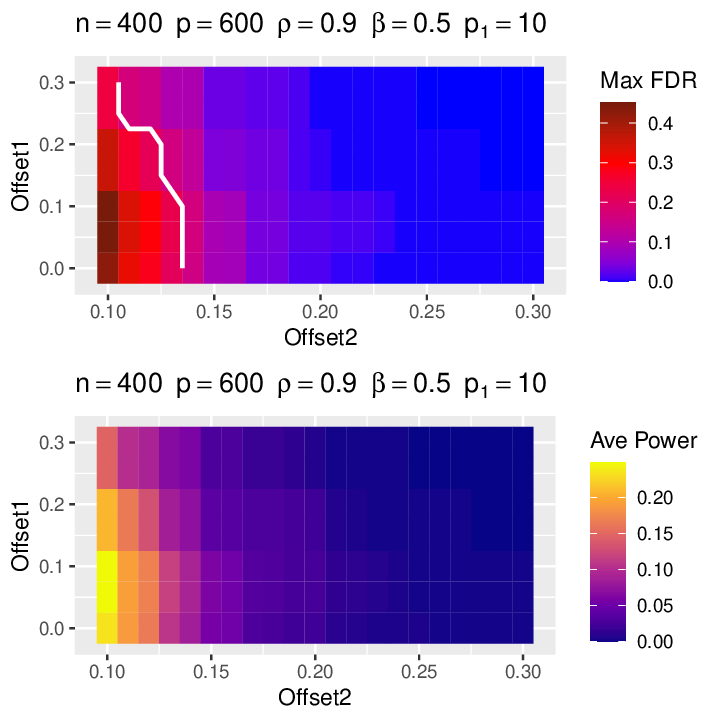}
  \caption{Heatmap plot of maximum FDR and average power under various choices of $\epsilon_1$ and $\epsilon_2$ when $n=400$, $p=600$, $\rho=0.9$ and $p_1=10$. Signal magnitude is $0.5$.}
\end{figure} 

\begin{figure}[htb]
\centering
\includegraphics[scale = 1]{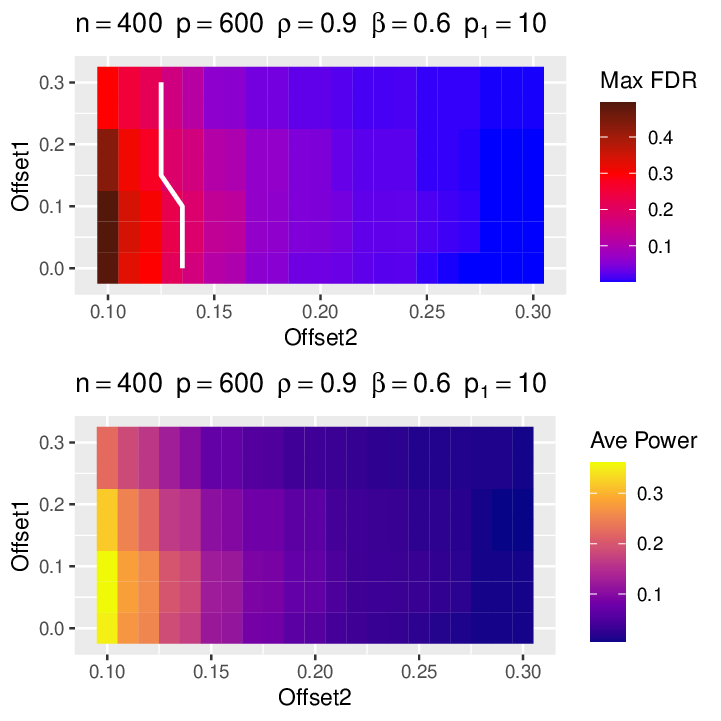}
  \caption{Heatmap plot of maximum FDR and average power under various choices of $\epsilon_1$ and $\epsilon_2$ when $n=400$, $p=600$, $\rho=0.9$ and $p_1=10$. Signal magnitude is $0.6$.}
\end{figure} 

\begin{figure}[htb]
\centering
\includegraphics[scale = 1]{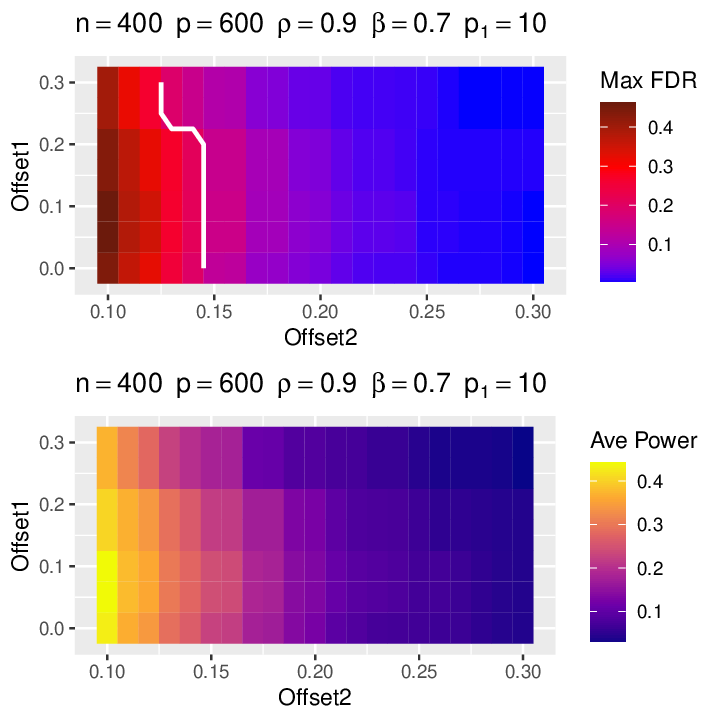}
  \caption{Heatmap plot of maximum FDR and average power under various choices of $\epsilon_1$ and $\epsilon_2$ when $n=400$, $p=600$, $\rho=0.9$ and $p_1=10$. Signal magnitude is $0.7$.}
\end{figure} 

\begin{figure}[htb]
\centering
\includegraphics[scale = 1]{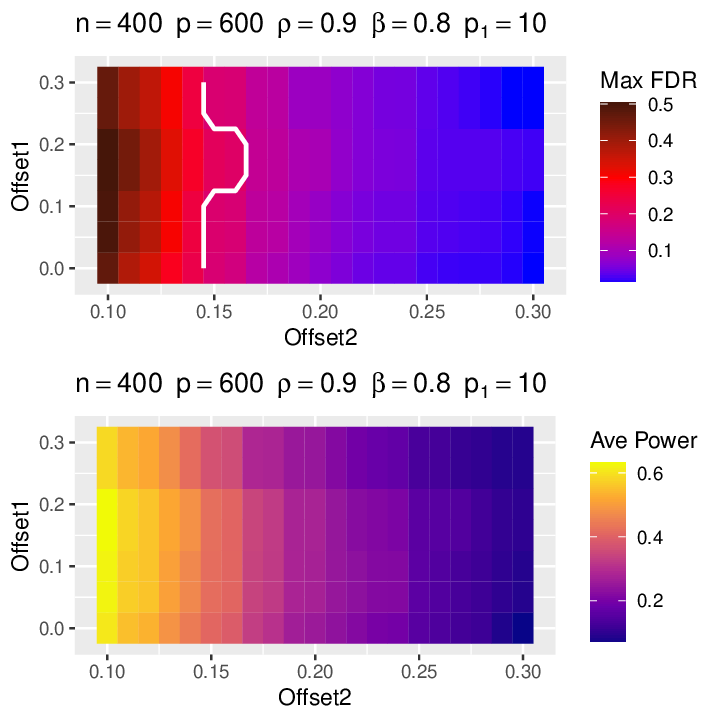}
  \caption{Heatmap plot of maximum FDR and average power under various choices of $\epsilon_1$ and $\epsilon_2$ when $n=400$, $p=600$, $\rho=0.9$ and $p_1=10$. Signal magnitude is $0.8$.}
\end{figure} 

\begin{figure}[htb]
\centering
\includegraphics[scale = 1]{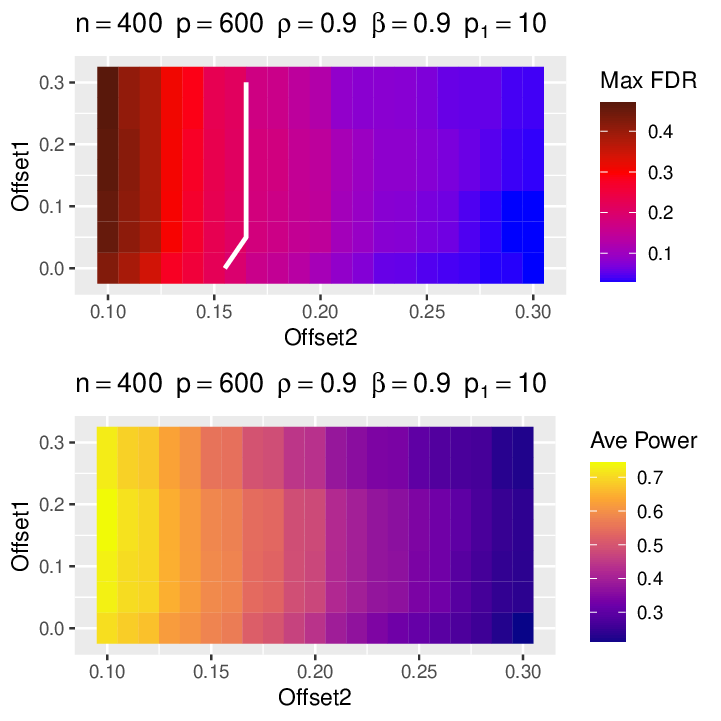}
  \caption{Heatmap plot of maximum FDR and average power under various choices of $\epsilon_1$ and $\epsilon_2$ when $n=400$, $p=600$, $\rho=0.9$ and $p_1=10$. Signal magnitude is $0.9$.}
\end{figure} 

\begin{figure}[htb]
\centering
\includegraphics[scale = 1]{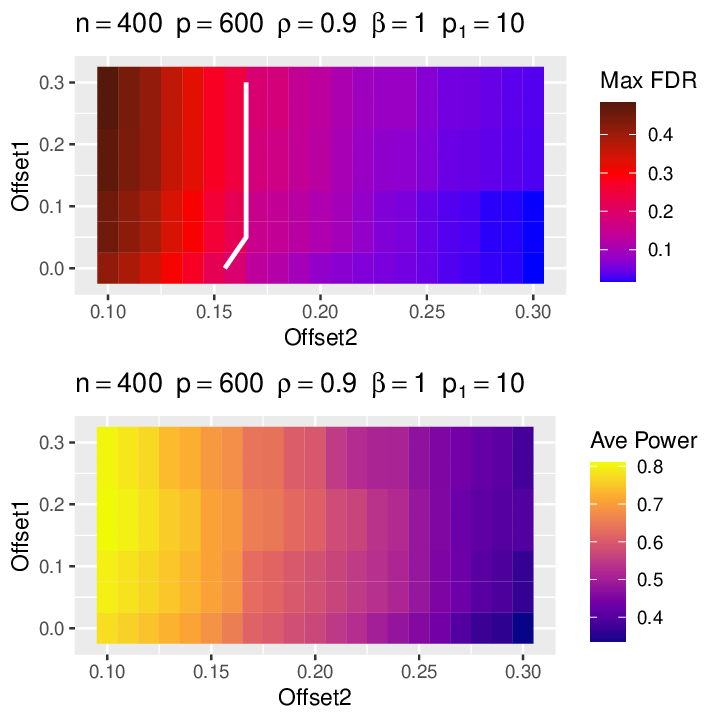}
  \caption{Heatmap plot of maximum FDR and average power under various choices of $\epsilon_1$ and $\epsilon_2$ when $n=400$, $p=600$, $\rho=0.9$ and $p_1=10$. Signal magnitude is $1$.}
\end{figure} 

\begin{figure}[htb]
\centering
\includegraphics[scale = 1]{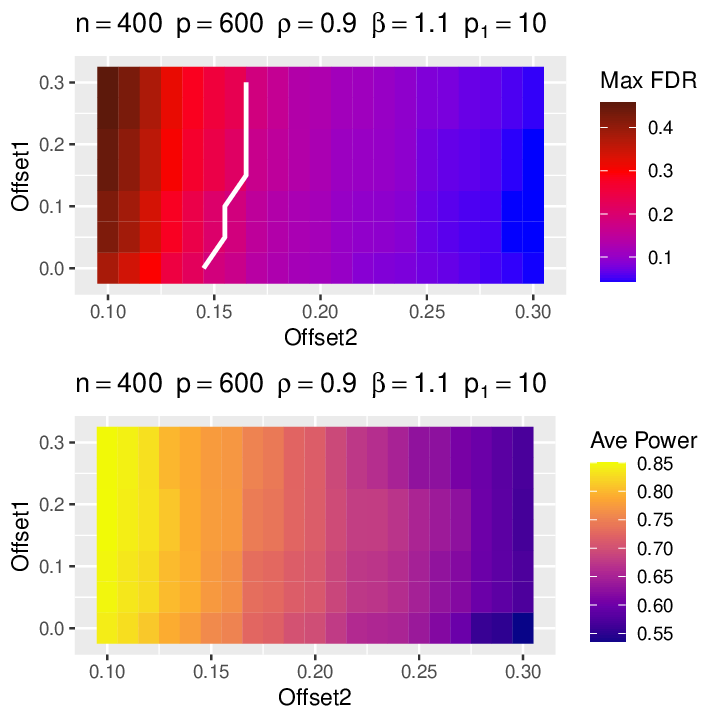}
  \caption{Heatmap plot of maximum FDR and average power under various choices of $\epsilon_1$ and $\epsilon_2$ when $n=400$, $p=600$, $\rho=0.9$ and $p_1=10$. Signal magnitude is $1.1$.}
\end{figure} 

\begin{figure}[htb]
\centering
\includegraphics[scale = 1]{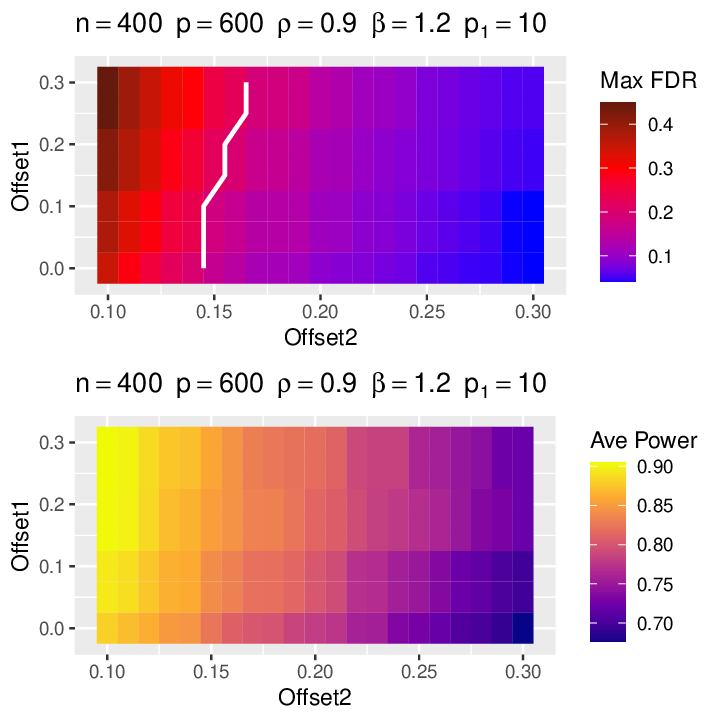}
  \caption{Heatmap plot of maximum FDR and average power under various choices of $\epsilon_1$ and $\epsilon_2$ when $n=400$, $p=600$, $\rho=0.9$ and $p_1=10$. Signal magnitude is $1.2$.}
\end{figure} 

\begin{figure}[htb]
\centering
\includegraphics[scale = 1]{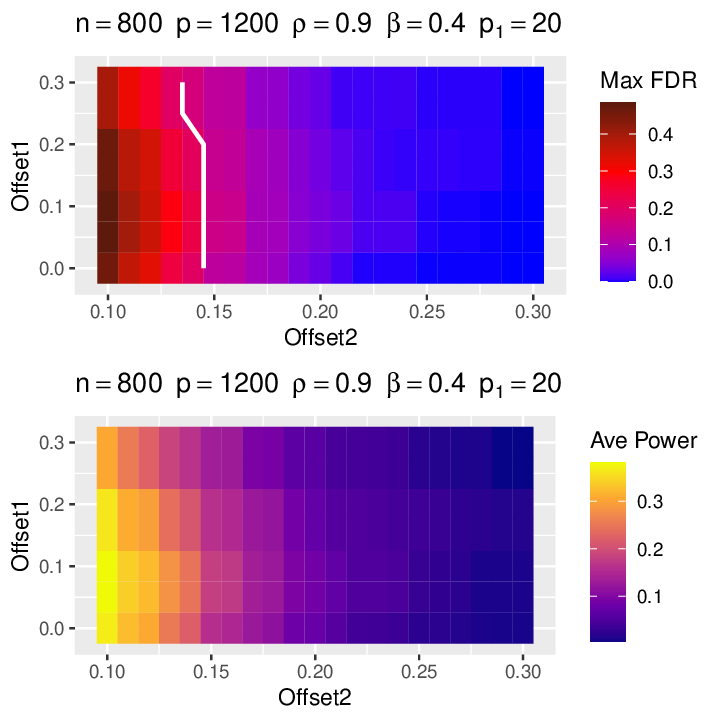}
  \caption{Heatmap plot of maximum FDR and average power under various choices of $\epsilon_1$ and $\epsilon_2$ when $n=800$, $p=1200$, $\rho=0.9$ and $p_1=20$. Signal magnitude is $0.4$.}
\end{figure} 

\begin{figure}[htb]
\centering
\includegraphics[scale = 1]{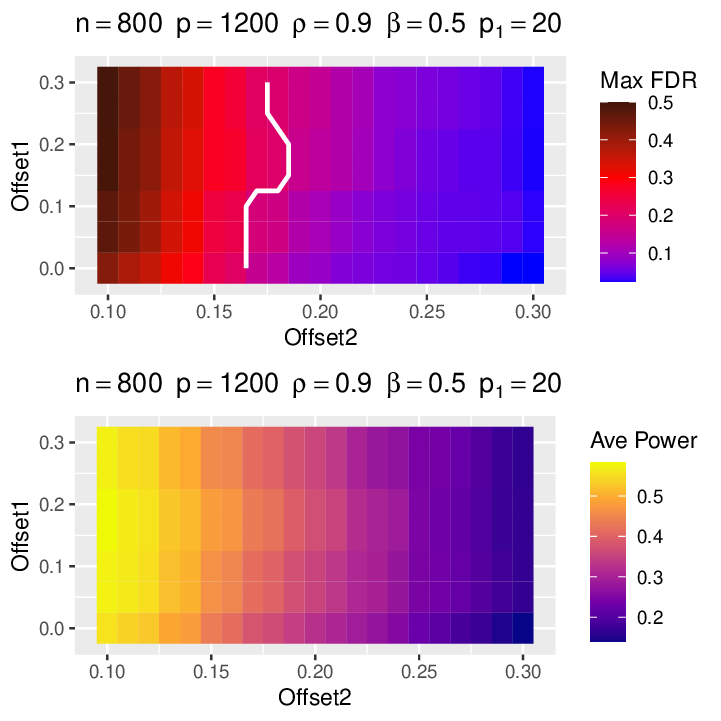}
  \caption{Heatmap plot of maximum FDR and average power under various choices of $\epsilon_1$ and $\epsilon_2$ when $n=800$, $p=1200$, $\rho=0.9$ and $p_1=20$. Signal magnitude is $0.5$.}
\end{figure} 

\begin{figure}[htb]
\centering
\includegraphics[scale = 1]{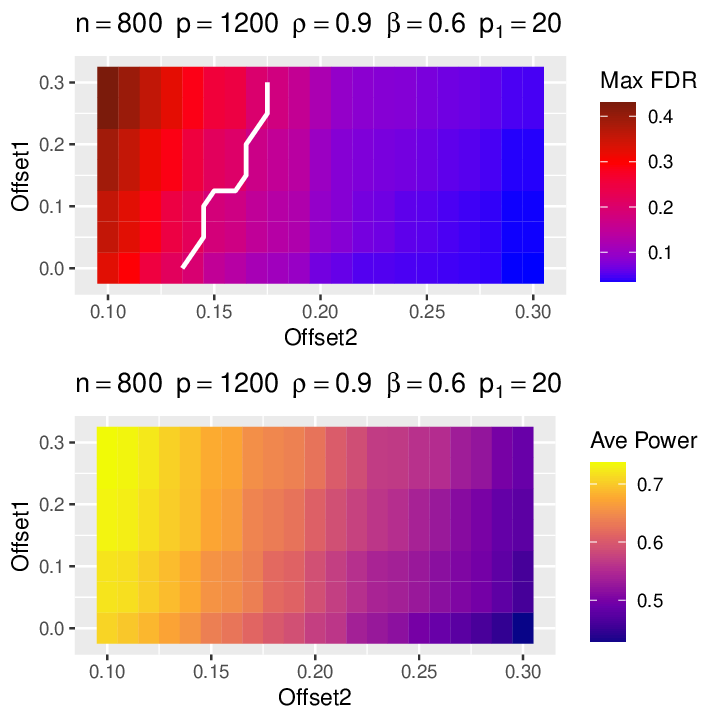}
  \caption{Heatmap plot of maximum FDR and average power under various choices of $\epsilon_1$ and $\epsilon_2$ when $n=800$, $p=1200$, $\rho=0.9$ and $p_1=20$. Signal magnitude is $0.6$.}
\end{figure} 

\begin{figure}[htb]
\centering
\includegraphics[scale = 1]{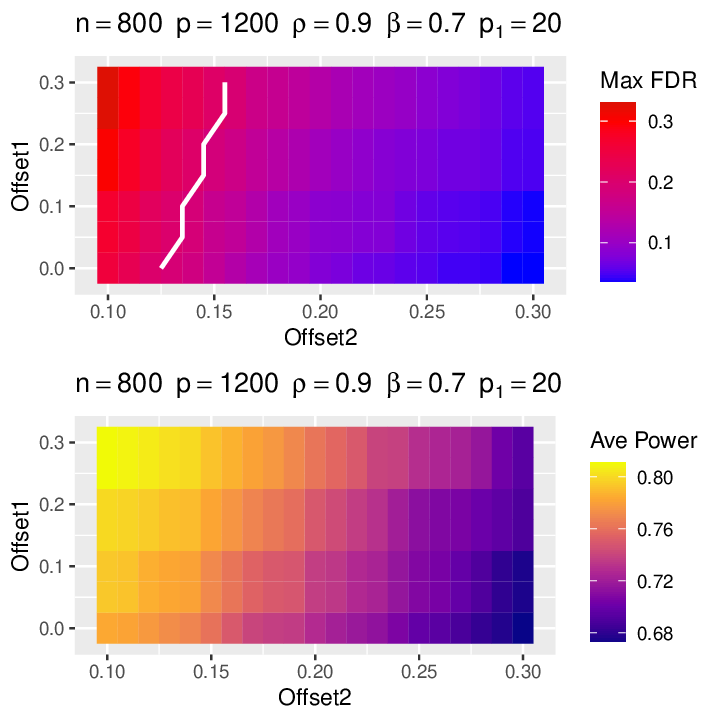}
  \caption{Heatmap plot of maximum FDR and average power under various choices of $\epsilon_1$ and $\epsilon_2$ when $n=800$, $p=1200$, $\rho=0.9$ and $p_1=20$. Signal magnitude is $0.7$.}
\end{figure} 

\begin{figure}[htb]
\centering
\includegraphics[scale = 1]{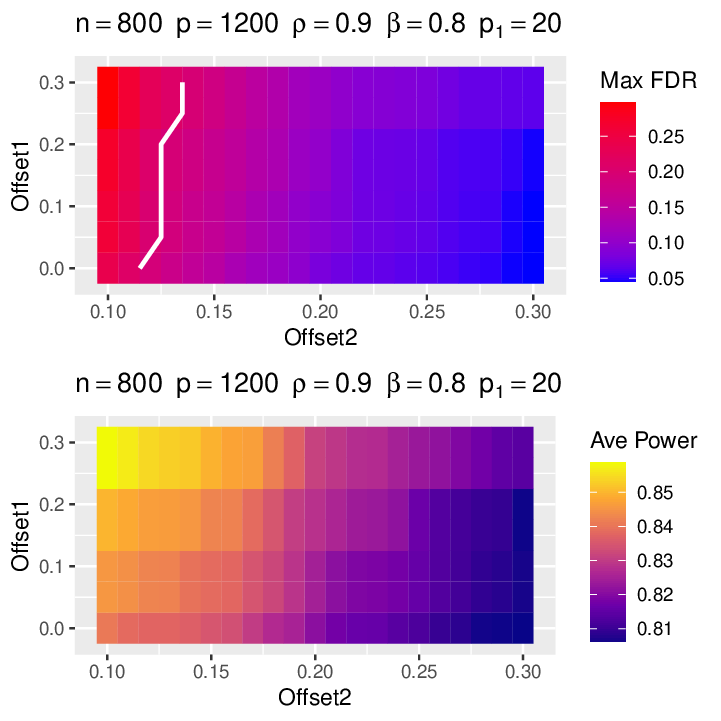}
  \caption{Heatmap plot of maximum FDR and average power under various choices of $\epsilon_1$ and $\epsilon_2$ when $n=800$, $p=1200$, $\rho=0.9$ and $p_1=20$. Signal magnitude is $0.8$.}
\end{figure} 

\section{Additional details on the ROSMAP dataset and quality control pipeline}
\label{sec.supp.rosmap}

This section provides comprehensive documentation of the Religious Orders Study and Memory and Aging Project (ROSMAP) cohort, the quality control (QC) and imputation pipeline, clinical phenotype construction, and biological background for the identified loci discussed in Section~\ref{section.application.rosmap} of the main article.

\subsection{Genetic data quality control and imputation}
The ROSMAP study is a longitudinal clinical-pathologic study of aging and Alzheimer's disease \citep{bennett2018religious}. The initial genetic dataset comprised 1,708 participants and 750,173 single nucleotide polymorphisms (SNPs). 

Quality control was executed using PLINK \citep{purcell2007plink} in a rigorous two-stage workflow:
\begin{enumerate}
    \item \emph{SNP-level QC}: We filtered out variants with minor allele frequency (MAF) $< 0.01$, extreme departure from Hardy--Weinberg equilibrium ($p < 10^{-6}$), or missing genotype call rate $> 0.01$. This filtering retained 619,997 high-quality autosomal SNPs.
    \item \emph{Subject-level QC}: Participants with overall genotype call rates $< 0.95$ were excluded, leaving 1,686 eligible participants.
    \item \emph{Genotype imputation}: Missing genotypes of the typed SNPs were imputed in two phases: an initial imputation was performed via IMPUTE2 \citep{howie2009flexible, howie2011genotype} using the 1000 Genomes Phase I integrated haplotype reference panel \citep{delaneau2014integrating, 10002015global}; remaining missing entries were imputed by the \emph{snp\_fastImpute} function of the R package \texttt{bigsnpr} \citep{prive2018efficient}.
\end{enumerate}
Autosomal SNPs were subsequently annotated to gene regions using the hg19 reference genome: any SNP located within a gene body or within its $\pm 5$~kilobase (kb) flanking regions was assigned to that gene. This mapping yielded 21,228 gene-level SNP sets, plus the \emph{APOE} gene, which was coded separately as \emph{APOE}-$\varepsilon$4 allele count.

\subsection{Clinical phenotype and cohort selection}
From the clinical diagnosis dataset from ROS and MAP (frozen in 2021, \(n=3,675\)), we selected the time from baseline visit to MCI as our outcome of interest \citep{caputo2023rationale}. Participants who presented with MCI, AD, or other types of dementia at baseline enrollment were excluded. Because cognition was assessed annually, a mid-point imputation was applied to obtain the event time.

To mitigate confounding, we adjusted for:
\begin{itemize}
    \item Sex (binary indicator),
    \item Study cohort (ROS vs.\ MAP),
    \item Baseline age (continuous, years),
    \item Education (numeric: 0 if years $\le$ 12; 1 if 12 $<$ years $\le$ 16; 2 if years $>$ 16).
\end{itemize}
Removing participants with missing clinical covariates or lacking matched genotype data resulted in a final analytic cohort of $n = 1,540$ participants, among whom $1,033$ individuals (67.1\%) remained right-censored at their last clinical evaluation.

\subsection{Prioritization via GWAS Catalog and group formulation}
Because the full genome-wide SNP dimension ($p \approx 620,000$) severely exceeds the sample size, testing the entire genome directly without prior screening would dilute discovery power. To establish a biologically grounded and computationally tractable feature space, we prioritized genes containing variants previously cataloged in the NHGRI-EBI GWAS Catalog \citep{sollis2023nhgri} for late-onset Alzheimer's disease (ontology trait EFO\_1001870) achieving genome-wide significance ($p < 5 \times 10^{-8}$) \citep{risch1996future, international2005haplotype, dudbridge2008estimation, pe2008estimation}. 

This screening retained 57 genes encompassing 1,278 SNPs. Augmenting these with the \emph{APOE} genotype and the four clinical covariates (each treated as an individual group) yielded a final design matrix of $p = 1,283$ predictors structured into $G = 62$ groups across two hierarchical layers (individual SNPs/covariates on Layer~1; gene-based SNP sets and the four clinical covariates on Layer~2).

\subsection{Biological relevance of selected loci}
The discoveries from the eDS procedure (Tables~\ref{table.1.rosmap} and~\ref{table.2.rosmap} of the main article) are strongly supported by functional genomics:
\begin{itemize}
    \item \emph{APOE} locus: \emph{APOE}-$\varepsilon$4 allele is the strongest common genetic risk factor for late-onset Alzheimer's disease \citep{bird2018alzheimer, hunsberger2019role, raulin2022apoe}. Its robust detection confirms that eDS successfully captures genuine strong biological signals under 67\% censoring.
    \item \emph{INPP5D} locus (rs11674347): Inositol polyphosphate-5-phosphatase D (\emph{INPP5D}) is expressed predominantly in brain microglia and serves as a critical regulator of TREM2-mediated microglial survival, phagocytosis, and neuroinflammation \citep{tsai2021inpp5d, dabin2024loss}. Altered \emph{INPP5D} expression modulates Alzheimer's disease-related pathology, with \emph{INPP5D} haplodeficiency alleviating tau pathology and improving motor function in the PS19 mouse model \citep{soni2024inpp5d}. While rs11674347 itself has not been widely reported as a primary GWAS tag, our findings may be due to LD
with other ungenotyped causal SNPs in \emph{INPP5D} (e.g., rs35349669 and rs10933431) \citep{olufunmilayo2023inpp5d, zajac2023expression}.
    \item \emph{CACNA1A} locus (rs11085841): The calcium voltage-gated channel subunit alpha1 A (\emph{CACNA1A}) gene modulates P/Q-type calcium channel currents essential for neurotransmitter release. Variants in \emph{CACNA1A} (e.g., rs18973894) have been implicated in neuronal synaptic vulnerability and late-onset dementia pathways \citep{kang2021potential}.
\end{itemize}
These independent literature findings demonstrate that our multilayer data-splitting strategy successfully detects biological drivers while controlling error rates at the nominal level.


\backmatter


\vspace*{-8pt}


%






\bibliography{biomsample}

\vspace*{-8pt}


\label{supplement.lastpage}